\pdfoutput=1 % arXiv: must stay within the first five lines
\documentclass[a4paper,USenglish,cleveref,autoref,thm-restate,nolineno]{socg-lipics-v2021}

\usepackage{amsmath,amssymb,mathtools,booktabs,array,needspace,placeins}
\usepackage{tikz}
\usetikzlibrary{arrows.meta,calc,patterns}
\graphicspath{{figures/}}

\theoremstyle{definition}
\newtheorem{construction}[theorem]{Construction}
\newtheorem{setting}[theorem]{Setting}

\newcommand{\prob}[1]{\textnormal{\textsc{#1}}}
\newcommand{\cls}[1]{\mathsf{#1}}
\newcommand{\CONN}{\prob{CONN}}
\newcommand{\PLLETR}{\prob{PLL-ETR}}
\newcommand{\ETR}{\prob{ETR}}
\newcommand{\SqrtSum}{\prob{SqrtSum}}
\newcommand{\PSqrtSum}{\prob{PlanarSqrtSum}}
\newcommand{\PosSLP}{\prob{PosSLP}}
\newcommand{\NP}{\cls{NP}}
\newcommand{\Q}{\mathbb Q}
\newcommand{\Z}{\mathbb Z}
\newcommand{\R}{\mathbb R}
\newcommand{\C}{\mathbb C}
\newcommand{\ii}{\mathrm i}
\newcommand{\inn}{\operatorname{int}}
\newcommand{\Ree}{\operatorname{Re}}
\newcommand{\Ima}{\operatorname{Im}}
\newcommand{\cl}{\operatorname{cl}}

\newcommand{\calD}{\mathcal D}

\title{The Complexity of Connecting Polygons}

\author{Tonan Kamata}{JAIST, Japan}{kamata@jaist.ac.jp}{https://orcid.org/0009-0001-9786-9751}{}
\author{Keigo Oka}{Google\footnote{Work done in a personal capacity.}}{ogiekako@gmail.com}{https://orcid.org/0009-0007-8119-9267}{}
\author{Yushi Uno}{Osaka Metropolitan University, Japan}{yushi.uno@omu.ac.jp}{}{}
\authorrunning{T. Kamata, K. Oka, and Y. Uno}
\Copyright{Tonan Kamata, Keigo Oka, and Yushi Uno}


\hideLIPIcs

\begin{document}
\maketitle

\begin{abstract}
We study the computational complexity of Connected Polygon Assembly
($\CONN$), which isolates the connectivity requirement in polygon
assembly. Given simple polygons with rational vertices,
the problem asks whether they can be translated and rotated with pairwise
disjoint interiors so that the interior of their union is connected. We
show that $\CONN$ is polynomial-time many-one equivalent to
Planar-Length-List ETR ($\PLLETR$), a new problem whose complexity lies
between $\NP$ and $\exists\R$. In this restriction of the existential
theory of the reals ($\ETR$), all variables range over a common finite set
given in the input, consisting of signed Euclidean lengths of integer
vectors in the plane. The same equivalence holds if reflections are allowed,
if the union is required to be a simple polygon (without holes), or under
both conditions. Moreover, $\CONN$ lies in $\NP$ if and only if
Planar Square-Root Sum ($\PSqrtSum$) does, where $\PSqrtSum$ restricts the
Square-Root Sum problem ($\SqrtSum$) to lengths of integer vectors in the
plane. Finally, we prove that allowing only translations makes $\CONN$
strongly $\NP$-complete, whereas with rotations every finite nonempty
family of convex polygons can be assembled into a simple polygon.
\end{abstract}

\section{Introduction}\label{sec:intro}

Problems of placing polygonal pieces in the plane without overlap, using
rotations and translations, arise in settings ranging from nesting in die
cutting to puzzles such as the tangram, and their complexity has been
studied extensively in computational geometry. Whether such a placement
exists can be written in the existential theory of the reals, so these
problems lie in $\exists\R$. When only translations are allowed, placing
polygons into a polygonal container lies in $\NP$, but when rotations are
allowed, even packing convex polygons into a square is
$\exists\R$-complete~\cite{packing}. For placement problems with other
requirements, such as symmetry~\cite{symmetric} or congruence~\cite{commonshape},
$\NP$-hardness is known, but membership in $\NP$ is unclear once
rotations are allowed: a rotation aligning two edges with rational endpoints generally
involves irrational numbers, so the coordinates of a placement are
typically irrational as well, and a polynomial-size certificate is not
obvious a priori.

\begin{figure}[!htb]
\centering
\includegraphics[width=.96\linewidth]{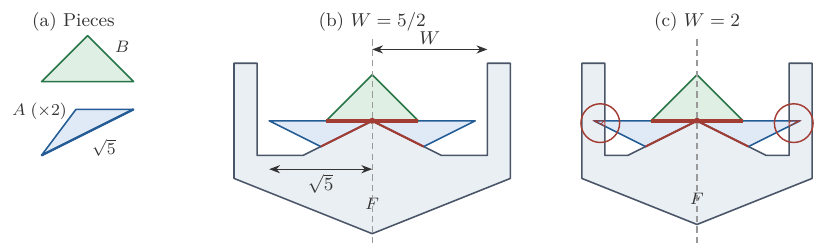}
\caption{Line-symmetric simple-polygon assembly~\cite{symmetric}: two copies of the isosceles triangle $A$ and one $B$ sit inside the half-width-$W$ pocket of a fourth piece, the frame $F$.
The edge vector $(2,1)$ of $A$ gives horizontal reach $\sqrt5$ on each side, fitting for $W=5/2$ and overlapping the walls in the circled regions for $W=2$.}
\label{fig:sqrt-pocket}
\end{figure}

For instance, Demaine, Korman, Ku, Mitchell, Otachi, van~Renssen,
Roeloffzen, Uehara, and Uno~\cite{symmetric} state that deciding whether
given pieces (with reflections allowed) can be assembled into a
line-symmetric simple polygon is $\NP$-complete, without showing that a
placement with rotations admits a polynomial-size certificate. In
Figure~\ref{fig:sqrt-pocket}, the pieces have rational vertices, yet deciding whether
the illustrated symmetric placement fits requires comparing $\sqrt5$ with the rational half-width $W$. With more
pieces, acceptance can depend on the sign of an integer combination of many
square roots, for which no polynomial-size certificate is known. In this work we study this precision issue in
a polygon placement problem whose sole requirement is connectivity, and
characterize its complexity between $\NP$ and $\exists\R$ in terms of square-root comparisons.

\begin{definition}[Connected Polygon Assembly]\label{def:conn}
An instance of $\CONN$ is a finite nonempty list of positive-area simple
polygons $P_1,\ldots,P_n\subset\R^2$, regarded as closed sets, with
rational vertex coordinates in binary. It is accepted if there are
translations $t_i\in\R^2$ and proper rotations $R_i\in\mathrm{SO}(2)$ such
that the interiors of $Q_i=t_i+R_iP_i$ are pairwise disjoint and
$\inn(\bigcup_i Q_i)$ is connected.
\end{definition}

\begin{figure}[!htb]
\centering
\includegraphics[width=.94\linewidth]{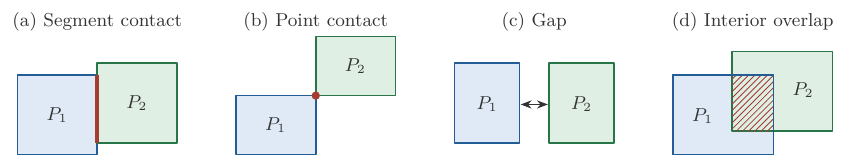}
\caption{The union has connected interior in (a) and disconnected interior in (b) and (c). The interiors overlap in (d).}
\label{fig:contacts}
\end{figure}

\begin{figure}[!htb]
\centering
\includegraphics[width=.82\linewidth]{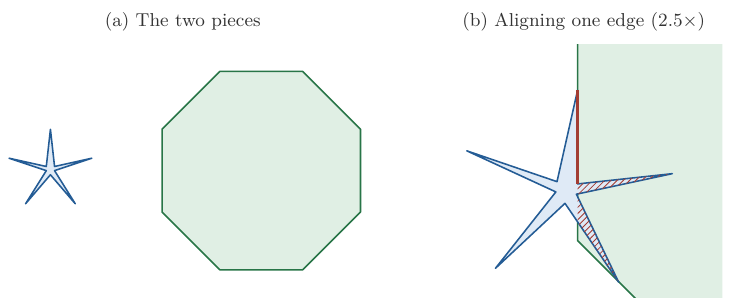}
\caption{A two-piece no-instance: every shared segment forces a
spike into the octagon.}
\label{fig:no-instance}
\end{figure}

Connectedness of $\inn(\bigcup_i Q_i)$ requires positive-length shared
boundary segments rather than point contacts (Figure~\ref{fig:contacts}),
equivalently connectedness of the positive-length segment-contact graph
(Lemma~\ref{lem:graph}). Holes in the union are permitted and reflections are forbidden (changing either or both leaves the complexity unchanged; Theorem~\ref{thm:variants}).
Even without a container or target shape, two pieces may admit no connected
assembly (Figure~\ref{fig:no-instance}).

\paragraph*{Our results.}
The difficulty of $\CONN$ has two sources: nonconvex pieces that may block
one another, and rotations that introduce irrational coordinates. We
separate the two sources and identify exactly what rotations add.
\begin{itemize}
\item \emph{Rotations.} Let
 \emph{Planar Square-Root Sum} ($\PSqrtSum$) be the restriction of the
 classical Square-Root Sum problem ($\SqrtSum$)~\cite{ggj,allender} to
 radicands of the form $a^2+b^2$: given binary integers $c_t,a_t,b_t$
 ($1\le t\le s$) with $(a_t,b_t)\ne(0,0)$, decide whether
 $\sum_{t=1}^s c_t\sqrt{a_t^2+b_t^2}\ge0$ (for instance, comparing lengths of integer polygonal paths, as in Euclidean TSP~\cite{ggj}). Writing $\preceq_m$ for
 polynomial-time many-one reducibility, we show that
 $\PSqrtSum\preceq_m\CONN$ and $\CONN\in\NP^{\PSqrtSum}$. Since
 exact zero tests take polynomial time, the complement of $\PSqrtSum$
 reduces to $\PSqrtSum$ (negate nonzero sums), so $\PSqrtSum\in\NP$ implies
 $\PSqrtSum\in\NP\cap\mathsf{coNP}$ and hence
 $\CONN\in\NP\iff\PSqrtSum\in\NP$ (Corollary~\ref{cor:root-sign}). More
 precisely, $\CONN$ is polynomial-time many-one equivalent to
 Planar-Length-List ETR ($\PLLETR$, Definition~\ref{def:root}) by
 Theorem~\ref{thm:main}, and lies in the counting hierarchy
 $\mathsf{CH}$~\cite{allender} (Corollary~\ref{cor:ch}).
\item \emph{Reflections and hole-free unions.} Allowing reflections,
 requiring the union to be a simple polygon (equivalently, to have no
 holes), or imposing both conditions simultaneously yields problems
 polynomial-time many-one equivalent to $\CONN$ and $\PLLETR$
 (Theorem~\ref{thm:variants}).
\item \emph{Translations only.} Without rotations, rational translations
 suffice and $\CONN$ is strongly $\NP$-complete, even on polynomially
 bounded integer grids (Theorem~\ref{cor:translations}).
\item \emph{Convex pieces.} With rotations, every finite nonempty family of
 convex polygons can be assembled into a single simple polygon
 (Theorem~\ref{thm:convex}).
\end{itemize}

\begin{definition}[Planar-Length-List ETR]\label{def:root}
An instance of $\PLLETR$ consists of binary integer pairs
$(a_e,b_e)\ne(0,0)$, $1\le e\le m$, defining the common finite domain
$\mathcal L=\bigl\{\pm\sqrt{a_e^2+b_e^2}:1\le e\le m\bigr\}$ (empty if
$m=0$), and a quantifier-free Boolean formula $\Phi(x_1,\ldots,x_n)$ whose
atoms are $f=0$ or $f\ge0$, where each $f\in\Z[x_1,\ldots,x_n]$ is an
explicit sparse sum of monomials with binary coefficients and unary
exponents. The question is whether $\Phi$ is satisfiable over $\mathcal L$.
\end{definition}

\begin{theorem}\label{thm:main}
Under deterministic polynomial-time many-one reductions,
$\CONN\equiv_m\PLLETR$. Moreover, $\PLLETR\preceq_m\CONN$ outputs one
frame with $O(P^2)$ vertices and $P$ further polygons of at most $560$
vertices each, with $P$ polynomial in the input size.
\end{theorem}

\paragraph*{Related work and proof overview.}
The class $\exists\R$~\cite{schaefer} captures geometric problems such as
polygon packing with rotations~\cite{packing}, whereas $\SqrtSum$ lies in
$\mathsf{CH}$ via $\PosSLP$~\cite{allender} and is the classical obstacle
to $\NP$-membership for the Euclidean traveling salesman problem~\cite{ggj,kayalsaha},
which is $\NP$-hard~\cite{ggj,papadimitriou};
similar intermediate settings appear in minimum-weight
triangulation~\cite{mulzerrote}, planar graph
realization~\cite{cabello}, and equilibrium
computation~\cite{etessami}. Shared-edge constraints also arise in
nesting~\cite{commonedge-nesting,commonedge-paths}. Our lower
bound uses no bounds on the size of nonzero sums of square
roots~\cite{qianwang,cheng,eisenbrand}.

Section~\ref{sec:upper} proves $\CONN\preceq_m\PLLETR$ via canonical LP
assemblies and length-product row systems.
Section~\ref{sec:assembly-story} gives the intuition of our one-chamber
lower bound, Section~\ref{sec:compilation} compiles $\PLLETR$ into
Restricted Turning Walk, Section~\ref{sec:construction} realizes it geometrically
and forces the intended assembly, and Section~\ref{sec:consequences} derives
complexity consequences, variant equivalences, and restricted settings. The appendices give detailed proofs of both reductions, the variants, and the restricted cases.
We have formalized Theorem~\ref{thm:main} and all results of Section~\ref{sec:consequences} in Lean~4 using Mathlib's polynomial-time Turing machine model (apart from the cited results in~\cite{allender,gareyjohnson}). The formalization is available at \url{https://github.com/ogiekako/conn-lean}.

\section{Canonical Assemblies and the Upper Bound}\label{sec:upper}

We prove $\CONN\preceq_m\PLLETR$ in three steps: (1)~fix discrete rotations
from a spanning tree of segment contacts, (2)~localize translations to a
vertex of a linear program (LP), and (3)~encode the resulting sign tests as
a length-product row system and then as $\PLLETR$. Full proofs of
Lemmas~\ref{lem:graph}, \ref{lem:polytope}, and~\ref{lem:lengths} and of
Theorem~\ref{thm:canonical} appear in Appendix~\ref{app:upper}.

\begin{definition}[Normalized instance and contact tree]\label{def:normalized}
A $\CONN$ instance $P_1,\ldots,P_n$ is \emph{normalized} if its vertices
have integer coordinates, no interior angle equals $\pi$, every boundary is oriented
counterclockwise, and each $P_i$ is equipped with a diagonal triangulation.
Identifying $\R^2$ with $\C$ and each $R_i$ with a unit
$\omega_i\in\C$, a \emph{contact tree} $T$ is a spanning tree on
$\{1,\ldots,n\}$ rooted at $1$ that labels each directed edge $(i,j)$ (away
from $1$) by boundary edges $[a,b]$ of $P_i$ and $[c,d]$ of $P_j$, with edge
vectors $\psi=b-a$ and $\chi=d-c$.
\end{definition}

\begin{figure}[!htb]
\centering
\includegraphics[width=.82\linewidth]{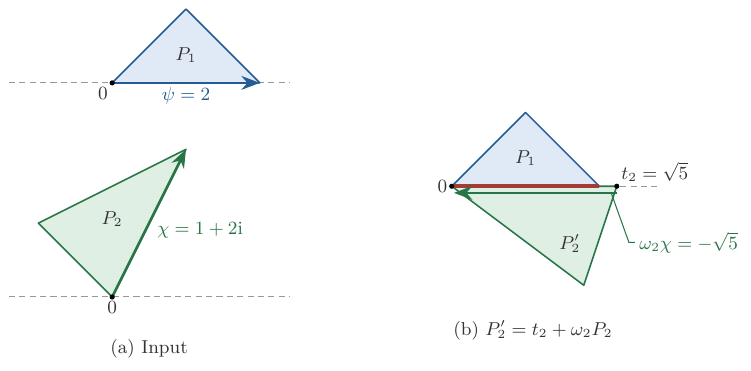}
\caption{Aligning $\psi=2$ of $P_1$ with $\chi=1+2\ii$ of $P_2$ fixes
$z_2=-\psi\overline\chi=-2+4\ii$ and $\omega_2=z_2/|z_2|$.}
\label{fig:rotation-example}
\end{figure}

Clearing denominators and removing flat vertices normalizes any instance in
polynomial time. When placed copies of $\psi$ and $\chi$ share a positive-length segment, their
counterclockwise orientations are opposite, so
$\omega_j\chi\in\R_{<0}\,\omega_i\psi$, giving
$\omega_j=-\omega_i(\psi/|\psi|)(\overline\chi/|\chi|)$
(Figure~\ref{fig:rotation-example}). Inductively down $T$, setting
$z_1=1$ and $z_j=-z_i\psi\overline\chi\in\Z[\ii]\setminus\{0\}$ determines
unit rotations $\omega_i=z_i/|z_i|$ and the length vector
$\boldsymbol\mu=(|z_1|,\ldots,|z_n|)^{\top}$.

\begin{lemma}[Contact graph and rotations]\label{lem:graph}\label{lem:rotations}
For interior-disjoint positive-area simple polygons $Q_1,\ldots,Q_n$,
$\inn(\bigcup_i Q_i)$ is connected if and only if the
\emph{positive-length segment-contact graph} (joining $i,j$ when $Q_i\cap
Q_j$ contains a positive-length segment) is connected. Consequently, every
accepted normalized instance admits a connected assembly whose rotations
$\omega_i=z_i/|z_i|$ come from a contact tree $T$ whose labelled edge pairs
share positive-length segments.
\end{lemma}

\begin{definition}[Translation polytope]\label{def:polytope}
Fix a contact tree $T$ with rotations $\omega_i=z_i/|z_i|$ and
$\boldsymbol\mu=(|z_i|)$. A \emph{choice of sides} selects one side of
$\Delta$ or $\Delta'$ for each pair of triangulation triangles $\Delta\subseteq P_i$,
$\Delta'\subseteq P_j$ ($i\ne j$). Setting $t_1=0$ and writing
$p'=t_i+\omega_i p$ for $p\in P_i$, the \emph{translation polytope}
$Q\subseteq\R^{2n-1}$ consists of all $x=(t_2,\ldots,t_n,\zeta)$
satisfying:
(i)~\emph{contacts}: for each tree edge $(i,j)$ with $g_\parallel=z_i\psi$,
$g_\perp=\ii z_i\psi$, $\langle g_\perp,a'\rangle=\langle g_\perp,c'\rangle$,
$\langle g_\parallel,a'\rangle+\zeta\le\langle g_\parallel,c'\rangle$, and
$\langle g_\parallel,d'\rangle+\zeta\le\langle g_\parallel,b'\rangle$;
(ii)~\emph{weak separation}: for each triangle pair with chosen side
$\sigma$ from $v$ on $\Delta\subseteq P_i$, oriented counterclockwise, and outward normal
$g=-\ii z_i\sigma$, $\langle g,q'\rangle\ge\langle g,v'\rangle$ for all
vertices $q$ of $\Delta'$ (and symmetrically for $\Delta'$); and
(iii)~$0\le\zeta\le1$.
\end{definition}

For each constraint vector $g\in\Z[\ii]$ and placed vertex
$p'=t_i+\omega_i p$,
\[
 \langle g,p'\rangle=\langle g,t_i\rangle+
 \frac{\Ree(\overline g z_i p)}{|z_i|^2}\,|z_i|.
\]
The fraction is rational. Thus all constraints take the form
$Ax\ge B\boldsymbol\mu$ with $A$ integral and $B$ rational once the tree
and separating sides are fixed (the constant $1$ is $|z_1|$).

\begin{lemma}[Polytope characterization]\label{lem:polytope}
For any contact tree and choice of sides, $Q=\{x:Ax\ge B\boldsymbol\mu\}$
is bounded, and contains a point with $\zeta>0$ if and only if some set $I$
of $2n-1$ rows with $A_I$ nonsingular gives $x^I=A_I^{-1}B_I\boldsymbol\mu$
satisfying $Ax^I\ge B\boldsymbol\mu$ and $x^I_\zeta>0$. Moreover, $Q$
contains a point with $\zeta>0$ for some choice of sides if and only if the
rotations $\omega_i$ extend to a connected assembly sharing positive-length
segments along $T$.
\end{lemma}

Gaussian elimination over $\Q$ computes $A_I^{-1}B_I$ in polynomial time,
so testing a canonical assembly (the placement given by such a vertex $x^I$
with $x^I_\zeta>0$) reduces to rational linear forms in $\boldsymbol\mu$:

\begin{theorem}[Canonical assemblies and sign tests]\label{thm:canonical}\label{cor:tests}
From a normalized instance one can compute an integer $K$ and a
polynomial-time algorithm taking a \emph{certificate} $c=(T,\text{sides},I)$
($|I|=2n-1$) that either rejects or outputs rational vectors
$r_1,\ldots,r_K,r_*\in\Q^n$ (the rows of $AA_I^{-1}B_I-B$ and the
$\zeta$-row of $A_I^{-1}B_I$). The instance is accepted if and only if some
certificate is not rejected and satisfies
$r_\ell^{\top}\boldsymbol\mu\ge0$ for all $\ell$ and
$r_*^{\top}\boldsymbol\mu>0$, where $\boldsymbol\mu$ is that of $T$.
\end{theorem}

\begin{lemma}[Lengths of a contact tree]\label{lem:lengths}
For boundary edge vectors $u_1,\ldots,u_m$ of a normalized instance and a
contact tree $T$ with Gaussian integers $z_i$, each
$|z_i|=\kappa_i\prod_{e=1}^m|u_e|^{\alpha_{ie}}$ with a polynomial-bit
integer $\kappa_i>0$ and bits $\alpha_{ie}\in\{0,1\}$ computable from $T$
in polynomial time.
\end{lemma}

The following shared form bridges both the upper and lower bounds.

\begin{definition}[Length-product row system]\label{def:rows}
A \emph{length-product row system} consists of nonzero Gaussian integers
$u_1,\ldots,u_m$ ($m\ge1$) and a Boolean circuit $C$ (constants, NOT,
two-input AND) with witness input $w\in\{0,1\}^N$ and acceptance output
$g_{\mathrm{acc}}(w)$. Its other outputs are signed binary integers
$h_{jt}(w)$ (in two's complement) and bits $\alpha_{jte}(w)$ defining weak rows
\begin{equation}\label{eq:rows}
 F_j(w)=\sum_{t=1}^{\ell_j} h_{jt}(w)\prod_{e=1}^m|u_e|^{\alpha_{jte}(w)},
 \qquad 1\le j\le k,
\end{equation}
with $k,\ell_j\ge1$, and optionally one additional
\emph{strict} row $F_0(w)$ of the same form ($\ell_0\ge1$). The system is accepted if some
$w\in\{0,1\}^N$ satisfies $g_{\mathrm{acc}}(w)=1$, $F_j(w)\ge0$ ($1\le j\le k$), and
$F_0(w)>0$ if a strict row is present.
\end{definition}

\begin{theorem}[Upper bound]\label{thm:upper}
Every length-product row system reduces in polynomial time to
$\PLLETR$ over listed pairs $(1,0)$ and $u_1,\ldots,u_m$. Hence
$\CONN\preceq_m\PLLETR$.
\end{theorem}
\begin{proof}
Set $\mathcal L=\{\pm1\}\cup\{\pm|u_e|\}$ and $d_e=|u_e|^2\in\Z$. Encode
each wire of $C$ by $s\in\mathcal L$ with $s^2=1$ (bit $(s+1)/2$), NOT by
$s_{\mathrm{out}}+s_{\mathrm{in}}=0$, and AND by
$s_us_v+s_u+s_v-2s_{\mathrm{out}}-1=0$; fix constants to their signs and
the acceptance wire to $1$. For each $(j,t,e)$ introduce $y_{jte}\in\mathcal L$
with $y_{jte}\ge0$ and $2y_{jte}^2=d_e+1+(d_e-1)s_{jte}$, where $s_{jte}$ is
the wire of $\alpha_{jte}$, forcing $y_{jte}=|u_e|^{\alpha_{jte}}$. For
two's-complement wires $s_1,\ldots,s_L$ of $h_{jt}$ (least significant first),
$2h_{jt}=\sum_{i=1}^{L-1}2^{i-1}s_i-2^{L-1}s_L-1$ is an integer affine
form. Each weak row $1\le j\le k$ becomes the sparse atom
$\sum_t 2h_{jt}\prod_e y_{jte}\ge0$ of degree at most $m+1$, and the
optional strict row $F_0$ becomes
$\neg(-\sum_t 2h_{0t}\prod_e y_{0te}\ge0)$. For $\CONN$, after normalizing
the instance (Definition~\ref{def:normalized}), a uniform polynomial-size division-free
circuit verifies a witness encoding certificate $c$ together with an integer
adjugate witness $(\Delta,X_I)$ satisfying $A_IX_I=\Delta I$ ($\Delta\ne0$),
substitutes Lemma~\ref{lem:lengths} over the input edge vectors
$u_1,\ldots,u_m$, and clears denominators to form $r_1,\ldots,r_K$ and $r_*$
(Appendix~\ref{app:upper}).
\end{proof}

\section{Overview of the Lower-Bound Construction}\label{sec:assembly-story}

To make the geometric reduction into $\CONN$ as straightforward as possible, we introduce an intermediate problem, \emph{Restricted Turning Walk}: we push all algebraic work into a purely algebraic reduction from $\PLLETR$ to \emph{Restricted Turning Walk} (Section~\ref{sec:compilation}), and then translate \emph{Restricted Turning Walk} directly into $\CONN$ (Section~\ref{sec:construction}).

\begin{figure}[!htb]
\centering
\begin{tikzpicture}[x=1cm,y=1cm,>=Stealth,font=\footnotesize]
% Left panel: one Turning Walk step
\begin{scope}[shift={(0,0.45)}]
 \coordinate (joint) at (0,1.25);
 \fill[teal!17] (joint)--($(joint)+(90:.58)$) arc (90:119:.58)--cycle;
 \draw[gray,densely dashed] (joint)--++(0,1.45);
 \draw[thick,-{Stealth[length=2mm]}] (0,0.20)--(0,1.13);
 \draw[very thick,-{Stealth[length=2mm]}] (joint)--++(119:1.68);
 \draw[teal!70!black,->] ($(joint)+(90:.58)$) arc (90:119:.58);
 \draw[thin,teal!70!black] ($(joint)+(104:.44)$)--($(joint)+(.28,.44)$);
 \node[teal!70!black,anchor=west] at ($(joint)+(.32,.44)$) {turn $\arg v$};
 \fill (joint) circle (1.6pt);
 \node[anchor=west] at (.32,.63) {incoming segment};
 \node[anchor=west] at (.32,2.40) {its continuation};
 \node[anchor=east,align=right] at (-.78,2.18) {next segment\\[-1pt]{\scriptsize length $\ell$}};
\end{scope}
\node[font=\footnotesize] at (0.35,-0.15) {(a) One move $(v,\ell)$};

% Divider
\draw[gray!45] (3.05,-0.25)--(3.05,4.15);

% Right panel: paired return path overview (n=2 example)
\begin{scope}[shift={(6.80,0)}]
 % Vertical wall / reference axis x=0
 \draw[gray,densely dashed] (0,0.05)--(0,4.08) node[above,text=black] {$\Ree z=0$};
 \coordinate (P0) at (0,0.22);
 \coordinate (P1) at (0.88,0.92);
 \coordinate (P2) at (0.88,1.62);
 \coordinate (P3) at (0.88,2.24);
 \coordinate (P4) at (0.34,2.94);
 \coordinate (P5) at (0.34,3.68);

 % Unchosen first-half option (faint dashed)
 \draw[blue!55!black!45,densely dashed,-{Stealth[length=1.6mm]}] (P0)--(-0.40,0.92);
 \node[anchor=east,font=\scriptsize,text=gray!80!black] at (-0.44,0.92) {unchosen};

 % Chosen path segments
 \draw[blue!70!black,very thick,-{Stealth[length=1.9mm]}] (P0)--(P1);
 \draw[green!50!black,very thick,-{Stealth[length=1.9mm]}] (P1)--(P2);
 \draw[violet!75!black,very thick,-{Stealth[length=1.9mm]}] (P2)--(P3);
 \draw[green!50!black,very thick,-{Stealth[length=1.9mm]}] (P3)--(P4);
 \draw[blue!70!black,very thick,-{Stealth[length=1.9mm]}] (P4)--(P5);

 % Plain vertices and origin
 \fill (P0) circle (1.5pt);
 \fill (P1) circle (1.5pt);
 \fill (P3) circle (1.5pt);
 \fill (P4) circle (1.5pt);
 \fill (P5) circle (1.5pt);
 \node[anchor=east,font=\scriptsize] at (-0.08,0.22) {origin $0$};

 % Marked vertex (Re z >= 0)
 \fill[orange!85!black] (P2) circle (2.4pt);
 \fill[white] (P2) circle (1.0pt);
 \draw[thin,orange!80!black] (0.97,1.62)--(1.45,1.62);
 \node[anchor=west,align=left,text=orange!75!black,font=\scriptsize] at (1.48,1.62) {marked\\[-1pt]($\Ree z\ge0$)};

 % Step labels (zero overlap with leaders or axis)
 \node[anchor=west,text=blue!70!black] at (0.52,0.50) {$F_{1,b_1}$};
 \node[anchor=east,text=green!50!black] at (0.82,1.27) {$F_{2,b_2}$};
 \node[anchor=east,text=violet!75!black] at (0.82,1.93) {$T$};
 \node[anchor=west,text=green!50!black] at (0.70,2.62) {$B_{2,b_2}$};
 \node[anchor=west,text=blue!70!black] at (0.42,3.31) {$B_{1,b_1}$};

 % Terminal heading indicator
 \draw[blue!70!black,thick,-{Stealth[length=1.8mm]}] (P5)--++(0,0.40);
 \node[anchor=west,font=\scriptsize] at (0.42,3.88) {final heading: up};

 % Pairing arcs on the left showing reverse-order mates
 \draw[green!50!black!70,thin,densely dotted] (-0.05,1.27) .. controls (-1.10,1.35) and (-1.10,2.50) .. (-0.05,2.59);
 \draw[blue!70!black!70,thin,densely dotted] (-0.05,0.57) .. controls (-1.95,0.80) and (-1.95,3.10) .. (-0.05,3.31);
 \node[anchor=east,align=right,font=\scriptsize,text=gray!75!black] at (-1.52,1.93) {paired\\[-1pt]moves};
\end{scope}
\node[font=\footnotesize] at (6.75,-0.15) {(b) Turning Walk ($n=2$ example)};
\end{tikzpicture}
\caption{(a)~One move $(v,\ell)$. (b)~A Turning Walk for $n=2$ with only the vertex before $T$ marked (Definition~\ref{def:paired}): first-half moves $F_{1,b_1},F_{2,b_2}$ reaching that marked vertex ($\Ree z\ge0$), straight middle move $T$, and paired reverse-order second-half moves $B_{2,b_2},B_{1,b_1}$ ending upright.}\label{fig:motion-overview}
\end{figure}
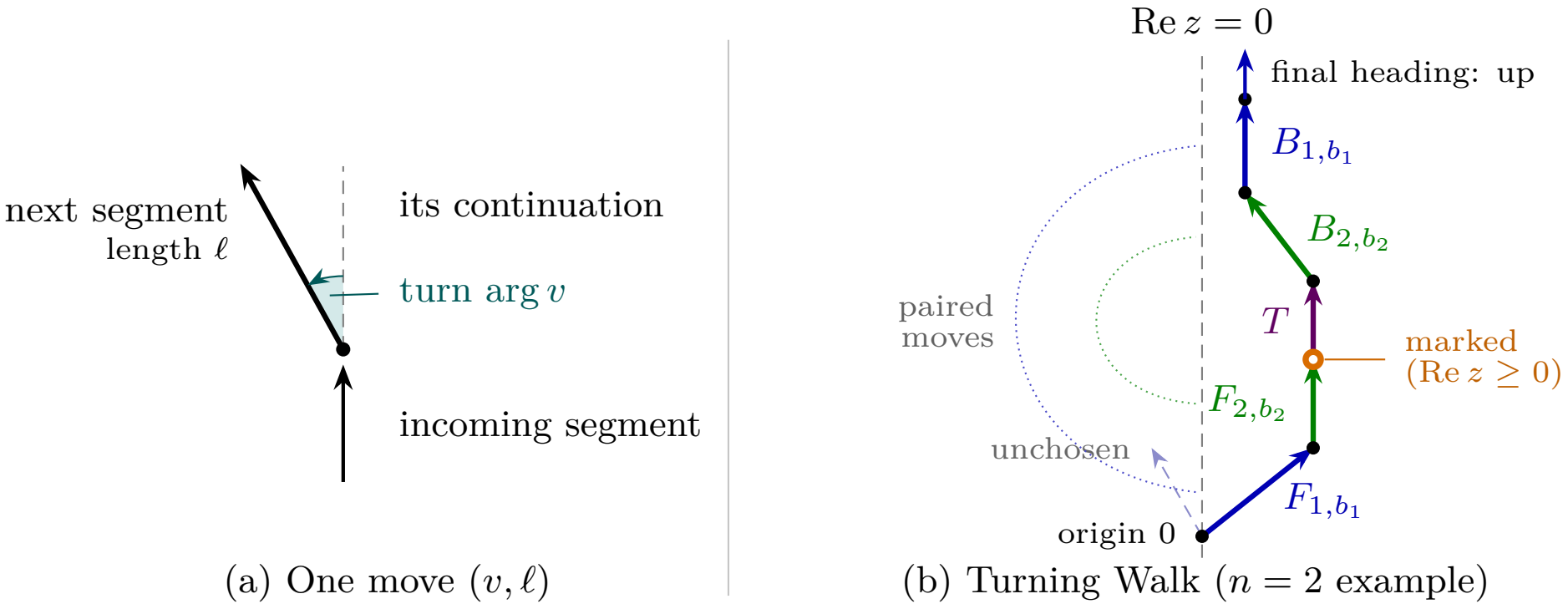

In \emph{Turning Walk}, one starts at the origin of the complex plane facing up and performs $2n+1$ moves for some $n\ge1$; the question is whether the resulting path and final state satisfy prescribed conditions (Figure~\ref{fig:motion-overview}). In each move, one turns through a prescribed angle and walks straight forward by a prescribed positive distance. The turn is the angle from the previous heading to the new heading (with vertical as the initial reference direction).

One makes $n$ choices $b=(b_1,\ldots,b_n)\in\{0,1\}^n$, performing $F_{1,b_1},\ldots,F_{n,b_n}$ in the first half, a fixed straight middle move $T$, and $B_{n,b_n},\ldots,B_{1,b_1}$ in the second half (ordered in reverse for convenience). Certain vertices in the first half (including its endpoint, just before $T$) are designated as \emph{marked}, and the problem asks whether there exists a choice $b$ such that every marked vertex $z$ satisfies $\Ree z\ge0$ and the final heading is straight up.

\emph{Restricted Turning Walk} imposes additional conditions (Definition~\ref{set:paired-data}): intuitively, every turn is tiny so every move points nearly straight up, and every stride equals a large common base stride plus a tiny adjustment that is zero on $T$ and throughout the second half.

Algebraically (Section~\ref{sec:compilation}), we rewrite $\PLLETR$ into binary choices governed by weak inequalities ($\ge0$) and a Boolean circuit (Definition~\ref{def:rows}); in Restricted Turning Walk, the inequalities become the half-plane conditions $\Ree z\ge0$ at marked vertices, and the second-half moves add check angles of distinct scales so that ending strictly upright enforces the circuit. Geometrically (Section~\ref{sec:construction}), one frame provides a narrow vertical chamber in which tall pieces stack end-to-end along the walk; the walk's restrictions (large common base stride, tiny turns, and tiny stride adjustments) ensure that intended placements fit inside the chamber while ruling out unintended assemblies.

\paragraph*{An end-to-end walkthrough.}
To see how the two reductions work together, consider the $\PLLETR$ instance with $\mathcal{L}=\{1,-1,\sqrt2,-\sqrt2\}$ asking whether some $x\in\mathcal{L}$ satisfies
\[
 F_1(x)\ge0 \;\wedge\; F_2(x)\ge0,\qquad\text{where } F_1(x)=2x^2-3,\quad F_2(x)=x.
\]
Here $x=\sqrt2$ is the unique solution: the values $x\in\{1,-1\}$ violate $F_1(x)\ge0$, whereas $x\in\{-1,-\sqrt2\}$ violate $F_2(x)\ge0$.

\emph{Step 1: into Restricted Turning Walk (Section~\ref{sec:compilation}).}
Write $x=\sigma(\sqrt2)^\alpha$ using two binary choices: its sign $\sigma\in\{\pm1\}$ and $\alpha\in\{0,1\}$, so $F_1(x)=2\cdot 2^\alpha-3$ and $F_2(x)=\sigma(\sqrt2)^\alpha$. The first half of the corresponding Restricted Turning Walk consists of three blocks: a block evaluating $F_1(x)$ (followed by a marked straight move), a reset block, and a block evaluating $F_2(x)$ (ending at the second mark, just before $T$). Across these blocks, the binary choices for $\sigma$, $\alpha$, and auxiliary bits for the Boolean circuit are effectively made multiple times. In the first half alone, nothing stops those repeated choices from disagreeing between blocks (for example, choosing $x=\sqrt2$ in the $F_1$-block and $x=1$ in the $F_2$-block). The second half enforces consistency: through the choice of tiny turns in each second-half move $B_{i,b_i}$, the walk ends strictly straight up if and only if all repeated choices of $(\sigma,\alpha)$ agree and all auxiliary bits are valid. Under any such consistent choice, the horizontal coordinate reaches $c F_1(x)$ at the first mark, resets to $0$, and reaches $c F_2(x)$ at the second mark (where $c>0$ is a common tiny constant). Thus, for $x=\sqrt2$ both marks lie at $\Ree z>0$; for $x\in\{1,-1\}$ the first mark lands at $\Ree z<0$; and for $x\in\{-1,-\sqrt2\}$ the second mark lands at $\Ree z<0$.

Because Restricted Turning Walk requires every move to stay nearly vertical (Section~\ref{sec:compilation}), even this single-variable example compiles into too many binary steps to write down explicitly (though still polynomial in the input size).

\emph{Step 2: into $\CONN$ (Section~\ref{sec:construction}).}
Because every move in Restricted Turning Walk is already nearly vertical with almost uniform stride, translating the walk into $\CONN$ is direct. One large frame provides a narrow vertical chamber, and the remaining polygons consist of two tall pieces $P_{i,0},P_{i,1}$ per binary choice ($1\le i\le n$), a middle piece $T$, and a terminal piece $Z$. Any connected assembly must stack all $2n+2$ pieces into a single column inside the chamber: using $P_{i,b_i}$ below $T$ executes $F_{i,b_i}$ and leaves $P_{i,1-b_i}$ to execute $B_{i,b_i}$ above $T$, protrusions toward the left wall at marked positions test $\Ree z\ge0$, and $Z$ fits at the top only when the walk ends strictly upright. Section~\ref{sec:construction} gives the piece geometry and forcing argument with illustrations.

\section{From Planar-Length-List ETR to Restricted Turning Walk}\label{sec:compilation}

We formalize Restricted Turning Walk, state the polynomial-time reduction from $\PLLETR$, and explain its two stages at the level of main ideas; full proofs and bit-length bounds appear in Appendix~\ref{app:compile}.

\begin{definition}[Turning Walk]\label{def:paired}
A step $(v,\ell)$ specifies a nonzero Gaussian rational direction $v\in\Q[\ii]\setminus\{0\}$ and a positive rational stride $\ell\in\Q_{>0}$. From position $z\in\C$ with unit orientation $r\in S^1=\{u\in\C:|u|=1\}$ (heading $\ii r$), first turn
through $\arg v\in(-\pi,\pi]$, then walk straight a distance $\ell$:
\[
 r'=rv/|v|,\qquad z'=z+\ii r'\ell.
\]
An instance of \emph{Turning Walk} specifies $n\ge1$ \emph{levels}, where each level $i\in\{1,\ldots,n\}$ has a pair of \emph{forward} (first-half) steps
$F_{i,a}=(v_{i,a},\ell_{i,a})$ and a pair of \emph{return} (second-half) steps $B_{i,a}=(w_{i,a},\ell'_{i,a})$
($a\in\{0,1\}$), together with
a straight middle step $T=(1,\ell_T)$ and a set of \emph{marked levels}
$M_{\mathrm{mark}}\subseteq\{1,\ldots,n\}$ whose forward steps go straight ($v_{i,a}=1$ for all $i\in M_{\mathrm{mark}}$ and $a\in\{0,1\}$).
Each choice $b=(b_1,\ldots,b_n)\in\{0,1\}^n$ defines the motion sequence
\begin{equation}\label{eq:paired-word}
 F_{1,b_1}\cdots F_{n,b_n}\ T\ B_{n,b_n}\cdots B_{1,b_1}.
\end{equation}
The walk starts at the origin of the complex plane facing up, $(z,r)=(0,1)$, and ends with terminal orientation $r_{\mathrm{final}}(b)$. The \emph{marked references} are the states $(z,r)$ immediately before $F_{i,b_i}$ ($i\in M_{\mathrm{mark}}$) and immediately before $T$. Choice $b$ is \emph{accepted} if $\Ree z\ge0$ at every marked reference and $r_{\mathrm{final}}(b)=1$; the instance is accepted if some choice is accepted.
\end{definition}

\begin{definition}[Restricted Turning Walk]\label{set:paired-data}
An instance of \emph{Restricted Turning Walk} is an instance of Turning Walk (Definition~\ref{def:paired}) such that, for $P=2n+2$, $\Lambda=10^7 P$, $\varepsilon=\Lambda^{-1}$, and common base stride $H=10^8\Lambda$:
(1)~every step $(v,\ell)$ satisfies $|\arg v|\le4\varepsilon^4$;
(2)~the middle step $T$ and every second-half step $B_{i,a}$ have stride $H$, while each first-half step has stride $\ell_{i,a}=H+s_{i,a}$ ($s_{i,a}\in\Q$) with $\sum_{i=1}^n\max_a|s_{i,a}|<\varepsilon$; and
(3)~(promise) for every $b\in\{0,1\}^n$ with $r_{\mathrm{final}}(b)=1$, every $i\in M_{\mathrm{mark}}$ has
$b_i=0$ and every marked reference has orientation $1$.
\end{definition}

Below we write a Restricted Turning Walk step $(v,H+s)$ in adjustment form $(v,s)$, so $T=(1,0)$ and $B_{i,a}=(w_{i,a},0)$. Under Definition~\ref{set:paired-data}, the state $(z,r)$ after any prefix of $j$ steps ($0\le j\le 2n+1$) of any choice satisfies $|\arg r|<4\varepsilon^3$, $|\Ree z|<5\varepsilon$, and $|\Ima z-jH|<2\varepsilon$ (Lemma~\ref{lem:drift}, Appendix~\ref{app:compile}).

\begin{lemma}[Compiling $\PLLETR$ into Restricted Turning Walk]\label{lem:compiler}
From any $\PLLETR$ instance one can compute in deterministic polynomial
time an equivalent instance of Restricted Turning Walk (Definition~\ref{set:paired-data}).
\end{lemma}

The reduction proceeds in two polynomial-time stages via a \emph{weak row system} (a length-product row system from Definition~\ref{def:rows} with no strict row $F_0$):
\[
 \PLLETR
 \;\longrightarrow\; \text{weak row system (Def.~\ref{def:rows})}
 \;\longrightarrow\; \text{Restricted Turning Walk (Def.~\ref{set:paired-data})}.
\]

\paragraph*{Stage 1: From $\PLLETR$ to a weak row system.}
Because non-overlapping polygon placements in Section~\ref{sec:construction} impose closed conditions, they can test weak inequalities ($\ge0$) but not strict ones ($>0$). We eliminate multi-way choices, equalities, and negated inequalities using an exact zero test:

\begin{lemma}[Exact zero without factorization]\label{lem:zero}
Given positive integers $D_t$ and rationals $c_t$ in binary, one can decide
in deterministic polynomial time whether $\sum_t c_t\sqrt{D_t}=0$.
\end{lemma}

\begin{theorem}[Boolean-choice normal form]\label{lem:normalforms}
From a $\PLLETR$ instance one can compute in deterministic polynomial time
an equivalent weak row system (Definition~\ref{def:rows}, with no strict row).
\end{theorem}

To build the target weak row system's circuit $C_0$ and weak rows $F_1,\ldots,F_k\ge0$, let a binary witness $w$ encode each variable $x_i\in\mathcal L$ by its sign and index, together with a guessed truth bit $t_E\in\{0,1\}$ for each inequality atom $E\ge0$ of $\Phi$. Setting $u_e=a_e+\ii b_e$, expanding each polynomial atom (whose exponents are in unary), and absorbing even powers $|u_e|^2=a_e^2+b_e^2\in\Z$ rewrites the atom as a sum $E(w)$ of integer multiples of square roots $\sqrt{D_t}$. Grouping terms whose ratio $\sqrt{D_t/D_s}$ is rational (tested via integer square roots on $D_tD_s$) and invoking Besicovitch's linear-independence theorem~\cite{besicovitch,bloemer} gives Lemma~\ref{lem:zero} and hence a polynomial-size subcircuit testing $E(w)=0$. Using these subcircuits, $C_0(w)$ evaluates every equality atom directly and checks $\Phi$; for each inequality atom $E\ge0$, a weak row checks $(2t_E-1)E(w)\ge0$ while $C_0(w)$ rules out $t_E=0\wedge E(w)=0$, so $t_E=0$ forces $E(w)<0$ (Appendix~\ref{app:compile}, Theorem~\ref{detail:lem:normalforms}).

\paragraph*{Stage 2: From a weak row system to Restricted Turning Walk.}
Given a weak row system with circuit $C_0(w)$ and weak rows $F_1(w),\ldots,F_k(w)$, we want accepted choice vectors $b\in\{0,1\}^n$ to correspond to witnesses $w$ satisfying $g_{\mathrm{acc}}(w)=1$ and $F_1(w),\ldots,F_k(w)\ge0$. Each level~$i$ of Turning Walk only selects between two fixed steps using one bit $b_i$ and cannot evaluate $C_0(w)$ on its own. Writing $b=(b_{\mathrm{aux}},x)$, we let $x$ guess $w$ together with all first-half walk bits, use the second half (with auxiliary wire and slack bits $b_{\mathrm{aux}}$) to enforce a Boolean circuit $C_{\mathrm{chk}}(x)=1$ validating $g_{\mathrm{acc}}(w)=1$ and every walk bit via $r_{\mathrm{final}}(b)=1$, and design the first half so that under any valid $x$ it reaches $\Ree z=c\,F_j(w)$ (for a common constant $c>0$) upright at the $j$-th mark (Figure~\ref{fig:stride-pair}):

\begin{figure}[!htb]
\centering
\includegraphics[width=.98\linewidth]{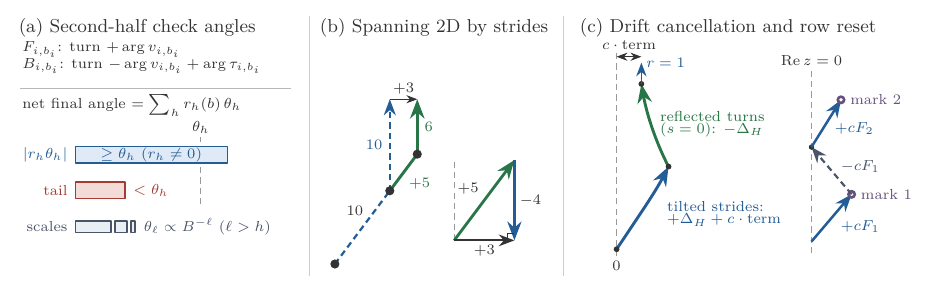}
\caption{Main ideas of Stage~2: (a)~second-half turns cancel $\arg v_{i,b_i}$ and weight gate residuals $r_h(b)$ by geometrically decaying angles $\theta_h$, so no tail can cancel the first nonzero error; (b)~adjusting strides along two nonparallel directions shifts the endpoint purely horizontally at fixed height; (c)~mirroring the turn sequence with zero stride adjustment cancels base-stride drift $\pm\Delta_H$, and $-F_j$ resets $\Ree z$ to $0$ between rows.}\label{fig:stride-pair}
\end{figure}

\begin{itemize}
\item \emph{Enforcing any Boolean circuit on $x$ (second half).}
Because all marks precede $T$ and positions after $T$ are unconstrained, the second half can check an arbitrary polynomial-size circuit $C_{\mathrm{chk}}(x)$ without disturbing any marked state. First, setting $B_{i,a}=(\overline{v_{i,a}}\,\tau_{i,a},0)$ for unit rotations $\tau_{i,a}\in\Q[\ii]\cap S^1$ cancels every first-half turn $v_{i,b_i}/|v_{i,b_i}|$ unconditionally, leaving $r_{\mathrm{final}}(b)=\prod_{i=1}^n\tau_{i,b_i}$. Next, we introduce in $b_{\mathrm{aux}}$ one choice bit per internal wire of $C_{\mathrm{chk}}(x)$ and one slack bit $s$ per AND gate ($z=u\wedge v\iff u+v-2z-s=0$ over $\{0,1\}$, carried by prepended levels with straight first-half steps $(1,0)$). This rewrites $C_{\mathrm{chk}}(x)=1$ as bounded integer linear equations $r_h(b)=0$ ($h=0,1,\ldots$) on $b=(b_{\mathrm{aux}},x)$. Weighting equation~$h$ by a tiny rational unit rotation of angle $\theta_h\approx\delta B^{-h}$ for a sufficiently large constant base $B$ ensures that all later equations $\ell>h$ combined have total angle smaller than $\theta_h$ and cannot cancel the first nonzero residual $r_h(b)$ (Figure~\ref{fig:stride-pair}(a); Lemma~\ref{detail:lem:angle-code}). Thus $\exists\,b_{\mathrm{aux}}:r_{\mathrm{final}}(b_{\mathrm{aux}},x)=1$ if and only if $C_{\mathrm{chk}}(x)=1$, and any $b=(b_{\mathrm{aux}},x)$ with $r_{\mathrm{final}}(b)=1$ satisfies $C_{\mathrm{chk}}(x)=1$.
\item \emph{Turning a length product into a horizontal shift (first half).}
With $C_{\mathrm{chk}}(x)$ validating $x$, our goal is to build for each signed product $h\prod_e|u_e|^{\alpha_e}$ of $F_j(w)$ ($h\in\Z$, $\alpha_e\in\{0,1\}$) an upright-to-upright \emph{term gadget} that shifts $\Ree z$ by $c\cdot h\prod_e|u_e|^{\alpha_e}$ with zero approximation error (so chaining gadgets simply adds their horizontal shifts, even when $F_j(w)=0$). Because strides must be rational, the irrational factors $|u_e|$ can enter only through turns, which multiply complex numbers and hence multiply lengths: pre-rotating each $u_e$ rationally to a tiny-angle $v_e\in\Q[\ii]$ with $|v_e|=|u_e|$ keeps every step nearly vertical (Lemma~\ref{detail:lem:normalize}), and turning by the selected $v_e$'s ($\alpha_e=1$) reaches orientation $U=G/|G|$ for a Gaussian integer $G\in\Z[\ii]$ whose length $|G|$ is a fixed integer multiple of $\prod_e|u_e|^{\alpha_e}$. Orientation $U=G/|G|$ still puts $|G|$ in the denominator, so a rational step at orientation $U$ cannot yield $|G|$; however, displacing by the conjugate vector $h\overline G$ in local coordinates rotated by $U$ produces $(G/|G|)(h\overline G)=h|G|^2/|G|=h|G|$ in global coordinates, an exact horizontal shift of $h|G|$ (for $G=2+\ii$, matching edge vector $(2,1)$ in Figure~\ref{fig:sqrt-pocket}, $(2+\ii)(2-\ii)/\sqrt5=\sqrt5$). Finally, whereas $h\overline G$ is a $w$-dependent 2D vector, each step only chooses between two fixed 1D forward strides; we therefore adjust strides at two nonparallel orientations ($U$ and one fixed tiny rational tilt from $U$) to span 2D (Figure~\ref{fig:stride-pair}(b)), using bits in $x$ (checked by $C_{\mathrm{chk}}(x)$) to sum signed power-of-two adjustments into a tiny rational multiple of $h\overline G$ in those local coordinates.
\item \emph{Canceling base-stride drift and resetting between rows (first half).}
Because each first-half step actually advances by $H+s_{i,a}$, the tiny adjustments $s_{i,a}$ create the desired shift $c\cdot h\prod_e|u_e|^{\alpha_e}$, but stepping by the large base stride $H$ while tilted also sweeps the walk sideways by an unwanted drift $\Delta_H$. To keep the adjustment shift while canceling $\Delta_H$, we undo the turns back to upright and immediately replay the vertical-axis reflection of the turn sequence (conjugating every turn, with $s=0$): each tilted step is matched by an unadjusted step of length $H$ at the opposite tilt, so their sideways $H$-drifts cancel step by step and the gadget returns to orientation $1$ (Figure~\ref{fig:stride-pair}(c); Lemma~\ref{detail:lem:term-gadget}). Because each term gadget starts and ends upright, chaining the gadgets of $F_j$ adds their shifts to reach $\Ree z=c\,F_j(w)$ at the $j$-th mark (a straight step with $b_i=0$ enforced by $C_{\mathrm{chk}}(x)$), and running $-F_j$ after each nonfinal row subtracts the same shift to reset $\Ree z$ to $0$ before $F_{j+1}$ (Appendix~\ref{app:compile}, Lemma~\ref{detail:lem:compiler}).
\end{itemize}

\section{From Restricted Turning Walk to Connected Polygon Assembly}\label{sec:construction}\label{sec:forcing-main}

We now realize any instance of Restricted Turning Walk (Definition~\ref{set:paired-data}) as a
one-chamber $\CONN$ instance and sketch why every feasible assembly must follow the
intended assembly. Full coordinates, clearance certificates, and forcing proofs appear in
Appendices~\ref{app:construction} and~\ref{app:forcing}.

\begin{lemma}[Realizing Restricted Turning Walk]\label{lem:paired-realization}
Given an instance of Restricted Turning Walk (Definition~\ref{set:paired-data}), one can construct in deterministic polynomial time an instance of $\CONN$ consisting of a frame and $P=2n+2$ non-frame polygons (with $O(P^2)$ rational vertices in total and at most $560$ per non-frame polygon) that admits a connected assembly if and only if the walk has an accepting choice $b\in\{0,1\}^n$.
\end{lemma}

\begin{figure}[!htbp]
\centering
\includegraphics[width=.98\linewidth]{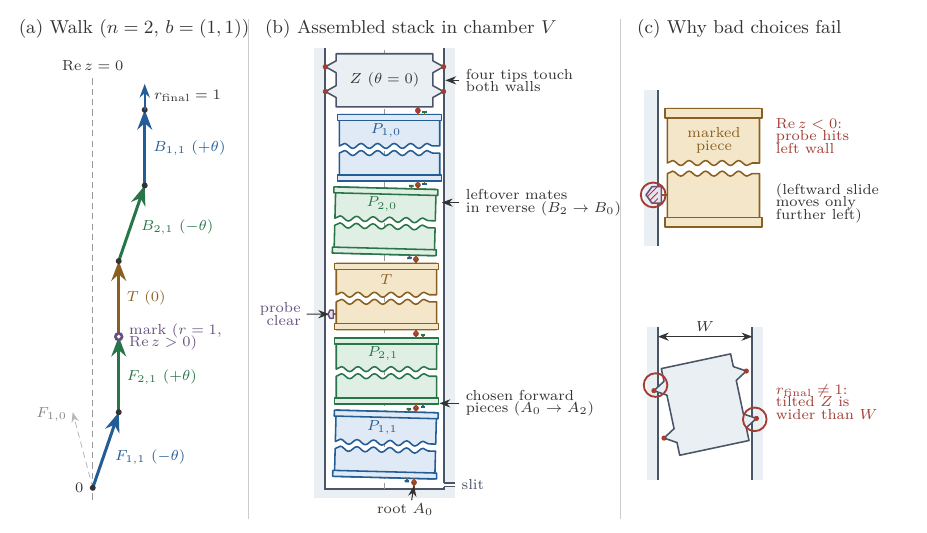}
\caption{Compiling a small Restricted Turning Walk into $\CONN$ (angles and clearances exaggerated): (a)~an $n=2$ walk accepted under $b=(1,1)$; (b)~the resulting feasible assembly inside chamber $V$, stacking $P_{1,1},P_{2,1}$ below $T$ (whose probe clears the left wall since $\Ree z>0$) and the leftover mates $P_{2,0},P_{1,0}$ in reverse order above $T$ so $Z$ arrives upright; (c)~violating $\Ree z\ge0$ (or sliding further left) drives a probe into the left wall, and any $r_{\mathrm{final}}(b)\ne1$ tilts $Z$ wider than $W$.}
\label{fig:one-chain}
\end{figure}

\paragraph*{Pieces, chamber, and angle-tagged ports.}
At a high level, one large frame confines $P=2n+2$ tall pieces inside a narrow vertical chamber $V$ so they can neither sit side by side nor tilt by more than a tiny angle, forcing them to stack vertically from a floor connector up to a wide terminal piece $Z$ (Figures~\ref{fig:card-frame} and~\ref{fig:one-chain}). Small V-shaped boundary connectors (\emph{ports}) at the ends of the pieces carry distinct tiny angle tilts (\emph{angle tags}) larger than a piece's angular slack inside $V$, so two pieces can become parallel and share a segment only at a matched output--input port pair. Five elements implement this design (full coordinates and clearance margins appear in Appendix~\ref{app:construction} and Table~\ref{tab:dimension-roles}):

\begin{figure}[!htbp]
\centering
\includegraphics[width=.84\linewidth]{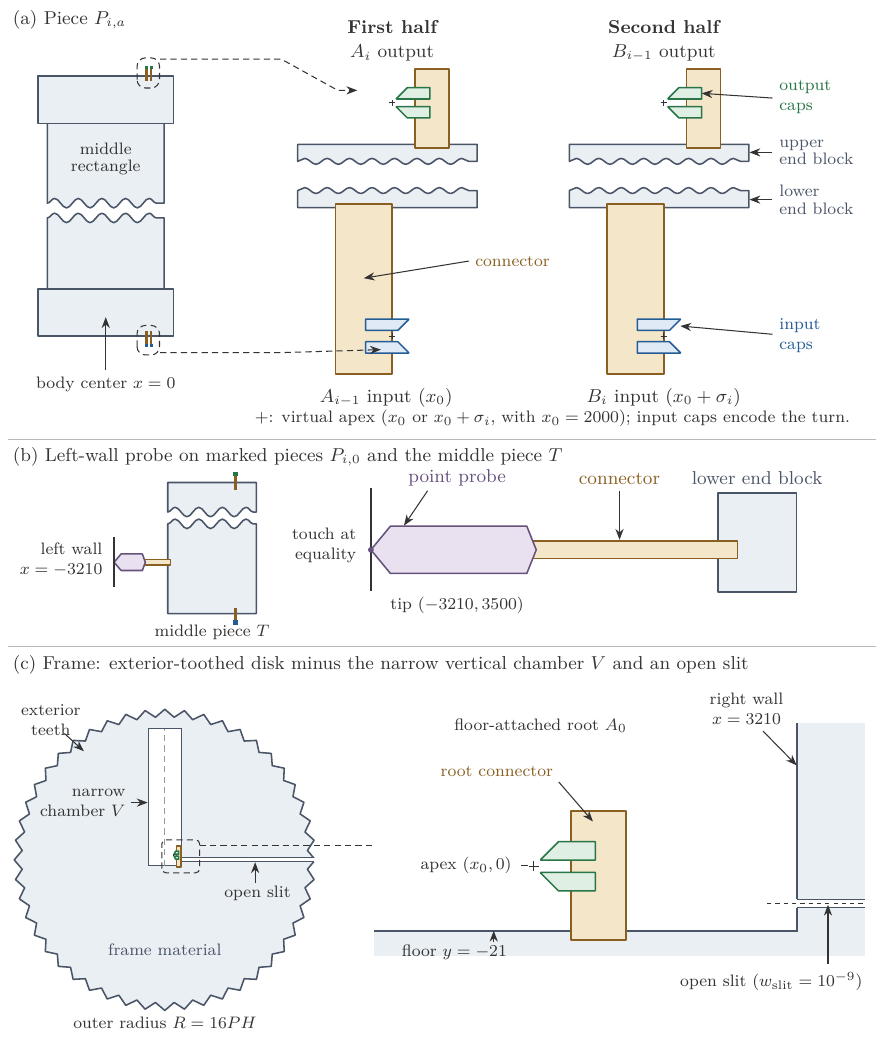}
\caption{Polygons of the one-chamber construction (tiny angle tags omitted at this scale): (a)~piece $P_{i,a}$ with four
ports at $x_0=2000$ and $x_0+\sigma_i$ with $\sigma_i=(-1)^i\cdot200$; (b)~the probe on each marked piece $P_{i,0}$ and on the middle piece
$T$, meeting the left wall in the equality case; (c)~toothed frame with chamber $V$, slit,
and root port $A_0$.}
\label{fig:card-frame}
\end{figure}

\begin{figure}[!htbp]
\centering
\includegraphics[width=.82\linewidth]{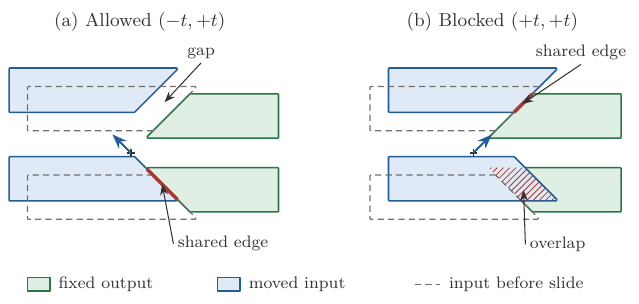}
\caption{Input translation ($t>0$) from the common virtual apex: (a)~lower-facet slide $(-t,+t)$ separates the upper facets; (b)~upper-facet slide $(+t,+t)$ overlaps the lower caps.}
\label{fig:port-sliding}
\end{figure}

\begin{itemize}
\item \emph{Toothed frame.}
Because every $\CONN$ polygon must be simple (without holes), we form the frame from an $O(P^2)$-vertex exterior-toothed disk by carving out a narrow vertical chamber $V$ of width $W\ll H$ (with a floor root port $A_0$ placed off-center so pieces rotated by $\pi$ miss it) connected to the outside by an ultra-narrow slit (Figure~\ref{fig:card-frame}(c)). Every non-frame piece is everywhere thicker than both the tooth depth and the slit width and has only obtuse convex corners, so any exterior or slit contact would push piece interior into the frame (Appendix~\ref{app:toolkit}, Lemmas~\ref{lem:component-union} and~\ref{lem:enclosure}).
\item \emph{Tall bodies.}
Each of the $P=2n+2$ non-frame pieces has a body of height about $H$ and width slightly below $W$ (exceeding $W/2$), with a slightly narrower middle rectangle between wider end blocks (keeping the long vertical middle sides clear of the walls; Figure~\ref{fig:card-frame}(a)). Inside $V$, two pieces cannot sit side by side, and every piece's tilt modulo $\pi$ is $O(W/H)\ll\varepsilon$ with tightly pinned horizontal position.
\item \emph{V-ports.}
Each choice piece $P_{i,a}$ ($1\le i\le n$, $a\in\{0,1\}$) carries bottom-to-top forward V-ports $(A_{i-1},A_i)$ of stride $H+s_{i,a}$ and turn $\arg v_{i,a}$, and laterally offset bottom-to-top return V-ports $(B_i,B_{i-1})$ of stride $H$ and turn $\arg w_{i,1-a}$ (alternating the offset by level parity keeps unused ports clear of adjacent pieces; Figure~\ref{fig:card-frame}(a)). Rotating the input port by $-\arg v$ in local coordinates while keeping the output port unrotated ensures that aligning the input port rotates the piece through $\arg v$. Each V-port consists of two rational convex caps whose mating $\pm45^\circ$ facets are oriented along rational directions (preserving rational vertices even when $\arg v$ is irrational; Lemma~\ref{lem:local-ports}) and confine any interior-disjoint relative input shift $\delta=(\delta_x,\delta_y)$ maintaining mating-facet contact to the leftward cone $\delta_x\le-|\delta_y|$ (Figure~\ref{fig:port-sliding}).
\item \emph{Middle piece, probes, and terminal.}
The middle piece $T$ connects $A_n$ to $B_n$ with zero turn. Both $T$ and each marked piece $P_{i,0}$ ($i\in M_{\mathrm{mark}}$) carry a pointed left-wall probe whose tip touches the left wall when upright at zero horizontal shift, testing $\Ree z\ge0$ (Figure~\ref{fig:card-frame}(b); $P_{i,1}$ has no probe, avoiding wall collision in its shifted return position). Terminal $Z$ has input $B_0$ (zero turn) and four wall tips spanning width $W$ across two heights (shifted slightly right so a final leftward port slide can absorb two-sided walk drift), fitting only when $Z$ is strictly upright.
\item \emph{Angle tags.}
Assigning distinct angle tags given by tiny rational unit rotations (with pairwise angular gap exceeding $\varepsilon\gg O(W/H)+|\arg v|$) to each port label $A_0,\ldots,A_n,B_0,\ldots,B_n$ and to each piece's non-port end edges ensures that inside $V$, distinct polygons can share a segment only at matched output--input V-port facets (vertical side contacts at angle $0$ are ruled out by width and convexity in Appendix~\ref{app:forcing}).
\end{itemize}

\paragraph*{Forcing the intended assembly.}
\begin{lemma}[Forcing the assembly]\label{lem:chain}\label{lem:cut}\label{lem:terminal}
In any feasible assembly of the frame (fixed in chamber coordinates) and
the $P$ non-frame pieces: (1)~every non-frame piece lies inside $V$ nearly
upright ($|\theta|=O(W/H)\ll\varepsilon$), and the positive-length segment-contact graph
is a directed path from the floor root $A_0$ to $Z$ using only matched
output--input V-ports; (2)~for some $b=(b_1,\ldots,b_n)\in\{0,1\}^n$, this path stacks $P_{1,b_1},\ldots,P_{n,b_n}$ in order below $T$ and the remaining mates $P_{n,1-b_n},\ldots,P_{1,1-b_1}$ in order above $T$ (Figure~\ref{fig:one-chain}(b)); and (3)~the terminal $Z$ is strictly upright ($\theta=0$).
\end{lemma}

\begin{proof}[Proof sketch]
(1)~Exterior confinement and angle tags restrict contacts to matched V-ports; fitting each wide body inside $V$ keeps its tilt tiny enough that upright ports stay on the root's side of the chamber centerline while ports rotated by $\pi$ stay on the opposite side, and body width $>W/2$ forbids branching. (2)~Using all $P$ pieces from $A_0$ to $Z$ ($B_0$) forces the path through $T$ ($A_n\to B_n$) and hence, for each $1\le i\le n$, across the port-index cut $\{0,\ldots,i-1\}\mid\{i,\ldots,n\}$ both before and after $T$. Since only $P_{i,0}$ and $P_{i,1}$ have ports on both sides of this cut and connecting $A_{i-1}\to B_{i-1}$ or $B_i\to A_i$ does not cross it, one piece must go $A_{i-1}\to A_i$ below $T$ and the other $B_i\to B_{i-1}$ above $T$. (3)~Any nonzero tilt $|\theta|=O(W/H)$ widens $Z$'s four-tip span beyond $W$ (Figure~\ref{fig:one-chain}(c); Appendix~\ref{app:forcing}).
\end{proof}

\paragraph*{Soundness, completeness, and vertex count.}
\emph{Soundness.} Lemma~\ref{lem:chain} yields a choice $b\in\{0,1\}^n$ for which $Z$ is strictly upright ($\theta=0$). Because matched positive-length V-port contacts lock every piece's orientation without angular slack, $\theta=0$ at $Z$ forces $r_{\mathrm{final}}(b)=1$; by Condition~(3) of Definition~\ref{set:paired-data}, every marked piece sits below $T$ upright (as does $T$) and carries a left-wall probe. At zero slide, the $j$-th piece's input port sits at ideal walk position $z_j$ (relative to the root), placing an upright probe's tip at distance $\Ree z_j$ to the right of the left wall, so staying disjoint from the wall directly tests $\Ree z_j\ge0$. Joint sliding cannot help an unaccepted choice pass this test: each joint $\ell$ has only a tiny global tilt ($|\phi|\ll\pi/4$), so the V-port cone $\delta_x\le-|\delta_y|$ forces every joint slide $e_\ell$ to shift subsequent pieces only leftward ($\Ree e_\ell\le0$), requiring $\Ree z_j+\sum_{\ell=0}^{j-1}\Ree e_\ell\ge0$ and hence $\Ree z_j\ge0$ (Figure~\ref{fig:one-chain}(c)).

\emph{Completeness and vertex count.} Conversely, for an accepting choice $b$, placing all pieces below $Z$ at their zero-slide positions keeps them clear of the walls and one another (Lemmas~\ref{lem:drift} and~\ref{lem:clearance}), and a tiny leftward slide at the joint below $Z$ absorbs the endpoint's residual drift $|\Ree z|<5\varepsilon$ (Lemma~\ref{lem:drift}) to seat $Z$ upright against both walls (Appendix~\ref{app:forcing}, Lemma~\ref{detail:lem:paired-realization}). Each non-frame polygon is a tree union of at most $24$ convex $6$-, $7$-, and $8$-gons with at most $560$ vertices (Appendix~\ref{app:construction}, Lemma~\ref{lem:pieces}).

\begin{proof}[Proof of Theorem~\ref{thm:main}]
Theorem~\ref{thm:upper} gives $\CONN\preceq_m\PLLETR$; composing
Lemma~\ref{lem:compiler} with Lemma~\ref{lem:paired-realization} gives
$\PLLETR\preceq_m\CONN$.
\end{proof}
\FloatBarrier

\section{Consequences, Variants, and Restricted Settings}\label{sec:consequences}

From Theorem~\ref{thm:main} we relate $\CONN$ to $\PSqrtSum$ and $\mathsf{CH}$,
establish equivalence with the reflection and hole-free variants, and
contrast translations only with convex pieces; omitted proofs are in
Appendix~\ref{app:consequences}.

\begin{corollary}[Planar square-root comparisons and $\mathsf{CH}$]\label{cor:root-sign}\label{cor:ch}
$\PSqrtSum\preceq_m\CONN$ and $\CONN\in\NP^{\PSqrtSum}$, and hence
$\CONN\in\NP\iff\PSqrtSum\in\NP$. Moreover, $\CONN$ is $\NP$-hard and lies
in $\NP^{\PosSLP}\subseteq\mathsf{CH}$; in particular, $\CONN$ is not
$\exists\R$-hard unless $\exists\R\subseteq\NP^{\PosSLP}$.
\end{corollary}
\begin{proof}[Proof sketch]
For a $\PSqrtSum$ comparison $\sum_t c_t\sqrt{a_t^2+b_t^2}\ge0$, list the
pairs $(a_t,b_t)$ and use the $\PLLETR$ formula
$\bigwedge_t(x_t\ge0\wedge x_t^2=a_t^2+b_t^2)\wedge(\sum_t c_tx_t\ge0)$.
Conversely, given a $\PLLETR$ instance, guess a witness $w$ of Theorem~\ref{lem:normalforms}
with $g_{\mathrm{acc}}(w)=1$. Each row term contains a product of listed
lengths. Since the $u_e$ are Gaussian integers,
\[
 \prod_e |u_e|^{\alpha_e}
 =\left|\prod_e u_e^{\alpha_e}\right|=|a+\ii b|=\sqrt{a^2+b^2}.
\]
Multiplication gives the integers $a,b$ with polynomial bit length, so each
row is a single $\PSqrtSum$ query.
Because Lemma~\ref{lem:zero} yields $\overline{\PSqrtSum}\preceq_m\PSqrtSum$
(map zero sums to a fixed no-instance and negate nonzero sums),
$\PSqrtSum\in\NP$ implies $\PSqrtSum\in\NP\cap\mathsf{coNP}$, collapsing
$\NP^{\PSqrtSum}$ to $\NP$. Boolean satisfiability reduces to $\PLLETR$
with the single listed pair $(1,0)$ (domain $\{-1,1\}$), so
Theorem~\ref{thm:main} makes $\CONN$ $\NP$-hard. Reducing $\PSqrtSum$ to $\PosSLP$ places
$\CONN$ in $\NP^{\PosSLP}\subseteq\mathsf{CH}$~\cite{allender}.
\end{proof}

\begin{theorem}[Reflections and simple-polygon unions]\label{thm:variants}
The variants of $\CONN$ obtained by (1)~allowing reflections
($R_i\in\mathrm{O}(2)$), (2)~requiring the union $\bigcup_i Q_i$ to be a
simple polygon (equivalently, requiring a connected assembly whose union has
connected complement $\R^2\setminus\bigcup_i Q_i$), or (3)~imposing both
(1) and~(2) are all polynomial-time many-one equivalent to $\CONN$ and to
$\PLLETR$. Moreover, a single reduction from $\PLLETR$ witnesses hardness for all of
(1)--(3) with the same piece and vertex bounds as Theorem~\ref{thm:main},
and on every yes-instance its pieces can be added one at a time so that each
meets the preceding union in a single positive-length boundary segment.
\end{theorem}
\noindent The proof appears in Appendix~\ref{sec:variants-app}.

\begin{theorem}[Translations only]\label{cor:translations}
Restricted to translations only, $\CONN$ is strongly $\NP$-complete, even
for simple polygons whose vertices lie on a polynomially bounded integer
grid (via a direct reduction from \prob{3-Partition}~\cite{gareyjohnson}).
\end{theorem}

\begin{figure}[!htb]
\centering
\includegraphics[width=.72\linewidth]{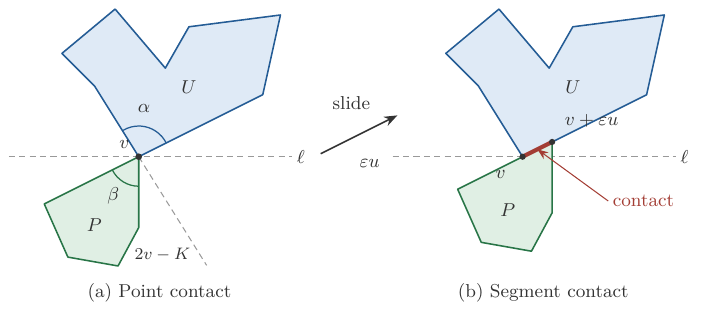}
\caption{The smallest angle of the next piece fits into the opposite
wedge at an exposed vertex. A short slide creates the red shared segment.}
\label{fig:convex}
\end{figure}

\begin{theorem}[Convex pieces]\label{thm:convex}
Every finite nonempty family of positive-area convex polygons admits
translations and proper rotations placing them with pairwise disjoint
interiors so that their union is a simple polygon. Moreover, adding the pieces one at
a time, each new piece can meet the preceding union in a single
positive-length segment.
\end{theorem}
\begin{proof}
Insert the pieces in nonincreasing order of their smallest interior angle.
Inductively the current union $U$ is simple and every convex angle of $U$
is at least the smallest angle $\beta$ of the next piece $P$. Choose a
supporting line $\ell$ that touches $U$ only at a vertex $v$. The interior
wedge $K$ of $U$ at $v$ has angle $\alpha\ge\beta$. Place the new piece
with its $\beta$-vertex at $v$, inside the opposite wedge $2v-K$, aligning one of its edges with the
extension of the edge of $U$ leaving $v$ in the unit direction $u$
(Figure~\ref{fig:convex}). Initially the two polygons meet only at $v$.
Translating $P$ by $\varepsilon u$ for a sufficiently small $\varepsilon>0$
creates the shared segment $[v,v+\varepsilon u]$. Near $v$ the interiors lie on opposite sides
of the edge; away from $v$ there is positive clearance by compactness.
The union is again simple. Both ends of the shared segment are now reflex,
so all remaining convex angles are inherited and are at least $\beta$.
\end{proof}

\paragraph*{Open problems.}
Two questions remain open: (1)~whether $\CONN$ is $\NP^{\PSqrtSum}$-hard
(closing the gap between $\PSqrtSum$ and $\NP^{\PSqrtSum}$), and
(2)~whether $\CONN$ with rotations remains $\NP$-hard and
$\PSqrtSum$-hard on polynomially bounded integer grids (our reduction uses
exponential denominators from the rotations $\tau_{i,a}$ of
Section~\ref{sec:compilation}).

\bibliography{references}

\begin{thebibliography}{10}

\bibitem{packing}
Mikkel Abrahamsen, Tillmann Miltzow, and Nadja Seiferth.
\newblock Framework for {$\exists\mathbb{R}$}-completeness of two-dimensional
  packing problems.
\newblock {\em TheoretiCS}, 3:Article 11, 2024.
\newblock URL: \url{https://theoretics.episciences.org/13474}, \href
  {https://doi.org/10.46298/theoretics.24.11}
  {\path{doi:10.46298/theoretics.24.11}}.

\bibitem{allender}
Eric Allender, Peter B{\"u}rgisser, Johan Kjeldgaard-Pedersen, and Peter~Bro
  Miltersen.
\newblock On the complexity of numerical analysis.
\newblock {\em SIAM Journal on Computing}, 38(5):1987--2006, 2009.
\newblock URL: \url{https://people.cs.rutgers.edu/~allender/papers/slp.pdf},
  \href {https://doi.org/10.1137/070697926} {\path{doi:10.1137/070697926}}.

\bibitem{commonedge-nesting}
K.~Vijay Anand and A.~Ramesh Babu.
\newblock Heuristic and genetic approach for nesting of two-dimensional
  rectangular shaped parts with common cutting edge concept for laser cutting
  and profile blanking processes.
\newblock {\em Computers \& Industrial Engineering}, 80:111--124, 2015.
\newblock \href {https://doi.org/10.1016/j.cie.2014.11.018}
  {\path{doi:10.1016/j.cie.2014.11.018}}.

\bibitem{commonshape}
Mutsunori Banbara, {Shin-ichi} Minato, Hirotaka Ono, and Ryuhei Uehara.
\newblock On the computational complexity of generalized common shape puzzles.
\newblock In {\em SOFSEM 2024: Theory and Practice of Computer Science}, volume
  14519 of {\em Lecture Notes in Computer Science}, pages 55--68. Springer,
  2024.
\newblock \href {https://doi.org/10.1007/978-3-031-52113-3_4}
  {\path{doi:10.1007/978-3-031-52113-3_4}}.

\bibitem{besicovitch}
A.~S. Besicovitch.
\newblock On the linear independence of fractional powers of integers.
\newblock {\em Journal of the London Mathematical Society}, s1-15(1):3--6,
  1940.
\newblock \href {https://doi.org/10.1112/jlms/s1-15.1.3}
  {\path{doi:10.1112/jlms/s1-15.1.3}}.

\bibitem{bloemer}
Johannes Bl{\"o}mer.
\newblock Computing sums of radicals in polynomial time.
\newblock Technical Report B 93-13, Freie Universit{\"a}t Berlin, Fachbereich
  Mathematik und Informatik, August 1993.
\newblock URL:
  \url{https://www.inf.fu-berlin.de/inst/pubs/tr-b-93-13.abstract.html}.

\bibitem{cabello}
Sergio Cabello, Erik~D. Demaine, and G{\"u}nter Rote.
\newblock Planar embeddings of graphs with specified edge lengths.
\newblock {\em Journal of Graph Algorithms and Applications}, 11(1):259--276,
  2007.
\newblock \href {https://doi.org/10.7155/jgaa.00145}
  {\path{doi:10.7155/jgaa.00145}}.

\bibitem{cheng}
Qi~Cheng, Xianmeng Meng, Celi Sun, and Jiazhe Chen.
\newblock Bounding the sum of square roots via lattice reduction.
\newblock {\em Mathematics of Computation}, 79(270):1109--1122, 2010.
\newblock \href {https://doi.org/10.1090/S0025-5718-09-02304-7}
  {\path{doi:10.1090/S0025-5718-09-02304-7}}.

\bibitem{symmetric}
Erik~D. Demaine, Matias Korman, Jason~S. Ku, Joseph S.~B. Mitchell, Yota
  Otachi, Andr{\'e} van Renssen, Marcel Roeloffzen, Ryuhei Uehara, and Yushi
  Uno.
\newblock Symmetric assembly puzzles are hard, beyond a few pieces.
\newblock {\em Computational Geometry}, 90:101648, 2020.
\newblock \href {https://doi.org/10.1016/j.comgeo.2020.101648}
  {\path{doi:10.1016/j.comgeo.2020.101648}}.

\bibitem{eisenbrand}
Friedrich Eisenbrand, Matthieu Haeberle, and Neta Singer.
\newblock An improved bound on sums of square roots via the subspace theorem.
\newblock In {\em 40th International Symposium on Computational Geometry (SoCG
  2024)}, volume 293 of {\em Leibniz International Proceedings in Informatics
  (LIPIcs)}, pages 54:1--54:8. Schloss Dagstuhl -- Leibniz-Zentrum f{\"u}r
  Informatik, 2024.
\newblock URL:
  \url{https://drops.dagstuhl.de/entities/document/10.4230/LIPIcs.SoCG.2024.54},
  \href {https://doi.org/10.4230/LIPIcs.SoCG.2024.54}
  {\path{doi:10.4230/LIPIcs.SoCG.2024.54}}.

\bibitem{etessami}
Kousha Etessami and Mihalis Yannakakis.
\newblock On the complexity of {Nash} equilibria and other fixed points.
\newblock {\em SIAM Journal on Computing}, 39(6):2531--2597, 2010.
\newblock URL:
  \url{https://homepages.inf.ed.ac.uk/kousha/nash_focs07_full_j_spec_issue_sub.pdf},
  \href {https://doi.org/10.1137/080720826} {\path{doi:10.1137/080720826}}.

\bibitem{ggj}
Michael~R. Garey, Ronald~L. Graham, and David~S. Johnson.
\newblock Some {NP}-complete geometric problems.
\newblock In {\em Proceedings of the 8th Annual ACM Symposium on Theory of
  Computing (STOC 1976)}, pages 10--22. ACM, 1976.
\newblock \href {https://doi.org/10.1145/800113.803626}
  {\path{doi:10.1145/800113.803626}}.

\bibitem{gareyjohnson}
Michael~R. Garey and David~S. Johnson.
\newblock {\em Computers and Intractability: A Guide to the Theory of
  {NP}-Completeness}.
\newblock W. H. Freeman, 1979.

\bibitem{commonedge-paths}
Qirui Hu, Zhiwei Lin, Jianzhong Fu, and Congcong Luan.
\newblock Optimizing cutting sequences and paths for common-edge nested parts.
\newblock {\em Computer-Aided Design}, 164:Article 103610, 2023.
\newblock \href {https://doi.org/10.1016/j.cad.2023.103610}
  {\path{doi:10.1016/j.cad.2023.103610}}.

\bibitem{kayalsaha}
Neeraj Kayal and Chandan Saha.
\newblock On the sum of square roots of polynomials and related problems.
\newblock {\em ACM Transactions on Computation Theory}, 4(4):Article 9, 2012.
\newblock \href {https://doi.org/10.1145/2382559.2382560}
  {\path{doi:10.1145/2382559.2382560}}.

\bibitem{mulzerrote}
Wolfgang Mulzer and G{\"u}nter Rote.
\newblock Minimum-weight triangulation is {NP}-hard.
\newblock {\em Journal of the ACM}, 55(2):11:1--11:29, 2008.
\newblock \href {https://doi.org/10.1145/1346330.1346336}
  {\path{doi:10.1145/1346330.1346336}}.

\bibitem{papadimitriou}
Christos~H. Papadimitriou.
\newblock The {Euclidean} travelling salesman problem is {NP}-complete.
\newblock {\em Theoretical Computer Science}, 4(3):237--244, 1977.
\newblock \href {https://doi.org/10.1016/0304-3975(77)90012-3}
  {\path{doi:10.1016/0304-3975(77)90012-3}}.

\bibitem{qianwang}
Jianbo Qian and Cao~An Wang.
\newblock How much precision is needed to compare two sums of square roots of
  integers?
\newblock {\em Information Processing Letters}, 100(5):194--198, 2006.
\newblock \href {https://doi.org/10.1016/j.ipl.2006.05.002}
  {\path{doi:10.1016/j.ipl.2006.05.002}}.

\bibitem{schaefer}
Marcus Schaefer.
\newblock Complexity of some geometric and topological problems.
\newblock In {\em Graph Drawing (GD 2009)}, volume 5849 of {\em Lecture Notes
  in Computer Science}, pages 334--344. Springer, 2010.
\newblock \href {https://doi.org/10.1007/978-3-642-11805-0_32}
  {\path{doi:10.1007/978-3-642-11805-0_32}}.

\end{thebibliography}

\section*{AI Statement}
Large language models, specifically ChatGPT (OpenAI), Gemini (Google), and
Claude (Anthropic), were used substantially in developing this work, including
formulating the $\PLLETR$ characterization, designing and simplifying the
gadgets and reductions, and revising the exposition. AI coding agents were also
used extensively to construct the Lean formalization, write constant-checking
scripts, and draft TikZ illustrations. The authors take full responsibility for
the contents of this paper.

\newpage
\appendix
\section{Contact trees and canonical translations}\label{app:upper}
We give the contact-graph, rotation, translation-polytope, and
length-factorization arguments used in Section~\ref{sec:upper}.
\begin{definition}[Alignment of a contact tree]\label{def:contact-tree}
Nonzero Gaussian integers $z_i$ align the tree if $z_1=1$ and
$z_j\chi$ is a negative real multiple of $z_i\psi$ on every tree edge
$(i,j)$. The recurrence in Section~\ref{sec:upper} gives the standard
alignment. All alignments of that tree give the same unit rotations.
\end{definition}
\begin{lemma}[Segment-contact graph; Lemma~\ref{lem:graph}]\label{detail:lem:graph}
For a finite nonempty family of positive-area, interior-disjoint simple
polygons, the union interior is connected if and only if the graph
joining pairs that share a positive-length boundary segment is connected.
\end{lemma}
\begin{proof}
At a relative interior point of a shared segment away from all boundary
vertices, the incident polygons occupy opposite half-neighborhoods.
Their union contains a disk there, connecting their interiors. Each
simple polygon has connected interior, so for a connected contact graph
the union $U$ of the piece interiors lies in one component of the union
interior. Every point of the union interior has a disk neighborhood
inside the union interior, and this disk meets $U$; hence the union
interior is connected.

Conversely an open connected subset of the plane is polygonally path
connected. A path in the union interior between piece-interior points
can be perturbed in small disks to avoid the finitely many polygon
vertices, noncollinear edge intersections, and isolated boundary contacts,
and to cross remaining edges transversely. This includes a vertex
surrounded by several pieces: if it belongs to the union interior,
a disk around it lies in that interior, and the punctured disk is
connected, so the path can avoid its center. A change of piece then occurs
at an interior point of overlapping collinear edges, hence at a
positive-length shared segment. This gives a path in the contact graph
between any two pieces.
\end{proof}

\begin{lemma}[Rotations; Lemma~\ref{lem:rotations}]\label{detail:lem:rotations}
If a normalized instance has a connected assembly, then it has a connected
assembly $P_i\mapsto t_i+\omega_iP_i$, where
$\omega_1,\ldots,\omega_n$ are the rotations of a contact tree such that,
for each tree edge, the placed copies of $\psi$ and $\chi$ share a
positive-length segment.
\end{lemma}
\begin{proof}
Suppose the placements $t_i+R_iP_i$ form a connected assembly.
Applying one rigid motion to all pieces, we may take $R_1=1$.
By Lemma~\ref{detail:lem:graph} the positive-length contacts contain a spanning
tree $T$, which we root at $1$; for each tree edge from $i$ to $j$ choose
edges $\psi$ of $P_i$ and $\chi$ of $P_j$ whose placed copies share a
positive-length segment. Near a relative interior point of that segment
the two pieces lie on opposite sides, and each lies to the left of its
counterclockwise boundary, so $R_i\psi$ and $R_j\chi$ are antiparallel.
Hence $R_j=-R_i\psi\overline\chi/|\psi\overline\chi|$, and descending the
tree gives $R_i=\omega_i$ for this contact tree.
\end{proof}

The rotations of Lemma~\ref{detail:lem:rotations} come from a contact tree. Once
they are fixed, the translations can be chosen as rational linear
combinations of the lengths $|z_1|=1,|z_2|,\ldots,|z_n|$ of the standard
alignment; we prove this in Section~\ref{sec:canonical}.

\begin{theorem}[Canonical assemblies; Theorem~\ref{thm:canonical}]\label{detail:thm:canonical}
If a normalized $\CONN$ instance $P_1,\ldots,P_n$ has a connected
assembly, it has one of the form $P_i\mapsto t_i+\omega_iP_i$, where
$\omega_1,\ldots,\omega_n$ are the rotations of a contact tree and, for
the standard alignment $z_1,\ldots,z_n$ of that tree and
$\boldsymbol\mu=(|z_1|,\ldots,|z_n|)^{\top}$, every coordinate of every
$t_i$ equals $r^{\top}\boldsymbol\mu$ for a rational vector $r$ of
polynomial bit length.
\end{theorem}

\subsection{The translation polytope}\label{sec:polytope}

With the rotations fixed, the remaining conditions concern the
translations.

\begin{definition}[Translation polytope; Definition~\ref{def:polytope}]\label{detail:def:polytope}
Fix a contact tree of a normalized instance $P_1,\ldots,P_n$ and
Gaussian integers $z_1,\ldots,z_n$ aligning it, with rotations
$\omega_i$ and vector $\boldsymbol\mu$. A \emph{choice of sides} selects
a side of $\Delta$ or of $\Delta'$ for each pair of triangulation triangles
$\Delta\subseteq P_i$ and $\Delta'\subseteq P_j$ with $i\ne j$. Identify
each translation $t_i\in\C$ with its two real coordinates, put $t_1=0$,
and write $p'=t_i+\omega_ip$ for a point $p$ of $P_i$. The
\emph{translation polytope} $Q\subseteq\R^{2n-1}$ of these data is the
set of $x=(t_2,\ldots,t_n,\zeta)$ satisfying the following constraints.
\begin{itemize}
\item \emph{Contacts.} For each tree edge from $i$ to $j$, with
 $g_\parallel=z_i\psi$ and $g_\perp=\ii z_i\psi$,
 \[
  g_\perp\cdot a'=g_\perp\cdot c',\qquad
  g_\parallel\cdot a'+\zeta\le g_\parallel\cdot c',
  \qquad
  g_\parallel\cdot d'+\zeta\le g_\parallel\cdot b'.
 \]
\item \emph{Separation.} For each triangle pair whose chosen side
 $\sigma$ belongs to, say, $\Delta\subseteq P_i$ and starts at a vertex
 $v$, with $g=-\ii z_i\sigma$,
 $g\cdot q'\ge g\cdot v'$ for every vertex $q$ of
 $\Delta'$; a side of $\Delta'$ is handled symmetrically.
\item \emph{Margin.} $0\le\zeta\le1$.
\end{itemize}
\end{definition}

In the separation constraint, $g$ is an
outward normal of the placed side $\omega_i\sigma$ of the placed triangle
$\Delta$, because $\Delta$ lies to the left of its counterclockwise
sides. Every constraint compares inner products of placed vertices
with a Gaussian integer $g$, and for an input vertex $p$ of $P_i$ placed
at $p'=t_i+\omega_ip$,
\[
 g\cdot p'
 =g\cdot t_i
  +\frac{\Ree(\overline gz_ip)}{|z_i|^2}\,|z_i|
\]
has integer coefficients of $t_i$ and a rational multiple of $|z_i|$ as
constant. Writing each equality as two inequalities therefore gives
$Q=\{x:Ax\ge B\boldsymbol\mu\}$ with an integer matrix $A$ and a rational
matrix $B$, computable in polynomial time from the contact tree, the
$z_i$, and the choice of sides.

\begin{lemma}[Polytope characterization; Lemma~\ref{lem:polytope}]\label{detail:lem:polytope}
Fix a contact tree of a normalized instance $P_1,\ldots,P_n$ and
Gaussian integers aligning it, and let
$Q=\{x:Ax\ge B\boldsymbol\mu\}$ be its translation polytope for a choice
of sides.
\begin{enumerate}
\item $Q$ is bounded.
\item If $Q$ contains a point with $\zeta>0$, then its translations give a
 connected assembly $P_i\mapsto t_i+\omega_iP_i$.
\item Let $P_i\mapsto t_i+\omega_iP_i$ be a connected assembly in
 which, for each tree edge, the placed copies of $\psi$ and $\chi$ share
 a positive-length segment. Then for some choice of sides, the
 translation polytope contains a point with $\zeta>0$.
\item $Q$ contains a point with $\zeta>0$ if and only if some set $I$ of
 $2n-1$ rows with $A_I$ nonsingular gives
 $x^I=A_I^{-1}B_I\boldsymbol\mu$ with $Ax^I\ge B\boldsymbol\mu$ and
 $x^I_\zeta>0$.
\end{enumerate}
\end{lemma}
\begin{proof}
For $n=1$ the tree and the triangle pairs are empty and $Q=[0,1]$; the
arguments below cover this case.

For a tree edge from $i$ to $j$, the vector $\omega_j\chi$ is a negative
real multiple of $g_\parallel$, so both placed edges are orthogonal to
$g_\perp$. The contact equality therefore says that the two placed edges
are collinear, and their projections onto $g_\parallel$ are the intervals
from $g_\parallel\cdot a'$ to $g_\parallel\cdot b'$
and from $g_\parallel\cdot d'$ to
$g_\parallel\cdot c'$. Two collinear edges overlap in a segment
of positive length exactly when both contact inequalities hold with some
$\zeta>0$.

(1) For a tree edge from $i$ to $j$ and $\zeta\ge0$, the two contact
inequalities bound $g_\parallel\cdot t_j$ from both sides by
affine functions of $t_i$, and the equality fixes
$g_\perp\cdot t_j$. Since $g_\parallel,g_\perp$ span $\R^2$,
$t_j-t_i$ is bounded. Starting from $t_1=0$ and descending the tree bounds
every $t_i$, and $\zeta\le1$.

(2) Place $P_i$ as $t_i+\omega_iP_i$. If two pieces had intersecting
interiors, this intersection would be a nonempty open set. In each polygon
the union of the triangle interiors is open and dense in the interior, so
two triangles of different pieces would have intersecting interiors,
contradicting the chosen weak separation. Thus the pieces have disjoint
interiors. For every tree edge the placed edges are collinear and overlap
in a segment of positive length. Hence the contact graph contains $T$ and
is connected, and Lemma~\ref{detail:lem:graph} shows that the union interior is
connected.

(3) Translating all pieces by $-t_1$, we may assume $t_1=0$. The placed
triangles of different pieces have disjoint interiors. Two
convex polygons with disjoint interiors are weakly separated along a
normal of one of their sides, since the sides of their Minkowski
difference come from the two polygons; choose the sides accordingly. For
every tree edge the placed edges share a positive-length segment, so they
are collinear and both contact inequalities hold with some $\zeta>0$.
Taking $\zeta$ as the minimum of these slacks and $1$ gives a point of the
translation polytope with $\zeta>0$.

(4) If $Q$ contains a point with $\zeta>0$, then by (1) it is a nonempty
polytope, so $\zeta$ attains its positive maximum at a vertex. At a vertex
the active rows span $\R^{2n-1}$, so a set $I$ of $2n-1$ active rows with
$A_I$ nonsingular gives the vertex as $x^I=A_I^{-1}B_I\boldsymbol\mu$.
Conversely, any such $I$ with $Ax^I\ge B\boldsymbol\mu$ and $x^I_\zeta>0$
gives a point of $Q$ with $\zeta>0$.
\end{proof}

\subsection{Canonical assemblies}\label{sec:canonical}\label{sec:localize}

The theorem follows from Lemma~\ref{detail:lem:rotations} and the
characterization of the translation polytope.

\begin{proof}[Proof of Theorem~\ref{detail:thm:canonical}]
Lemma~\ref{detail:lem:rotations} gives a connected assembly whose rotations come
from a contact tree with positive-length tree contacts. By
Lemma~\ref{detail:lem:polytope}(3), its translation polytope $Q$ for the
standard alignment and some choice of sides contains a point with $\zeta>0$, and by
Lemma~\ref{detail:lem:polytope}(4) some set $I$ of rows gives such a point
$x^I=A_I^{-1}B_I\boldsymbol\mu$. By Lemma~\ref{detail:lem:polytope}(2), the
translations of $x^I$ give a connected assembly with the same rotations.
Gaussian elimination over $\Q$ computes the rational matrix $A_I^{-1}B_I$
in polynomial time, so its rows have polynomial bit length.
\end{proof}

Checking a canonical assembly therefore needs only signs of rational
linear forms in $\boldsymbol\mu$.

\begin{corollary}[Sign tests; Theorem~\ref{cor:tests}]\label{detail:cor:tests}
There are a number $K$ computable from a normalized instance and a
polynomial-time algorithm with the following property. A
\emph{certificate} $c$ consists of a contact tree, a choice of sides, and
a set $I$ of $2n-1$ indices from $\{1,\ldots,K\}$. On a certificate the
algorithm either rejects or outputs rational vectors
$r_1,\ldots,r_K,r_*\in\Q^n$, and the instance is accepted if and only
if some certificate is not rejected and satisfies
\[
 r_\ell^{\top}\boldsymbol\mu\ge0\quad(1\le\ell\le K),\qquad
 r_*^{\top}\boldsymbol\mu>0.
\]
\end{corollary}
\begin{proof}
Let $K$ be the number of rows of the translation polytope, which depends
only on the instance. The algorithm uses the standard alignment and
rejects unless $T$ is a spanning tree, all chosen edges and sides belong
to the stated polygons and triangles, and $A_I$ is nonsingular. Otherwise
it computes $A$, $B$, and $A_I^{-1}B_I$, and outputs the rows
$r_\ell^{\top}$ of $AA_I^{-1}B_I-B$, so that
$(Ax^I-B\boldsymbol\mu)_\ell=r_\ell^{\top}\boldsymbol\mu$, and the row
$r_*^{\top}$ of $A_I^{-1}B_I$ giving $x^I_\zeta$. The tests thus say that
$x^I$ lies in the translation polytope and has $\zeta>0$. If the instance
is accepted, the proof of Theorem~\ref{detail:thm:canonical} provides a
certificate that passes. Conversely, a certificate that passes gives a
connected assembly by Lemma~\ref{detail:lem:polytope}(2).
\end{proof}

After clearing denominators, every test of Corollary~\ref{detail:cor:tests}
compares with zero a sum $\sum_{i=1}^nh_i|z_i|$ with integers $h_i$, a
planar square-root sum since every $z_i$ is a Gaussian integer.
Sections~\ref{sec:assembly-story}--\ref{sec:forcing-main} show
conversely that connected assemblies can express such comparisons.

\begin{lemma}[Lengths of a contact tree; Lemma~\ref{lem:lengths}]\label{detail:lem:lengths}
Fix a contact tree of a normalized instance with boundary edge vectors
$u_1,\ldots,u_m$ and standard alignment $z_1,\ldots,z_n$, and let $N_{ie}$ be the number of times the edge with
index $e$ occurs as $\psi$ or $\chi$ on the tree path from $1$ to $i$.
Then
\[
 |z_i|=\kappa_i\prod_{e=1}^m|u_e|^{\alpha_{ie}},\qquad
 \kappa_i=\prod_{e=1}^m|u_e|^{2\lfloor N_{ie}/2\rfloor},\qquad
 \alpha_{ie}=N_{ie}\bmod2,
\]
where each $\kappa_i$ is a positive integer, and $N_{ie}$, $\kappa_i$,
and $\alpha_{ie}$ are computable from the contact tree in polynomial
time.
\end{lemma}
\begin{proof}
By the recurrence $z_j=-z_i\psi\overline\chi$ of the standard alignment,
$z_i$ is, up to sign, the product of the edge vectors
$\psi$ and the conjugate edge vectors $\overline\chi$ on the path from $1$
to $i$, at most $2(n-1)$ factors. Since $|\overline\chi|=|\chi|$, this
gives $|z_i|=\prod_e|u_e|^{N_{ie}}$, and splitting each exponent into its
even part and its parity gives the stated form. Each $|u_e|^2$ is an
integer, and $N_{ie}\le2(n-1)$, so $\kappa_i$ is an integer of polynomial
bit length.
\end{proof}

\begin{proof}[Proof of the second part of Theorem~\ref{thm:upper}]
Given a $\CONN$ instance, normalize it in deterministic polynomial time as in
Definition~\ref{def:normalized} to obtain $n$ triangulated integer polygons and
list all $m$ boundary edge vectors $u_1,\ldots,u_m\in\Z[\ii]\setminus\{0\}$
(independent of the certificate). Any spanning tree has path lengths at most
$n-1$, so for every contact tree the standard alignment $z_1,\ldots,z_n$, the
factors $\kappa_i$ of Lemma~\ref{detail:lem:lengths}, the integer matrix $A$,
and the integer numerators $(B_{\mathrm{int}})_{\ell i}=|z_i|^2 B_{\ell i}$ in
$g\cdot p'=g\cdot t_i+\Ree(\overline gz_ip)|z_i|^{-2}|z_i|$ have bit lengths
bounded by a fixed polynomial in the normalized instance size. Moreover, for
any nonsingular $(2n-1)\times(2n-1)$ submatrix $A_I$, the integer determinant
$\Delta=\det A_I\ne0$ and adjugate $X_I=\operatorname{adj}(A_I)$ satisfy
$A_IX_I=\Delta I$ (hence $A_I^{-1}=\Delta^{-1}X_I$), and Hadamard's inequality
bounds the bit lengths of $\Delta$ and every entry of $X_I$ by a fixed
polynomial in the instance size.

Let a fixed-length binary witness $w$ encode a contact tree $T$ with tree
depths in $\{0,\ldots,n-1\}$ (forcing acyclicity), $z_1,\ldots,z_n$,
$(\kappa_i,\alpha_{ie})$, a choice of sides, $2n-1$ row indices
$I\subseteq\{1,\ldots,K\}$, a nonzero integer $\Delta$, and an integer matrix
$X_I$, all padded to two's-complement width exceeding the worst-case product
bounds below. A uniform polynomial-size division-free circuit $C(w)$ checks
the tree/depth, alignment, and $(\kappa_i,\alpha_{ie})$ recurrences together
with $\Delta\ne0$ and $A_IX_I=\Delta I$ (setting $g_{\mathrm{acc}}(w)=0$ on
failure). Writing $D=\prod_{q=1}^n|z_q|^2\in\Z_{>0}$ and
$(B_{\mathrm{sc}})_{\ell i}=(B_{\mathrm{int}})_{\ell i}\prod_{q\ne i}|z_q|^2=DB_{\ell i}\in\Z$,
we have
\begin{align*}
 |\Delta|D\,(AA_I^{-1}B_I-B)&=\operatorname{sgn}(\Delta)\bigl(AX_I(B_{\mathrm{sc}})_I-\Delta B_{\mathrm{sc}}\bigr)\in\Z^{K\times n},\\
 |\Delta|D\,(A_I^{-1}B_I)_\zeta&=\operatorname{sgn}(\Delta)\bigl(X_I(B_{\mathrm{sc}})_I\bigr)_\zeta\in\Z^{1\times n}.
\end{align*}
Multiplying column $i$ ($1\le i\le n$) by $\kappa_i$ inside $C(w)$ and pairing
it with selector wires $(\alpha_{ie})_{e=1}^m$ produces $K$ weak rows and one
strict row over $u_1,\ldots,u_m$ whose values equal $|\Delta|D\,r_\ell^{\top}\boldsymbol\mu$
and $|\Delta|D\,r_*^{\top}\boldsymbol\mu$. Since $|\Delta|D>0$ whenever
$g_{\mathrm{acc}}(w)=1$, acceptance of the resulting length-product row system
is equivalent to acceptance of the $\CONN$ instance by
Corollary~\ref{detail:cor:tests}.
\end{proof}

\section{Exact comparisons and compilation into motions}\label{app:compile}
The proofs below give the zero test, the uniform drift bounds, and the
construction of the Restricted Turning Walk instance in Section~\ref{sec:compilation}.
\begingroup
\setlength{\emergencystretch}{4em}
\begin{lemma}[Exact zero without factorization; Lemma~\ref{lem:zero}]\label{detail:lem:zero}
Given positive integers $D_t$ and rationals $c_t$ in binary, one can decide
in deterministic polynomial time whether $\sum_t c_t\sqrt{D_t}=0$.
\end{lemma}
\begin{proof}
Put two radicands in the same group if $D_tD_s$ is an integer square.
Integer square root tests this relation in polynomial time. It is
precisely equality of their classes in $\Q^\times/\Q^{\times2}$ (equality up
to rational square factors), so it
is an equivalence relation. For a representative $D_s$,
\[
 \sum_{t\sim s}c_t\sqrt{D_t}
 =\frac{\sqrt{D_s}}{D_s}
   \sum_{t\sim s}c_t\operatorname{isqrt}(D_tD_s),
\]
where $\operatorname{isqrt}(N)=\lfloor\sqrt N\rfloor$. Each coefficient sum on the right is rational and computable exactly
with polynomial bit length.

The square roots of integers from pairwise distinct classes of
$\Q^\times/\Q^{\times2}$ are linearly independent over $\Q$; after
reduction to squarefree parts this is a special case of
Besicovitch~\cite{besicovitch}
(see also Bl\"omer~\cite{bloemer} for deterministic polynomial-time zero
testing of general radical sums). Apply this independence statement to
the group representatives: the original sum is zero exactly when every
grouped rational coefficient is zero. The algorithm uses only integer
square roots and rational arithmetic; it never computes a squarefree
factorization.
\end{proof}

\begin{theorem}[Boolean-choice normal form; Theorem~\ref{lem:normalforms}]\label{detail:lem:normalforms}
From a $\PLLETR$ instance one can compute in deterministic polynomial time an
equivalent length-product row system (Definition~\ref{def:rows}) without a
strict row: nonzero
Gaussian integers $u_1,\ldots,u_m$ and a polynomial-size Boolean circuit
$C$ with outputs $g_{\mathrm{acc}}(w)$, $h_{jt}(w)$, and
$\alpha_{jte}(w)$ defining rows $F_j(w)$ as in \eqref{eq:rows}.
\end{theorem}
\begin{proof}
\emph{Step 1: Degenerate cases and parity reduction of monomials.}
If the common domain is empty while there are variables, take $u_1=1$,
$F_1=0$ (a single zero term), and $g_{\mathrm{acc}}=0$. If there are no variables, evaluate the constant
formula and use the same data with $g_{\mathrm{acc}}$ equal to its truth value.
Otherwise set $u_e=a_e+\ii b_e$ for each input pair in
Definition~\ref{def:root}. In the witness $w$, guess for each variable an index $k_i\in\{1,\ldots,m\}$ and
sign $\sigma_i\in\{-1,1\}$, representing
$x_i=\sigma_i|u_{k_i}|$. Invalid indices force $g_{\mathrm{acc}}=0$; the circuit may
use arbitrary default values on those guesses. Duplicate descriptions
of a listed length are harmless.

Put $d_e=|u_e|^2$. For a monomial $c\prod_i x_i^{\nu_i}$, set
$N_e=\sum_{i:k_i=e}\nu_i$. Its value is exactly
\begin{equation}\label{eq:parity}
 \left(c\prod_i\sigma_i^{\nu_i}
          \prod_ed_e^{\lfloor N_e/2\rfloor}\right)
          \prod_e|u_e|^{N_e\bmod2}.
\end{equation}
For total degree $d_{\mathrm{tot}}$, the coefficient has bit length
$O(\operatorname{bitlen}|c|+d_{\mathrm{tot}}\max_e\operatorname{bitlen}d_e+1)$.
Unary exponents make this polynomial. Each atom therefore has an exact
expression $E(w)$ as a sum of selected length products, with its
original number of terms.

\emph{Step 2: Exact zero flags and signed row inequalities.}
The circuit also computes the exact zero flag $Z_E(w)$ of each atom.
Writing $\alpha_{te}(w)\in\{0,1\}$ for the parity exponent $N_e\bmod2$ of
term~$t$ in \eqref{eq:parity}, form the integer radicand
$D_t=\prod_{e:\alpha_{te}(w)=1}d_e$ (whose bit length is bounded by
$\sum_{e=1}^m\operatorname{bitlen}(d_e)$, hence polynomial) and run the
polynomial-time test of Lemma~\ref{detail:lem:zero} inside the circuit.
All integers involved have polynomial bit length.
For an order atom $E\ge0$, include in $w$ a proposed truth bit $t_E\in\{0,1\}$ and add the
single row
\[
 (2t_E-1)E\ge0,
\]
using one extra signed bit to represent negated coefficients when $t_E=0$.
When $t_E=1$, this row requires $E\ge0$; when $t_E=0$, it requires
$E\le0$. Exclude the latter case when $Z_E=1$ by forcing $g_{\mathrm{acc}}=0$.
Thus a valid false guess requires $E<0$.
An equality atom has truth value $Z_E$.
The output $g_{\mathrm{acc}}$ is one exactly when the index tests and zero exclusions
pass and the input Boolean formula is true on the proposed atom values.
When all rows hold and $g_{\mathrm{acc}}=1$, every proposed atom truth value
matches the actual atom, so the input Boolean formula is satisfied.
Conversely, any satisfying assignment over $\mathcal L$ encodes valid index/sign
bits and the true order-atom bits $t_E$ (taking $t_E=1$ whenever $E\ge0$), giving
a witness $w$ with $g_{\mathrm{acc}}(w)=1$ and $(2t_E-1)E(w)\ge0$ on every row.

\emph{Step 3: Uniform circuit compilation.}
Use a single zero term for an empty expression and a single zero row
if there are no order atoms. Standard polynomial-time integer
computations compile uniformly into polynomial-size Boolean circuits,
preserving acceptance in both directions.
\end{proof}

We next establish the uniform prefix drift bounds stated after Definition~\ref{set:paired-data} (used in Appendices~\ref{app:construction} and~\ref{app:forcing}).

\begin{lemma}[Uniform motion bounds]\label{lem:drift}
Under Definition~\ref{set:paired-data}, let $(z,r)$ be the state after any $j$
steps of any choice. Then $|\arg r|\le 4P\varepsilon^4<4\varepsilon^3$,
$|\Ree z|<5\varepsilon$ and $|\Ima z-jH|<2\varepsilon$. 
\end{lemma}
\begin{proof}
There are fewer than $P$ steps. Write $\eta=4P\varepsilon^4$ for the total absolute turn bound. Base strides contribute at most $PH\eta=4\cdot10^{-6}\varepsilon$ horizontally and lose at most $PH\eta^2/2=8\cdot10^{-13}\Lambda^{-4}<\varepsilon$ vertically.
Stride adjustments contribute less than $\varepsilon$ in either coordinate, giving $|\Ree z|<2\varepsilon<5\varepsilon$ and $|\Ima z-jH|<2\varepsilon$.
\end{proof}

\subsection{Stage 2: compiling weak row systems into Restricted Turning Walk}
\label{sec:word-compile}\label{sec:arith}\label{sec:rotation-code}

We first prove the two standalone rotation lemmas (Lemmas~\ref{detail:lem:normalize} and~\ref{detail:lem:angle-code}),
then establish the single-term gadget (Lemma~\ref{detail:lem:term-gadget}) and combine it with Theorem~\ref{detail:lem:normalforms} to prove Lemma~\ref{detail:lem:compiler}.

\begin{lemma}[Rational angle adjustment]\label{detail:lem:normalize}
For $u\in\Z[\ii]\setminus\{0\}$ and an integer $M\ge4$, a rational
unit rotation $\chi_0$ can be computed in polynomial time such that
$v=\chi_0u$ satisfies
\[
 |v|=|u|,\qquad |\arg v|\le4/M.
\]
The bit lengths of $\chi_0,v$ are polynomial in those of $u,M$.
\end{lemma}
\begin{proof}
A quarter-turn $G\in\{1,\ii,-1,-\ii\}$ gives
$u'=Gu=a'+\ii b'$ with $a'>0$ and $a'\ge|b'|$.
Put $d=|u|^2$ and
\begin{equation}\label{eq:p}
 p(s)=\frac{1-s^2+2\ii s}{1+s^2},\qquad
 r=\frac{\operatorname{isqrt}(M^2d)}M,\qquad
 t=-\frac{b'}{r+a'},\qquad \chi_0=p(t)G.
\end{equation}
The rational map $p(s)$ has norm one. The ideal parameter
$t_*=-b'/(\sqrt d+a')$ rotates $u'$ to the positive real axis.
Since $\sqrt d-1/M<r\le\sqrt d$ and $r\ge3/4$,
\[
 |t-t_*|\le\frac{\sqrt d-r}{r+a'}<2/M.
\]
The map $2\arctan t$ is $2$-Lipschitz, proving the angle bound.
Integer square root and the rational operations have polynomial
bit complexity.
\end{proof}

\begin{lemma}[Rotation code for a Boolean circuit]
\label{detail:lem:angle-code}\label{lem:integer-control}
Given a Boolean circuit $C:\{0,1\}^{n_0}\to\{0,1\}$ (over constants, NOT, and two-input AND gates, with $|C|$ total inputs and gates) and an integer $M\ge4$, one can compute in time polynomial in the encoding length of $C$ and $\log M$ an integer $0\le n_{\mathrm{aux}}\le2|C|$ and rational unit rotations $\tau_{i,a}\in\Q[\ii]\cap S^1$ ($1\le i\le n=n_{\mathrm{aux}}+n_0$, $a\in\{0,1\}$) with $|\arg\tau_{i,a}|\le1/M$ such that for every $x\in\{0,1\}^{n_0}$, writing $b=(b_{\mathrm{aux}},x)$,
\[
 \Bigl(\exists\,b_{\mathrm{aux}}\in\{0,1\}^{n_{\mathrm{aux}}}:\ \prod_{i=1}^n\tau_{i,b_i}=1\Bigr)
 \iff C(x)=1.
\]
\end{lemma}
\begin{proof}
\emph{Step 1: Bounded affine integer residuals.}
Introduce one representative bit for every wire of $C$ (including its $n_0$ inputs) and give each gate its own output wire; the two input wires of an AND gate may coincide.
For each AND gate $z=u\wedge v$, introduce a check bit $s$ and impose
$u+v-2z-s=0$, which over $\{0,1\}$ holds if and only if $z=u\wedge v$ and
$s=u+v-2z$. NOT gates, constants $\eta\in\{0,1\}$, input bindings ($1\le i\le n_0$, linking input wire $z_i$ to $b_{n_{\mathrm{aux}}+i}=x_i$), and acceptance impose $u+z-1=0$, $z-\eta=0$,
$b_{n_{\mathrm{aux}}+i}-z_i=0$, and
$g_{\mathrm{acc}}-1=0$, respectively. Collecting all wire-representative bits ($|C|$ bits) and
AND-check bits (at most $|C|$ bits) into $b_{\mathrm{aux}}\in\{0,1\}^{n_{\mathrm{aux}}}$ (so $n_{\mathrm{aux}}\le2|C|$) yields
$N_{\mathrm{eq}}\ge1$ affine residuals
\[
 r_h(b)=c_h+\sum_{i=1}^n a_{hi}b_i\qquad(0\le h<N_{\mathrm{eq}})
\]
with $|c_h|\le1$, $|a_{hi}|\le2$,
and $r_h(b)\in[-3,2]$ for every $b\in\{0,1\}^n$, whose common zeros
correspond precisely to valid accepting evaluations of $C(x)=1$.

\emph{Step 2: Geometrically decaying rational unit rotations.}
For each row $h$, assign its constant $c_h$ to one participating bit. Write $f_{hi}(a)=a_{hi}a$, adding $c_h$ only for that bit. Then $r_h(b)=\sum_i f_{hi}(b_i)$ and $\sum_i|f_{hi}(b_i)|\le |c_h|+\sum_i|a_{hi}|$. Put $S_{\mathrm{rot}}=1+\sum_{h=0}^{N_{\mathrm{eq}}-1}\bigl(|c_h|+\sum_{i=1}^n|a_{hi}|\bigr)$
and $\delta=\frac{1}{4MS_{\mathrm{rot}}}\le\frac{1}{16}$. Using the rational
unit rotation $p(s)$ from \eqref{eq:p}, set for $0\le h<N_{\mathrm{eq}}$
\[
 t_h=\delta 16^{-h},\qquad
 \tau_{i,a}=\prod_{h=0}^{N_{\mathrm{eq}}-1}p(t_h)^{f_{hi}(a)}.
\]
Writing $\theta_h=\arg p(t_h)=2\arctan t_h\in[t_h,2t_h]$, each $\tau_{i,a}$
has angle magnitude at most $2\delta S_{\mathrm{rot}}<1/M$, and for every
$b\in\{0,1\}^n$ one has $\prod_{i=1}^n\tau_{i,b_i}=\prod_{h=0}^{N_{\mathrm{eq}}-1}
p(t_h)^{r_h(b)}$ with $\sum_{h=0}^{N_{\mathrm{eq}}-1}|r_h(b)|\theta_h\le2\delta S_{\mathrm{rot}}
<1<2\pi$. Thus $\prod_{h=0}^{N_{\mathrm{eq}}-1}p(t_h)^{r_h(b)}=1$ requires
$\sum_{h=0}^{N_{\mathrm{eq}}-1}r_h(b)\theta_h=0$. If $h$ is the first index with
$r_h(b)\ne0$, its term has magnitude at least $t_h$, whereas
$\sum_{\ell=h+1}^{N_{\mathrm{eq}}-1}|r_\ell(b)|\theta_\ell\le6\sum_{\ell>h}t_\ell\le
\frac{6}{15}t_h<t_h$ (any integer base $\ge8$ in place of $16$ works identically), so later terms cannot cancel it. Hence the product
equals $1$ if and only if $r_0(b)=\cdots=r_{N_{\mathrm{eq}}-1}(b)=0$. Both $n_{\mathrm{aux}}$
and $N_{\mathrm{eq}}$ are linear in $|C|+n_0$, and each $p(t_h)$ has $O(h+\operatorname{bitlen}\delta)$
bits, so each product $\tau_{i,a}$ has polynomial bit length.
\end{proof}

\begin{lemma}[Tiny-angle gadget for a single length-product term]\label{detail:lem:term-gadget}
Given nonzero Gaussian integers $u_1,\ldots,u_m$, an integer $M=2^K\ge4$ ($K\ge2$ in unary), a signed bit-width $L\ge1$ in unary, and a rational scale $T_{\mathrm{off}}>0$, one can compute in polynomial time a positive integer $Q$ (depending only on $u_1,\ldots,u_m,M$), a sequence of $N$ first-half step pairs $F_{i,a}=(v_{i,a},s_{i,a})$ with $|\arg v_{i,a}|\le2/M$, a Boolean circuit computing a choice vector $y(h,\alpha)\in\{0,1\}^N$ from any signed $L$-bit integer $h$ and selector bits $\alpha\in\{0,1\}^m$, and a positive integer $B$ such that, starting upright ($r=1$) at any base stride $H>\max_{i,a}|s_{i,a}|$, executing the sequence along $y(h,\alpha)$ returns to orientation $1$ and shifts the horizontal coordinate by $(Q/T_{\mathrm{off}})\,h\prod_{e=1}^m|u_e|^{\alpha_e}$ (independently of $H$).
Moreover, $N$, the circuit size, and $\log B$ are polynomial in the encoding length of $u_1,\ldots,u_m$, $L$, and $K$ (independent of $T_{\mathrm{off}}$), and $\sum_{i=1}^N\max_a|s_{i,a}|<B/T_{\mathrm{off}}$.
\end{lemma}
\begin{proof}
Use the rational right triangle with horizontal leg $b_M=2M$, vertical leg $a_M=M^2-1$, and hypotenuse $c_M=M^2+1$. Write $q=(a_M-\ii b_M)/c_M$, so $\ii q=(b_M+\ii a_M)/c_M$ and $|\arg q|=2\arctan(1/M)<2/M$. For any integers $R,I$ with $J=b_M I-a_M R$,
\begin{equation}\label{eq:rational-correction}
 \ii\,\frac{J}{b_M}+\ii q\,\frac{c_M R}{b_M}=R+\ii\,\frac{J+a_M R}{b_M}=R+\ii I .
\end{equation}
Thus reading $J$ along straight strides with scale $1/b_M$, turning once by $q$ to read $R$ along tilted strides with scale $c_M/b_M$, and turning back by $\overline q$ makes the stride adjustments contribute $(R+\ii I)/T_{\mathrm{off}}$ in the current local coordinates.

Apply Lemma~\ref{detail:lem:normalize} to each $u_e$ at precision $4mM$ to obtain $v_e=g_e/q_e$ ($g_e\in\Z[\ii]$, $q_e\in\Z_{>0}$) with $|v_e|=|u_e|$ and $|\arg v_e|\le1/(mM)$, and set $Q=\prod_{e=1}^m q_e$.
For input $(h,\alpha)$, a polynomial-size arithmetic circuit forms $G=Q\prod_e v_e^{\alpha_e}=\prod_e(g_e\text{ if }\alpha_e=1\text{ else }q_e)\in\Z[\ii]$, computes $h\overline G=R+\ii I$, and computes $J=b_M I-a_M R$ (since $b_M=2^{K+1}$ and $a_M=2^{2K}-1$, computing $J$ adds only shifts and additions).
Choose a signed width $L_R\ge2$ bounding all $|R|,|I|<2^{L_R-1}$ (the bit lengths of $g_e,q_e$ and $h$ sum to a polynomial in the encoding length of $u_1,\ldots,u_m$, $L$, and $K$). Since $a_M+b_M=M^2+2M-1<2M^2=2^{2K+1}$, we have $|J|<2^{L_R+2K}$, so signed width $L_J=L_R+2K+1$ suffices for $J$.
Build the $N$-level sequence as follows:
\begin{enumerate}
\item Apply the $m$ selector turns $(v_e^{\alpha_e},0)$, arriving at orientation $U=G/|G|$. Read the $L_J$ signed binary digits of $J$ on straight levels with options $(1,0)$ and $(1,2^\beta/(b_M T_{\mathrm{off}}))$ for $0\le\beta<L_J-1$, and $(1,-2^{L_J-1}/(b_M T_{\mathrm{off}}))$ for the sign bit $\beta=L_J-1$. Apply the fixed tilt $(q,0)$, read the $L_R$ signed binary digits of $R$ on straight levels with options $(1,0)$ and $(1,c_M 2^\beta/(b_M T_{\mathrm{off}}))$ for $0\le\beta<L_R-1$, and $(1,-c_M 2^{L_R-1}/(b_M T_{\mathrm{off}}))$ for the sign bit $\beta=L_R-1$, and apply the fixed untilt $(\overline q,0)$.
\item Cancel the selector turns by applying their conjugate rotations in reverse order (using the same bits $\alpha_e$). Follow this entire sequence by its reflection across the vertical axis: conjugate every turn, repeat the selector and canceling-turn bits (in the same order), and set all stride adjustments to zero.
\end{enumerate}
Let $y(h,\alpha)\in\{0,1\}^N$ supply $\alpha_e$ on each selector/canceling level, the signed binary digits of $J$ and $R$ on the digit levels, and $0$ on the fixed-turn and reflected-digit levels.
Every turn has magnitude at most $2\arctan(1/M)<2/M$ or $1/(mM)\le1/M$. Along $y(h,\alpha)$, the gadget starts and ends upright, its base-stride horizontal displacements cancel step by step (including $q,\overline q$ and their conjugates), and by \eqref{eq:rational-correction} its net horizontal displacement is $U(h\overline G)/T_{\mathrm{off}}=(Q/T_{\mathrm{off}})\,h\prod_{e=1}^m|u_e|^{\alpha_e}$, even for the empty product.
Setting $B=2^{L_R+1}M$, even for arbitrary choices the sum of maximum absolute stride adjustments is
\[
 \frac{(2^{L_J}-1)+c_M(2^{L_R}-1)}{b_M\,T_{\mathrm{off}}}
 <\frac{2M^2\cdot 2^{L_R}+2M^2\cdot 2^{L_R}}{2M\,T_{\mathrm{off}}}
 =\frac{B}{T_{\mathrm{off}}}. \qedhere
\]
\end{proof}

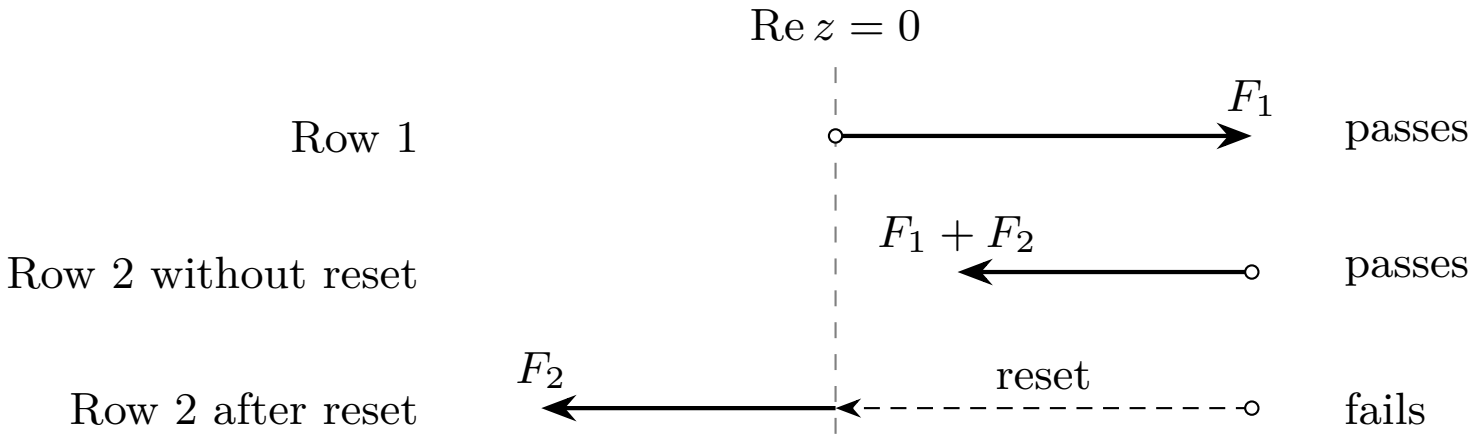
\begin{figure}[!htb]
\centering
\begin{tikzpicture}[x=4.7cm,y=1cm,font=\footnotesize,>=Stealth]
 \draw[gray,dashed] (0,-.17)--(0,2.31) node[above,text=black] {$\Ree z=0$};
 \foreach \y/\txt in {1.8/{Row 1},.9/{Row 2 without reset},0/{Row 2 after reset}}
   \node[anchor=east] at (-.56,\y) {\txt};
 \draw[->,thick] (0,1.8)--({2-sqrt(2)},1.8) node[above] {$F_1$};
 \draw[->,thick] ({2-sqrt(2)},.9)--({3-2*sqrt(2)},.9) node[above] {$F_1+F_2$};
 \draw[->,densely dashed] ({2-sqrt(2)},0)--(0,0) node[midway,above] {reset};
 \draw[->,thick] (0,0)--({1-sqrt(2)},0) node[above] {$F_2$};
 \foreach \x/\y in {0/1.8,{2-sqrt(2)}/.9,{2-sqrt(2)}/0}{\draw[fill=white] ({\x},\y) circle (1.25pt);}
 \node[anchor=west] at (.69,1.8) {passes};
 \node[anchor=west] at (.69,.9) {passes};
 \node[anchor=west] at (.69,0) {fails};
\end{tikzpicture}
\caption{Why each nonfinal row is followed by its negation: for $F_1=2-\sqrt2\ge0$ and $F_2=1-\sqrt2<0$, testing $\Ree z\ge0$ without resetting lets the false second row pass, whereas resetting to zero exposes $F_2<0$.}\label{fig:row-reset}
\end{figure}

\begin{lemma}[Compiling $\PLLETR$ into Restricted Turning Walk; Lemma~\ref{lem:compiler}]\label{detail:lem:compiler}
From any $\PLLETR$ instance one can compute in deterministic polynomial
time an equivalent instance of Restricted Turning Walk (Definition~\ref{set:paired-data}).
\end{lemma}
\begin{proof}
Apply Theorem~\ref{detail:lem:normalforms} to compute an equivalent weak row system with nonzero Gaussian integers $u_1,\ldots,u_m$, circuit $C_0$ on witness $w$, and weak rows $F_1(w),\ldots,F_k(w)$ ($m,k\ge1$, each row nonempty by Definition~\ref{def:rows}).
After each nonfinal row $F_j$ ($1\le j<k$), schedule a copy $-F_j$ with all coefficients $-h_{jt}(w)$ negated; write $S\ge1$ for the total number of scheduled terms, and fix a common signed bit-width $L\ge1$ covering all $\pm h_{jt}(w)$.
At precision $M=2^K\ge4$ ($K\ge2$) and symbolic scale $T_{\mathrm{off}}>0$, apply Lemma~\ref{detail:lem:term-gadget} to every scheduled term, inserting a marked straight level $F_{i,0}=F_{i,1}=(1,0)$ immediately after each nonfinal row $F_j$ (before its reset copy $-F_j$, Figure~\ref{fig:row-reset}), and prepend $|w|$ straight zero-adjustment levels $F_{i,0}=F_{i,1}=(1,0)$ for $w$.
Write $x=(w,b_{\mathrm{walk}})\in\{0,1\}^{n_0(K)}$ for the resulting $n_0(K)$ choice bits and $\alpha_{jt}(w)=(\alpha_{jte}(w))_{e=1}^m$, and let a Boolean circuit $C_K(x)$ verify $g_{\mathrm{acc}}(w)=1$, agreement of each gadget's bits with $y(\pm h_{jt}(w),\alpha_{jt}(w))$, and $x_i=0$ for every $i$ in the unshifted mark set $M_{\mathrm{mark},0}\subseteq\{1,\ldots,n_0(K)\}$.

By Lemma~\ref{detail:lem:term-gadget}, $n_0(K)$, $|C_K|$, and $\log B_K$ (where $B_K$ is the maximum gadget stride bound $B$) do not depend on $T_{\mathrm{off}}$ and are bounded by a fixed polynomial in the input size $s$ and $K$. Setting $P_0(K)=2(n_0(K)+2|C_K|)+2$ and $\Lambda_0(K)=10^7P_0(K)$, increment $K=2,3,\ldots$ until $M=2^K\ge\Lambda_0(K)^4$; because $\Lambda_0(K)=\mathrm{poly}(s,K)$ grows polynomially in $K$, this loop terminates in $O(\log(s+2))$ iterations, before $T_{\mathrm{off}}$ is chosen.
Now fix that $K$ and apply Lemma~\ref{detail:lem:angle-code} to $C_K$ at precision $M=2^K$ to obtain $0\le n_{\mathrm{aux}}\le2|C_K|$ and rational unit rotations $\tau_{i,a}\in\Q[\ii]\cap S^1$ ($1\le i\le n=n_{\mathrm{aux}}+n_0(K)$, $a\in\{0,1\}$) with $|\arg\tau_{i,a}|\le1/M$ such that, writing $b=(b_{\mathrm{aux}},x)$,
\[
 \Bigl(\exists\,b_{\mathrm{aux}}\in\{0,1\}^{n_{\mathrm{aux}}}:\ \prod_{i=1}^n\tau_{i,b_i}=1\Bigr)
 \iff C_K(x)=1.
\]
Put $P=2n+2\le P_0(K)$, $\Lambda=10^7P\le\Lambda_0(K)$, $\varepsilon=\Lambda^{-1}\ge\Lambda_0(K)^{-1}$ (so $1/M\le\Lambda_0(K)^{-4}\le\varepsilon^4$), $H=10^8\Lambda$, and $T_{\mathrm{off}}=4SB_K\Lambda$ (polynomial bit length).
At base stride $H$ and scale $T_{\mathrm{off}}$, prepend $n_{\mathrm{aux}}$ straight zero-adjustment levels $F_{i,0}=F_{i,1}=(1,0)$ for $b_{\mathrm{aux}}$ before the $n_0(K)$ levels above, shift the marked set to $M_{\mathrm{mark}}=\{n_{\mathrm{aux}}+i:i\in M_{\mathrm{mark},0}\}$, set $T=(1,0)$, and set $B_{i,a}=(w_{i,a},0)$ with $w_{i,a}=\overline{v_{i,a}}\,\tau_{i,a}$.

Every first-half step satisfies $|\arg v_{i,a}|\le2/M\le2\varepsilon^4<4\varepsilon^4$, and every second-half step satisfies $|\arg w_{i,a}|\le|\arg v_{i,a}|+|\arg\tau_{i,a}|\le2/M+1/M\le3\varepsilon^4<4\varepsilon^4$, giving Condition~(1) of Definition~\ref{set:paired-data}.
The total stride adjustment is $<SB_K/T_{\mathrm{off}}=\varepsilon/4<\varepsilon<H$, giving Condition~(2).
For every $b=(b_{\mathrm{aux}},x)\in\{0,1\}^n$, each second-half turn cancels $v_{i,b_i}/|v_{i,b_i}|$ unconditionally, leaving $r_{\mathrm{final}}(b)=\prod_{i=1}^n\tau_{i,b_i}$.
Whenever $r_{\mathrm{final}}(b)=1$, the equivalence above gives $C_K(x)=1$, which forces $b_i=0$ for every $i\in M_{\mathrm{mark}}$, orientation $1$ at every marked reference (Condition~(3)), and $H$-independent horizontal coordinate $(Q/T_{\mathrm{off}})F_j(w)$ at the $j$-th marked reference ($1\le j\le k$, since the negated copies $-F_j$ reset $\Ree z$ to $0$). Conversely, if $g_{\mathrm{acc}}(w)=1$ and $F_1(w),\ldots,F_k(w)\ge0$, defining $x=(w,b_{\mathrm{walk}})$ from each gadget's choice vector $y(\pm h_{jt}(w),\alpha_{jt}(w))$ and zeros on $M_{\mathrm{mark},0}$ gives $C_K(x)=1$, hence some $b_{\mathrm{aux}}$ with $r_{\mathrm{final}}(b_{\mathrm{aux}},x)=1$ and $\Ree z=(Q/T_{\mathrm{off}})F_j(w)\ge0$ at every marked reference. Since $Q/T_{\mathrm{off}}>0$, acceptance is preserved in both directions.
\end{proof}

\endgroup

\section{Local ports, non-frame polygons, and the frame}\label{app:toolkit}\label{app:construction}
We give the rational coordinates and prove the geometric properties of
the pieces drawn in Figure~\ref{fig:card-frame}.
\begingroup
\let\small\footnotesize
\subsection{Local port prototypes and convex component unions}\label{sec:toolkit}

Before assembling the non-frame pieces and frame, we establish two standalone
geometric primitives that depend neither on the piece count $P$ nor on the
chamber height $H$: rational tuned V-ports whose contacts allow sliding
only in the cone $\delta_x\le-|\delta_y|$, and a tree-union lemma for
rational convex components that preserves simple boundaries and uniform
inward-disk thickness.

\begin{setting}[Base direction alphabet]\label{set:alphabet}
Take line directions in $\R^2$ modulo $\pi$, and define the finite base
direction alphabet
\[
 \calD=\{0,\pi/2,\pm\pi/4,\pm\arctan 2\}.
\]
\end{setting}

Distinct directions in $\calD$ differ modulo $\pi$ by at least
$\arctan(1/3)>0.32$ (attained between $\pm\pi/4$ and $\pm\arctan 2$); the
directions $\pm\arctan 2$ allow chamfered obtuse corners on port caps and probe
heads while keeping all edge directions in a small finite set.

\begin{lemma}[Rational V-ports]\label{lem:local-ports}
Let $a\in\Q[\ii]\setminus\{0\}$ (specifying the possibly irrational port frame
$a/|a|$) and a rational unit rotation $g$ (specifying the piece's nonport
angle tag) satisfy $|\arg a|,|\arg g|\le10^{-6}$, and let $\calD$ be as in
Setting~\ref{set:alphabet}. Rational input and output V-ports---each
consisting of an upper and a lower convex \emph{cap} around a virtual
apex---with designated unit frame $a/|a|$ and nonport edge directions in
$\arg g+\calD$ can be constructed in polynomial time (by scaling integer
prototypes by $1/10$) with the following properties:
\begin{enumerate}
\item Relative to the apex, input caps lie in $[-14.1,8.9]\times[-9.1,9.1]$
and output caps lie in $[2.1,20.1]\times[-8.1,8.1]$ (in particular, each
cap lies within radius $41$ of its apex). Every cap's interior angles have
half-angle cotangents below $4/5$, and nonincident vertex-to-supporting-line
distances exceed $.08$.
\item In unit-frame coordinates the upper designated facet contains
heights $[3.5,8.5]$ for the input and $[3,7]$ for the output; lower
facets contain the reflected intervals. Relative to the apex (in unrotated
local coordinates), designated facets lie in $x\in[2.9,8.9]$ for the input
and $x\in[2.1,8.1]$ for the output. Input caps contain
$[-9,1]\times[3.5,8.5]$ and its reflection in their interiors;
output caps contain $[9,19]\times[2.5,7.5]$ and its reflection.
\item The input and output may use independently chosen admissible
parameter pairs $(a_{\mathrm{in}},g_{\mathrm{in}})$ and
$(a_{\mathrm{out}},g_{\mathrm{out}})$ whose designated unit frames are
aligned by the placements. At coincident apices the cap interiors are
disjoint and corresponding facets share a segment. If the input apex lies
at $\delta=(\delta_x,\delta_y)$ relative to the output apex in the common
unit frame, any corresponding-facet contact between interior-disjoint
V-ports implies $\delta_x\le-|\delta_y|$, without a lower bound on contact
length.
\end{enumerate}
\end{lemma}
\begin{proof}
\emph{Step 1: Nominal integer prototypes and exact invariants.}
Before scaling by $1/10$, take the counterclockwise upper $7$-gon outlines
\begin{align*}
 C_{\mathrm{in}}={}&((88,88),(87,90),(-139,90),(-140,89),\\[-2mm]
 &\hspace{25mm}(-140,31),(-139,30),(30,30)),\\
 C_{\mathrm{out}}={}&((200,21),(200,79),(199,80),(80,80),\\[-2mm]
 &\hspace{25mm}(22,22),(23,20),(199,20)).
\end{align*}
The input's last-to-first edge (from $(30,30)$ to $(88,88)$) and the
output edge from $(80,80)$ to $(22,22)$ are designated; both lie on
$x-y=0$ with opposite outward normals $(1,-1)$ and $(-1,1)$. Reflect across
the horizontal axis to obtain the lower caps
(Figure~\ref{fig:port-prototype}).

\begin{figure}[tbp]
\centering
\includegraphics[width=.88\linewidth]{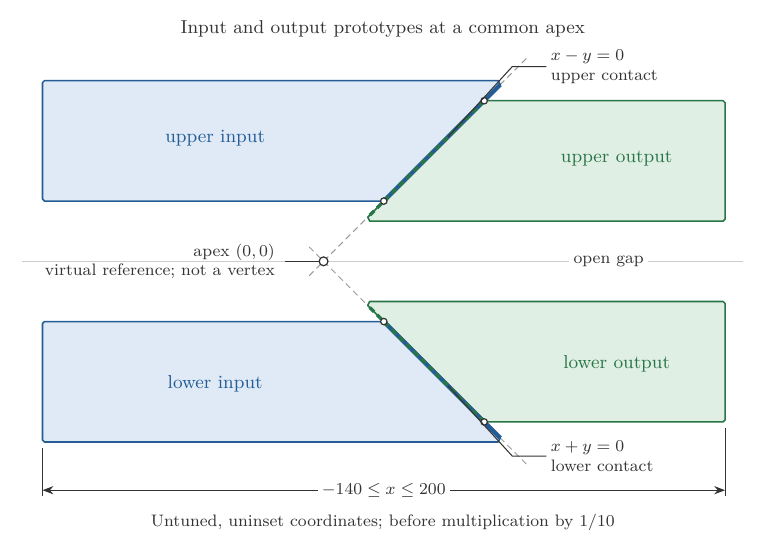}
\caption{The untagged, uninset V-port prototypes before scaling by
$1/10$, drawn from $C_{\mathrm{in}}$ (blue) and $C_{\mathrm{out}}$ (green)
and their horizontal-axis reflections. The designated facets share an upper
segment on $x-y=0$ and its reflection on $x+y=0$. The common apex is a
virtual reference point, not a polygon vertex.}
\label{fig:port-prototype}
\end{figure}

Writing each prototype in primitive integer outward halfplane form
$n_j\cdot x\le b_j$ gives the seven supports
\begin{center}\small
\begin{tabular}{@{}ll@{}}
\toprule
Prototype & Primitive outward supports $(n_j;\ b_j)$ ($0\le j\le6$)\\
\midrule
$C_{\mathrm{in}}$
 & $(2,1;\,264),\ (0,1;\,90),\ (-1,1;\,229),\ (-1,0;\,140),\ (-1,-1;\,109),\ (0,-1;\,-30),\ (1,-1;\,0)$\\
$C_{\mathrm{out}}$
 & $(1,0;\,200),\ (1,1;\,279),\ (0,1;\,80),\ (-1,1;\,0),\ (-2,-1;\,-66),\ (0,-1;\,-20),\ (1,-1;\,179)$\\
\bottomrule
\end{tabular}
\end{center}
whose nonport edge directions all belong to $\calD$. Direct evaluation on
these integer supports verifies five unscaled prototype bounds:
(i)~every consecutive normal pair $(n_j,n_{j+1})$ has $n_j\times n_{j+1}>0$
and squared sine $(n_j\times n_{j+1})^2/(\|n_j\|_2^2\|n_{j+1}\|_2^2)\ge1/2$,
so adjacent-normal angle sines are at least $1/\sqrt2$;
(ii)~every nonincident vertex $v$ has support distance
$(b_j-n_j\cdot v)/\|n_j\|_2\ge1$ (attained at $(-140,31)$ against $y\ge30$
and $(200,21)$ against $y\ge20$);
(iii)~every vertex has Euclidean norm at most $\sqrt{46241}<216<401$;
(iv)~every interior angle $\alpha$ has half-angle cotangent
\[
 \cot(\alpha/2)
 =\frac{n_j\times n_{j+1}}{\|n_j\|_2\|n_{j+1}\|_2+n_j\cdot n_{j+1}}
 \le\frac{3}{\sqrt{10}+1}<\frac34
\]
(attained between $(1,-1)$ and $(2,1)$, and between $(-1,1)$ and $(-2,-1)$);
and (v)~the unscaled rectangles
$[-90,10]\times[35,85]\subset C_{\mathrm{in}}$ and
$[90,190]\times[25,75]\subset C_{\mathrm{out}}$ have corner-to-support
distance at least $5$ and corner norm at most $\sqrt{41725}<205$.

\emph{Step 2: Rational support tuning and uniform perturbation bounds.}
Identify $(x,y)\in\R^2$ with $x+\ii y\in\C$ under the real Euclidean inner
product $u\cdot w=\Ree(\overline u w)$ (so $(an_j)\cdot x=n_j\cdot(\overline a x)$).
On both upper and lower nominal caps, replace the designated inequality $n_j\cdot x\le0$ by $(an_j)\cdot x\le0$
and every other inequality by $(gn_j)\cdot x\le b_j-\|n_j\|_\infty/50$
(using $\|\cdot\|_\infty$ rather than $\|\cdot\|_2$ so all right-hand sides
remain rational), then intersect consecutive
supporting lines and scale all coordinates by $1/10$. All operations are
rational, and the designated halfplane depends only on $a/|a|$ because its
intercept is $0$.

Since $|\arg g-\arg a|\le2\cdot10^{-6}$ and $\|n_j\|_\infty/\|n_j\|_2\le1$,
normalizing each supporting halfplane to a unit normal leaves residual at most
$401(2\cdot10^{-6})+.02<.025$ at each rotated nominal vertex, while
adjacent-normal sines remain above $.7$. Normalizing two consecutive
normals to unit rows gives a $2\times2$ matrix whose inverse has Frobenius
norm at most $\sqrt2/.7$, while the residual vector has Euclidean norm at
most $\sqrt2\cdot.025$, so each unscaled vertex moves by at most
\[
 \frac{2\cdot.025}{.7}<.072<.1.
\]
At each tuned vertex (of norm below $402$), the angular support
perturbation is less than $.001\|n_j\|_2$, whereas the support inset is at
least $(.02/\sqrt2)\|n_j\|_2$; hence every tuned cap lies inside its
$(a/|a|)$-rotated nominal cap (about the origin). Unscaled nonincident support distances remain above
$.8$, half-angle cotangents remain below $4/5$, the claimed designated
facet intervals $[35,85]$ and $[30,70]$ stay strictly inside their nominal
intervals $[30,88]$ and $[22,80]$, and the unscaled guaranteed rectangles
stay strictly interior. Moreover, rotating nominal vertices by
$|\arg a|\le10^{-6}$ shifts them by less than $216\cdot10^{-6}<.001$, so
each unscaled vertex moves by less than $.073<.1$
from the unrotated nominal bounds $[-140,88]\times[30,90]$ (input) and
$[22,200]\times[20,80]$ (output) and their reflections, scaling by $1/10$
gives the bounding rectangles and remaining claims in parts~(1) and~(2).
Normalizing each port by its own designated unit frame places both tuned
ports in the same coordinate frame even for independent parameter pairs
$(a_{\mathrm{in}},g_{\mathrm{in}})$ and $(a_{\mathrm{out}},g_{\mathrm{out}})$;
opposite designated halfplanes and containment inside the nominal caps give
disjoint interiors and shared facet segments at $\delta=0$.

\emph{Step 3: One-sided diagonal sliding cone.}
Work before scaling in the common designated frame. An upper-facet contact
violating $\delta_x\le-|\delta_y|$ has input shift $\delta=t(1,1)$ with
$0<t\le80-30=50$, by the nominal vertical facet ranges.
At zero shift the two lower caps share a facet point $q$. At shift
$d=(51,51)$ take $p=(80,-32)$ in the output lower cap and
$p-d=(29,-83)$ in the input lower cap. Their distances to the nearest nominal
supports are $12$ and $7$, respectively, by the support table in Step~1.
Step~2 changes normalized support slack at these points by at most
$90\cdot2\cdot10^{-6}+.02$, so both points are strictly interior after tuning.
For $s=t/51\in(0,1)$, interpolate from $q$ to $p$ in the output cap and
from $q$ to $p-d$ in the input cap. Convexity makes both interpolants
interior, and they differ by $sd=\delta$. Thus the shifted interiors overlap.
Reflect the witnesses for a lower-facet contact; the same perturbation bound
applies. Scaling by $1/10$ preserves the cone.
\end{proof}

\begin{lemma}[Convex components and their unions]\label{lem:component-union}
For any $\rho>0$, any convex polygon $C$ whose interior angles $\alpha$
satisfy $\cot(\alpha/2)\le4/5$ and whose nonincident vertex-to-supporting-line
distances are at least $3\rho$ satisfies the inward-disk property
\begin{equation}\label{eq:inward-disk}
 \mathbb{D}(x+\rho\nu+\tau t,\rho)\subset C
 \quad\text{for some }|\tau|\le4\rho/5
\end{equation}
at every boundary-edge point $x$, where $\mathbb{D}(z,r)$ denotes the closed
disk of radius $r$ centered at $z$, $\nu$ is the inward unit normal, and $t$
is a unit tangent at $x$. Moreover, if rational convex polygons of bounded
vertex count have a tree as their nonempty-intersection graph and every
nonempty pairwise intersection has nonempty interior, their union is a
rational simple polygon with linear vertex count, and inherits
\eqref{eq:inward-disk} whenever every component satisfies
\eqref{eq:inward-disk}.
\end{lemma}
\begin{proof}
At each vertex of $C$, the radius-$\rho$ disk tangent to both incident
supporting lines has tangency offsets $\rho\cot(\alpha/2)\le4\rho/5$
along the two incident edges and center distance
$\rho/\sin(\alpha/2)<1.3\rho$ from the vertex, so the
$3\rho$ separation keeps it inside all nonincident supporting
halfplanes (and ensures every edge has length at least $3\rho>8\rho/5$).
Linearly interpolating the endpoint disk centers along each
edge preserves containment by convexity of $C$ and gives
\eqref{eq:inward-disk} (used in Lemma~\ref{lem:enclosure} to forbid exterior
gear contacts).

For a family of rational convex polygons with tree intersection graph and
interior pairwise overlaps, every exposed boundary subedge of the union
inherits \eqref{eq:inward-disk} from its host component, and continuity
covers subedge endpoints. Interior overlaps make the union interior
connected. The tree assumption rules out triple intersections, and at each
shared boundary point $p$ of two overlapping convex components, the convex
hull of $p$ with a small open disk in their common interior forms a
positive-angle sector inside both interiors, ruling out boundary pinches. Nearest-point projection retracts any leaf component onto its
convex intersection with its unique neighbor while fixing the rest of the
union; inducting on the number of components retracts the union to a single
convex polygon, ruling out holes. Hence the union boundary is a single
simple closed polygonal curve. Only tree-adjacent pairs intersect, giving a
linear vertex bound, and rational line intersections and boundary tracing
take polynomial time.
\end{proof}

\subsection{Parameters and local components}

Take $P,\Lambda,\varepsilon,H$ from Definition~\ref{set:paired-data} and
$\calD$ from Setting~\ref{set:alphabet}. Since $P\ge4$, we have
$\Lambda\ge4\cdot10^7$, $\varepsilon\le(4\cdot10^7)^{-1}$, and
$H=10^8\Lambda\ge4\cdot10^{15}\gg8000$ (an even integer). Number the
$P=2n+2$ port labels---$A_i$ for forward joints and $B_i$ for return joints
($0\le i\le n$)---by $i$ for $A_i$ and $n+1+i$ for $B_i$,
giving indices $0,\ldots,P-1$. Set the forward port anchor $x_0$, mode
separation $D$, alternating return shift $\sigma_i$ (which separates unused ports
at consecutive levels by $2D=400$), chamber walls $x_L,x_R$, and chamber
width $W$ by
\begin{equation}\label{eq:dimensions}
 x_0=2000,\quad D=200,\quad \sigma_i=(-1)^iD,\quad
 x_L=-3210,\quad x_R=3210,\quad W=6420.
\end{equation}
Using the rational unit rotations $p(t)$ from \eqref{eq:p}, place all
port-label rotations $u_\ell$ ($0\le\ell<P$) and piece-body tags $g_k$
($1\le k\le P$) on one uniform $\varepsilon$-grid:
\begin{equation}\label{eq:tags}
 u_\ell=p\bigl((\ell+1)\varepsilon\bigr),\qquad
 g_k=p\bigl((P+k)\varepsilon\bigr),
\end{equation}
and write $\lambda_\ell=\arg u_\ell$, $\gamma_k=\arg g_k$ (indexing
$u_\ell,\lambda_\ell$ interchangeably by $\ell$ or its port label); the frame
uses $g_{\mathrm{frame}}=1$ (angle $0$). Because $2P\varepsilon=2\cdot10^{-7}$
and the derivative of $2\arctan t$ lies in $(1.9,2]$ on $[0,10^{-6}]$, all
$2P+1$ tag angles $\{0\}\cup\{\lambda_\ell\}\cup\{\gamma_k\}$ are strictly
ordered in $[0,10^{-6})$, with every distinct pair $\alpha\ne\beta$ satisfying
\begin{equation}\label{eq:tag-gaps}
 0<\lambda_\ell<\gamma_k<4\cdot10^{-7},\qquad
 |\alpha-\beta|>1.9\varepsilon>\varepsilon>100(8W/H+8\varepsilon^4)
\end{equation}
(since $8W/H=51360\cdot10^{-8}\varepsilon<.001\varepsilon$ and
$8\varepsilon^4\ll10^{-3}\varepsilon$).
Table~\ref{tab:dimension-roles} summarizes the role and clearance margin of
each dimension.

\begin{table}[!htb]
\centering\small
\begin{tabular}{@{}lll@{}}
\toprule
Choice & Margin & Role\\
\midrule
$D=200$, port radius $41$ & $D-2\cdot41=118>0$ & Separate active and inactive ports.\\
Walls $\pm3210$, body $\pm3002$ & $3210-(3002+D)=8$ & Admit return shift $\sigma_i=(-1)^i D$ safely.\\
Core width $6000$, $W=6420$ & $6000<W<12000$ & Admit one body, forbid branching.\\
$H=10^8\Lambda$, tag step $\varepsilon$ & $8W/H<.001\varepsilon$ & Keep chamber tilt below tag gap $\varepsilon$.\\
Collars of diameter $<8000$ & Tag shift $<.004$ & Preserve fixed insets independently of $H$.\\
Terminal tips $-3209,3211$ & $-1$ aligns with $\pm3210$ & Fix $Z$ at zero tilt, shift $-1$.\\
\bottomrule
\end{tabular}
\caption{Roles of the local and chamber dimensions in the one-chamber construction.}
\label{tab:dimension-roles}
\end{table}

\paragraph*{Ports.}
Use the rational tuned V-ports of Lemma~\ref{lem:local-ports} at scale
$1/10$. For a move with multiplier $v$ and input label $\ell$, give its input the rational parameter $a=\overline v u_\ell$. Each output and the terminal input use the unmodified tag of their label. If the preceding body has orientation $r$, matching the input to its output forces the new body's orientation to be $r v/|v|$. All parameters satisfy $|\arg a|<10^{-6}$. Lemma~\ref{lem:local-ports} constructs the caps from rational supporting lines without normalizing $v$.

\paragraph*{Bodies, stems, and probes.}
Each non-frame piece has a straight untagged spine (the middle rectangle in Figure~\ref{fig:card-frame}(a)) and two slightly wider tagged collars (end blocks), together with stems for the ports, bridges for the probes, and a top plate on $Z$.
The spine stays vertical in local coordinates. To tag a collar, stem, bridge,
or plate, start with an axis-aligned rectangle $R$ of center $z$,
halfwidth $a$, and halfheight $b$ (with side lengths at least $1/5$ and
diameter below $8000$). Inset each side by $.02$ and chamfer each corner by
$.002$ at $45^\circ$ to define the tagged rational octagon
\begin{equation}\label{eq:octagon}
 z+g_k\{(x,y): |x|\le a-.02,\ |y|\le b-.02,
                    \ |x|+|y|\le a+b-.042\}.
\end{equation}
Because rotating by $|\gamma_k|<10^{-6}$ moves every point of $R$ by
less than $4000\cdot10^{-6}=.004$, this octagon lies in $\inn R$ and
contains in its interior the closed rectangle obtained by insetting each side of $R$ by $.04$.

Apply \eqref{eq:octagon} to the two collar rectangles
\begin{equation}\label{eq:collars}
 [-3002,3002]\times[68,5068],\qquad [-3002,3002]\times[H-5068,H-22].
\end{equation}
Join them by the spine
\begin{equation}\label{eq:spine}
 [-3001,3001]\times[4500,H-4500],
\end{equation}
chamfering its four corners by $.002$ at $45^\circ$ with no inset or rotation.
Their union contains the closed core
\begin{equation}\label{eq:core}
 [-3000,3000]\times[2000,H-2000].
\end{equation}
An input V-port at apex $p$ is joined to the lower collar by the octagon
\eqref{eq:octagon} for the stem rectangle $p+[-30,0]\times[-20,70]$; an
output V-port at apex $p$ is joined to the upper collar by the octagon
\eqref{eq:octagon} for $p+[12,30]\times[-24,18]$ (using only the piece
tag $g_k$, independently of the input multiplier $v$; see
Figure~\ref{fig:card-frame}(a)). For wall probes, put
\[
 Q_{\mathrm{tip}}=\operatorname{conv}\{(-31,-2),(-1,-2),(0,0),
                                      (-1,2),(-31,2),(-32,0)\}.
\]
A right probe of tip $(\xi,h)$ is $(\xi,h)+g_kQ_{\mathrm{tip}}$, joined
by the rectangle $[2995,\xi-20]\times[h-1.5,h+1.5]$ via \eqref{eq:octagon}
(Figure~\ref{fig:card-frame}(b)).
A left probe is $(\xi,h)-g_kQ_{\mathrm{tip}}$, joined by
$[\xi+20,-2995]\times[h-1.5,h+1.5]$ via \eqref{eq:octagon}. Rotating
$Q_{\mathrm{tip}}$ about $(0,0)$ keeps the tip at $(\xi,h)$ with
all edge directions in $\gamma_k+\{0,\pm\arctan 2\}\subset\gamma_k+\calD$
(in particular, nonvertical incident edges).

\begin{lemma}[Collars and spine]\label{lem:collars}
The three body components have a path as intersection graph, overlap in
interior along that path, and contain \eqref{eq:core} in the interior of
their union. Only the vertical sides of the spine are exposed, within
local heights $[5067.9,H-5067.9]$. At each height $h\in\{3000,3500,4000\}$
the probe bridges meet only the lower collar among these components.
\end{lemma}
\begin{proof}
Both collars have diameter bounded by $\sqrt{6004^2+5046^2}<8000$.
Their $.04$-inset rectangles extend to $x=\pm3001.96$, strictly beyond
both spine sides, and cover each spine end across its full width for
$5068-.04-4500>567$ units of height. This hides the end chamfers, gives the
two interior overlaps, and covers the core up to the full-width part of the
spine. The collars are disjoint since $H>10136$. Every bridge lies below
$4001.5<4500$; its $.04$-inset rectangle overlaps the lower collar's
inset rectangle horizontally by $3002-2995-.08=6.92$ on either side.
\end{proof}

\subsection{Non-frame pieces}

\begin{construction}[Non-frame polygons]\label{con:new-pieces}
Assign distinct piece indices $k\in\{1,\ldots,P\}$ in \eqref{eq:tags} to
the following $P=2n+2$ polygons, each defined as a single simple polygon given
by the union of the body \eqref{eq:collars}--\eqref{eq:spine} and its specified ports, stems, top plate, and probes
(Figure~\ref{fig:card-frame}(a)--(b)):
\begin{enumerate}
\item \emph{Choice pieces ($2n$ pieces).} For each $1\le i\le n$ and
$a\in\{0,1\}$, piece $P_{i,a}$ carries four ports with their stems:
\begin{center}
\begin{tabular}{@{}llll@{}}
\toprule
Port & Apex & Label & Factor on label tag\\
\midrule
Forward input & $(x_0,0)$ & $A_{i-1}$ & $\overline{v_{i,a}}$\\
Forward output & $(x_0,H+s_{i,a})$ & $A_i$ & $1$\\
Return input & $(x_0+\sigma_i,0)$ & $B_i$ & $\overline{w_{i,1-a}}$\\
Return output & $(x_0+\sigma_i,H)$ & $B_{i-1}$ & $1$\\
\bottomrule
\end{tabular}
\end{center}
Thus when the first half uses piece $P_{i,b_i}$, the leftover piece $P_{i,1-b_i}$ executes $B_{i,b_i}$ above $T$. Whenever $i\in M_{\mathrm{mark}}$, piece $P_{i,0}$ also carries the left probe
of tip $(-3210,3500)$ (while $P_{i,1}$ carries no probe).
\item \emph{Middle piece ($1$ piece).} The middle piece $T$ carries input $A_n$ at $x_0$ and
output $B_n$ at $x_0+\ii H$, both with their unmodified label tags, and the left probe of
tip $(-3210,3500)$.
\item \emph{Terminal ($1$ piece).} The terminal $Z$ carries input $B_0$ at
$x_0$, no output port, the top-plate octagon \eqref{eq:octagon} for
$[-3002,3002]\times[H-24,H+18]$ (so $Z$, like every other piece, contains a
point at local height $H$, ensuring that even a half-turned core stays above
the slit), and four probes with tips
\begin{equation}\label{eq:four-tips}
 (3211,3000),\quad (-3209,3000),\quad
 (3211,4000),\quad (-3209,4000),
\end{equation}
shifted $1$ unit right of the chamber walls $\pm3210$ so that a negative
one-sided slide $t\approx1$ at the final joint can absorb tiny horizontal
drift and align all four tips with $\pm3210$.
\end{enumerate}
\end{construction}

In chamber coordinates all active joints lie near $x=x_0=2000$. When piece
$P_{i,a}$ is traversed in return mode at active local input $x_0+\sigma_i$, its
body and unused forward ports shift horizontally by $-\sigma_i=\mp200$, keeping
inactive apices at consecutive levels separated by $|\sigma_i-\sigma_{i\pm1}|=400$.

\begin{lemma}[Component contract]\label{lem:pieces}
Construction~\ref{con:new-pieces} produces rational simple polygons with
at most $560$ vertices each. Every polygon satisfies the inward-disk property
\eqref{eq:inward-disk} at constant radius $\rho=10^{-4}$, contains the closed core
\eqref{eq:core} in its interior, contains points of local heights $0$ and
$H$ with abscissae in $[-3000,3000]$, and lies in
$[-3211,3212]\times[-21,H+19]$. All designated port facets are exposed on
the boundary. Apart from the exposed spine sides, every nondesignated edge
of piece $k$ has direction in $\gamma_k+\calD$. Each port's caps lie within
radius $41$ of its apex, its stem
and caps lie horizontally within $41$ of that apex, and the unique point of
each probe on its outer vertical supporting line is its designated tip.
\end{lemma}
\begin{proof}
\emph{Step 1: Tree intersection graph and simplicity.}
Cap properties follow from Lemma~\ref{lem:local-ports}, and body and bridge
incidences follow from Lemma~\ref{lem:collars}. Among body components each input stem
meets only the lower collar (prototype vertical overlap $2$), and each output stem
meets only the upper collar (prototype vertical overlap at least $2-\varepsilon$);
the octagon insets preserve interior overlap. By Lemma~\ref{lem:local-ports}(2),
input caps meet their stem in an interior neighborhood of $(-5,\pm5)$ relative
to the apex, output caps meet their stem near $(15,\pm5)$, and upper and
lower caps are disjoint. On every piece $P_{i,a}$, the forward and return port
apices differ horizontally by $D=200>2\cdot41$. By Lemma~\ref{lem:local-ports}(1), input caps lie in
$[-14.1,8.9]\times[-9.1,9.1]$ and output caps in $[2.1,20.1]\times[-8.1,8.1]$
relative to their apices, so no cap meets the body. By Lemma~\ref{lem:local-ports}(2) the
designated input facets ($x\in[2.9,8.9]$) stay strictly right of the input
stem ($x\le0$) and the designated output facets ($x\in[2.1,8.1]$) stay
strictly left of the output stem ($x\ge12$), leaving all designated port
facets exposed on the boundary. The terminal top plate meets only the upper
collar. Each probe bridge overlaps
the lower collar horizontally by $6.92$ (far from all ports near $x_0\pm200$ and
stems below height $70$) and overlaps the probe interior in a rectangle of
width $>10.9$ and positive height, while the probe head $Q_{\mathrm{tip}}$
misses the body and distinct probes are disjoint. Hence the component
intersection graph is a tree with interior overlap on every edge, and
Lemma~\ref{lem:component-union} gives simplicity and rationality. Summing the per-type maxima across piece families gives at most
$3+4\cdot3+4\cdot2+1=24$ components (no single piece uses all types simultaneously): the body, four ports with their stems,
four probes with their bridges, and a plate. Each component has at most eight
vertices. Each of the at most $23$ adjacent pairs has a convex intersection
with at most $16$ vertices, bounding its new boundary-intersection vertices. Every union vertex is an original vertex or a
vertex of such an intersection, giving $24\cdot8+23\cdot16=560$.

\emph{Step 2: Inward-disk thickness.}
Set $\rho=10^{-4}$, so $3\rho=3\cdot10^{-4}$.
Caps satisfy $\cot(\alpha/2)<4/5$ and nonincident support distance
$>.08>3\rho$ by Lemma~\ref{lem:local-ports}(1). Spine, collar, stem, bridge,
and plate octagons have $135^\circ$ corners ($\cot(\alpha/2)=\sqrt2-1<4/5$)
and nonincident support distances at least $.002/\sqrt2>.0014>3\rho$. Probe
heads $Q_{\mathrm{tip}}$ have $\cot(\alpha/2)\le(\sqrt5-1)/2<4/5$ and
nonincident support distances exceeding $1>3\rho$.
Lemma~\ref{lem:component-union} therefore establishes \eqref{eq:inward-disk}
at constant radius $\rho=10^{-4}$ on every piece.

\emph{Step 3: Core, span, and probe-tip bounds.}
Core containment follows from Lemma~\ref{lem:collars}. Every piece has an input stem containing $(x_0-10,0)$ (the terminal uses $B_0$). Each piece $P_{i,a}$'s return output stem contains $(x_0+\sigma_i+20,H)$, the middle piece's output stem contains $(x_0+20,H)$, and the terminal plate contains $(0,H)$. These points lie in the $.04$-inset rectangles of their components, independently of $s_{i,a}$, with abscissae in $[-3000,3000]$. The bounding box $[-3211,3212]\times[-21,H+19]$ and
horizontal port halfwidth $41$ follow directly from the component
intervals, and $|\gamma_k|<10^{-6}$ leaves each probe tip the unique
horizontal extreme point of its rotated $Q_{\mathrm{tip}}$.
\end{proof}

\subsection{Frame, exterior confinement, and canonical clearances}

We now enclose the chamber inside a toothed exterior gear of outer radius
$R=16PH=O(P^2)$ with constant tooth depth $d_{\mathrm{tooth}}=2\cdot10^{-6}$, opened by a slit
of constant width $w_{\mathrm{slit}}=10^{-9}$ (Figure~\ref{fig:card-frame}(c)),
prove that no non-frame piece can attach outside the chamber, and check
canonical joint clearances.

\begin{construction}[Frame polygon]\label{con:frame}
Define the symmetric chamber rectangle
\begin{equation}\label{eq:chamber}
 \mathcal R=[-3210,3210]\times[-21,PH+21].
\end{equation}
Place an output V-port of label $A_0$, multiplier $1$, and nonport tag
$g_{\mathrm{frame}}=1$ at apex $(x_0,0)=(2000,0)$, joined to the chamber
floor by the tag-$1$ octagon \eqref{eq:octagon} for
$[x_0+12,x_0+30]\times[-24,18]$; let $K_{\mathrm{root}}$ be their union and
set the closed chamber void to $V=\cl\inn(\mathcal R\setminus K_{\mathrm{root}})$.
Set $R=16PH$, $d_{\mathrm{tooth}}=2\cdot10^{-6}$ ($=\rho/50$), $w_{\mathrm{slit}}=10^{-9}$, and the even
integer $K=10^8 R$, and list the rational unit vectors
$p(k/K)$ ($0\le k<K$) and their quarter turns in counterclockwise angular
order as $w_0,\ldots,w_{4K-1}$. Let $\Omega$ be the closed star-shaped gear
polygon centered at $(0,-20.5)$ whose counterclockwise vertices are
$(0,-20.5)+R w_j$ for even $j$ and
$(0,-20.5)+(R-d_{\mathrm{tooth}})w_j$ for odd $j$, and define the slit
\begin{equation}\label{eq:frame-parameters}
 S_{\mathrm{slit}}=[3100,R]\times
 [-20.5-w_{\mathrm{slit}}/2,\,-20.5+w_{\mathrm{slit}}/2].
\end{equation}
The \emph{frame} is the polygon $\cl\inn(\Omega\setminus(V\cup S_{\mathrm{slit}}))$.
\end{construction}

\begin{lemma}[Simple frame and exterior confinement]\label{lem:enclosure}
Construction~\ref{con:frame} defines a simple polygon with $O(P^2)$ rational
vertices; every frame edge along $\partial V$ or the two horizontal walls of
$S_{\mathrm{slit}}$ outside the designated facets of the root port (including
the nonport edges of $K_{\mathrm{root}}$) has direction in $\calD$. In every
feasible assembly of the frame and the non-frame polygons of
Construction~\ref{con:new-pieces} (with the frame fixed in chamber
coordinates), every non-frame piece lies in $V\cup S_{\mathrm{slit}}$ and can
meet the frame only along $\partial V$ and the two horizontal walls of
$S_{\mathrm{slit}}$.
\end{lemma}
\begin{proof}
\emph{Step 1: Gear radii, outward normals, and Jordan-curve boundary.}
Work in gear-centered coordinates (translating $(0,-20.5)$ to the origin).
Because $K=10^8 R$, the strict angular order of $w_0,\ldots,w_{4K-1}$
makes $\partial\Omega$ simple, with chord $|w_{j+1}-w_j|\le2/K=2\cdot10^{-8}/R$.
For any valley vertex $p_{\mathrm{val}}=(R-d_{\mathrm{tooth}})w_j$ adjacent to a tip
$p_{\mathrm{tip}}=R w_{j\pm1}$, one has
$p_{\mathrm{val}}\cdot(p_{\mathrm{tip}}-p_{\mathrm{val}})
=(R-d_{\mathrm{tooth}})(d_{\mathrm{tooth}}-\frac12 R|w_{j\pm1}-w_j|^2)>0$
since $\frac12 R(2/K)^2=2\cdot10^{-16}/R<d_{\mathrm{tooth}}$; thus every gear edge attains its
minimum radius at its valley and $\mathbb{D}(0,R-d_{\mathrm{tooth}})\subset\Omega\subset \mathbb{D}(0,R)$. Since
$|p_{\mathrm{tip}}-p_{\mathrm{val}}|\ge d_{\mathrm{tooth}}$ and
$|p_{\mathrm{tip}}\times p_{\mathrm{val}}|\le R^2|w_{j\pm1}-w_j|\le2\cdot10^{-8}R$,
the supporting-line distance from $0$ to any gear edge is at most
$(2\cdot10^{-8}R)/d_{\mathrm{tooth}}=R/100$, so every gear outward unit normal $\nu$ satisfies
$\nu\cdot x/|x|\le(R/100)/(R-d_{\mathrm{tooth}})<1/50$ along its edge.

Because $K$ is even, all four axis directions---in particular
$w_0=(1,0)$---place gear tips on the axes, while every nonaxis $w_j$ has both coordinate magnitudes greater than
$1/K$, giving nonaxis gear vertices coordinate magnitudes above
$(R-d_{\mathrm{tooth}})/K>9\cdot10^{-9}>5\cdot10^{-10}=w_{\mathrm{slit}}/2$. Thus the slit
meets $\partial\Omega$ exclusively on the two edges incident to the right axis
tip $(R,0)$, and enters $\mathcal R$ at $x=3210$ far from
$K_{\mathrm{root}}$ (which lies in $[2000,2041]$). By
Lemma~\ref{lem:component-union}, $K_{\mathrm{root}}$ is a simple
floor-attached polygon with nonport directions in $\calD$, so $\partial V$,
the two horizontal slit walls, and the remaining arc of $\partial\Omega$ form
one simple closed polygonal curve with $O(K)=O(R)=O(P^2)$ rational vertices
of polynomial bit length.

\emph{Step 2: Exterior collar exclusion and propagation along contacts.}
Choose the core center $(0,H/2)$ as the core reference point of each non-frame
piece; by Lemma~\ref{lem:pieces},
the entire piece lies within distance $4H$ of its reference and satisfies
\eqref{eq:inward-disk} at constant radius $\rho=10^{-4}$. Suppose a non-frame
piece sharing a positive-length boundary segment with the frame has reference
radius at least $R-16H$. Pick an interior point $x$ of a shared segment away
from vertices; then $r:=|x|\ge R-20H$, where the only frame edges are gear
edges and slit walls. At $x$, the non-frame piece's inward unit normal $\nu$
equals the frame's outward unit normal and satisfies $\nu\cdot x/r\le1/50$
(on a slit wall, $\nu\cdot x/r=-w_{\mathrm{slit}}/(2r)<0$).
By \eqref{eq:inward-disk}, the non-frame piece contains $\mathbb{D}(z,\rho)$ for some
$z=x+\rho\nu+\tau t$ with $|\tau|\le4\rho/5$, giving
\[
 x\cdot(z-x)\le\frac{41}{50}r\rho,\qquad
 |z-x|^2<2\rho^2,\qquad
 |z|<R+.85\rho,
\]
since $|z|^2\le R^2+1.64R\rho+2\rho^2<(R+.85\rho)^2$ (as $.06R\rho>2\rho^2$).
Moving $z$ radially toward $0$ by $.95\rho$ gives
$z'=(1-.95\rho/|z|)z$. Because $.95\rho+.02\rho<\rho$ and
$.85\rho-.95\rho+.02\rho=-.08\rho<-.02\rho=-d_{\mathrm{tooth}}$, the disk $\mathbb{D}(z',\rho/50)$
lies strictly inside both $\mathbb{D}(z,\rho)$ (hence the non-frame piece) and
$\mathbb{D}(0,R-d_{\mathrm{tooth}})$, while staying in the outer annulus $|x|\ge R-24H$ where only the
slit is removed from $\mathbb{D}(0,R-d_{\mathrm{tooth}})$. Since its diameter $\rho/25=4\cdot10^{-6}$
exceeds $w_{\mathrm{slit}}=10^{-9}$, $\mathbb{D}(z',\rho/50)$ intersects the frame
interior, contradicting disjointness.

Hence every frame-adjacent non-frame piece lies entirely inside radius $R-12H$,
and disjointness from the frame interior confines it to
$V\cup S_{\mathrm{slit}}$. Its radius-$1000$ core disks cannot enter the
width-$10^{-9}$ slit, so its core reference lies in $V\subset \mathbb{D}(0,2PH)$
(since $PH+3252<2PH$). Across any contact between two non-frame pieces, their
core references differ by at most $8H$; since the segment-contact graph is
connected (Lemma~\ref{detail:lem:graph}) and has $P\ge4$ non-frame pieces, every
non-frame reference has radius at most $2PH+(P-1)(8H)=10PH-8H<R-8H$
(as $R=16PH$). Thus every non-frame piece lies strictly inside
$\mathbb{D}(0,R-4H)\subset \mathbb{D}(0,R-d_{\mathrm{tooth}})$ and, being interior-disjoint from the frame, lies
in $V\cup S_{\mathrm{slit}}$ away from $\partial\Omega$.
\end{proof}

\begin{lemma}[Canonical clearances]\label{lem:clearance}
Fix an accepting choice $b$ of a Restricted Turning Walk instance
(Definition~\ref{set:paired-data}). Order the $P=2n+2$ non-frame pieces along
\eqref{eq:paired-word} as
$P_{1,b_1},\ldots,P_{n,b_n},T,P_{n,1-b_n},\ldots,P_{1,1-b_1},Z$ ($1\le j\le P$),
let $z_j$ be the walk position before move $j$ ($z_P$ the final walk position)
and $R_j$ the post-turn orientation of move $j$ ($R_P=r_{\mathrm{final}}(b)$
for $Z$), and let $a_j$ be the active local input apex ($x_0$ for
$1\le j\le n+1$ and $j=P$, and $x_0+\sigma_i$ when piece $j$ is $P_{i,1-b_i}$
in return mode). Placing the frame in
chamber coordinates and each non-frame piece $j$ at its zero-error position
$t_j=x_0+z_j-R_ja_j$ yields pairwise disjoint interiors among all non-frame
pieces (including inactive ports and stems) and between the first piece and
the chamber floor and root port, together with positive-length designated
contacts at all $P$ joints (including the root joint). At the last joint one
may instead translate the terminal by $u_{B_0}(-t+\ii t)$ for $0\le t\le1.01$,
retaining disjointness and a positive-length designated contact.
\end{lemma}
\begin{proof}
At nominal zero-offset upright positions (before perturbations below
$10^{-3}$), the active interface between parent and child has the following
coordinate separations relative to the active apex from
Lemmas~\ref{lem:local-ports}(1) and~\ref{lem:pieces}:
\begin{center}
\begin{tabular}{@{}lll@{}}
\toprule
Components & Separating coordinate & Nominal gap\\
\midrule
Parent wide body, child input stem & vertical ($-20-(-22)$) & $2$\\
Parent output stem, child input cap & horizontal ($12-8.9$) & $3.1$\\
Parent output cap, child input stem & horizontal ($2.1-0$) & $2.1$\\
Parent output stem, child wide body & vertical ($68-18$) & $50$\\
\bottomrule
\end{tabular}
\end{center}
At the root joint, the chamber floor $y=-21$ similarly leaves a vertical gap
of $1$ below the first piece's input stem ($y\ge-20$), while the root port
caps sit in $[2.1,20.1]\times[-8.1,8.1]$ and stay clear of the first piece's
input stem and the lower collar. Matched active caps lie on opposite sides of their common designated line
and share the facet segments of Lemma~\ref{lem:local-ports}(3), while
upper and lower caps are separated vertically. In the nominal upright arrangement, inactive apices at consecutive
levels differ horizontally by $\pm(\sigma_i-\sigma_{i\pm1})=\pm400$, and
active--inactive port pairs at the same joint differ horizontally by
$D=200$; since every port has horizontal halfwidth below $41$, this
leaves horizontal clearance at least $118$. Nonconsecutive pieces are
separated vertically by more than $H-50$.

A forward output port also moves locally by $|s_{i,a}|<\varepsilon$. By Lemma~\ref{lem:drift}, horizontal and vertical reference errors
($<5\varepsilon$ and $<2\varepsilon$, including accumulated stride corrections)
and prefix rotations ($\le4P\varepsilon^4$) perturb
any point within distance $H+6000<2H$ of its active input apex (which
covers the entire piece by Lemma~\ref{lem:pieces}) by less than
$\varepsilon+5\varepsilon+2\varepsilon+4P\varepsilon^4(2H)=8\varepsilon+80\varepsilon^2<9\varepsilon<10^{-6}$,
preserving all strict gaps above, while matched tuned V-ports remain
interior-disjoint in their exact shared unit frame by
Lemma~\ref{lem:local-ports}(3).

At the last joint, translating the terminal by $u_{B_0}(-t+\ii t)$ with
$0\le t\le1.01$ moves it in negative horizontal and positive vertical directions of
norm below $1.5$, increasing the vertical gap above its parent's wide body,
keeping the parent's output stem right of the terminal's input caps and
stem, separating the upper cap pair, and preserving positive overlap
between the lower output facet height interval $[-7,-3]$ and shifted lower input
height interval $[-8.5+t,-3.5+t]$.
\end{proof}

\endgroup

\section{Forcing and realizing the walk}\label{app:forcing}
Lemmas~\ref{detail:lem:chain}, \ref{detail:lem:cut}, and~\ref{detail:lem:terminal} prove Parts~(1), (2), and~(3) of Lemma~\ref{lem:chain}, respectively, and Lemma~\ref{detail:lem:paired-realization} completes the proof of Lemma~\ref{lem:paired-realization}.
\begin{lemma}[One orientation class and one chain; Lemma~\ref{lem:chain}(1)]\label{detail:lem:chain}
For any instance of Restricted Turning Walk (Definition~\ref{set:paired-data}), in every feasible
assembly of the polygons of Constructions~\ref{con:new-pieces}
and~\ref{con:frame} (with the frame fixed in chamber coordinates), every
non-frame piece lies inside $V$ and belongs to the upright class $(x,y)\mapsto(X,Y)+e^{\ii\theta}(x,y)$ with rotation angle
$|\theta|<422/H$ and vertical translation $Y>-22$, every positive-length
segment contact occurs along matched designated V-port facets of the same
label and side (upper or lower) from an output port to an input port, and the
segment-contact graph is a single directed path from the frame root to the
terminal containing every non-frame piece.
\end{lemma}
\begin{proof}
\emph{Step 1: Slit exclusion and core-normalized tilt bound.}
Lemma~\ref{lem:enclosure} confines every non-frame piece to
$V\cup S_{\mathrm{slit}}$. For every $3000\le y\le H-3000$, the symmetric
closed core \eqref{eq:core} (contained in each piece by
Lemma~\ref{lem:pieces}) contains the radius-$1000$ disk centered at $(0,y)$.
Because the slit has vertical width $w_{\mathrm{slit}}=10^{-9}\ll2000$, no such disk
center can enter $S_{\mathrm{slit}}\setminus V$ without intersecting its horizontal
walls. The segment of centers $(0,y)$ ($3000\le y\le H-3000$, of length
$H-6000>H/2$ since $H=10^8\Lambda\ge4\cdot10^{15}\gg W$) therefore lies
in the chamber strip $[x_L,x_R]$ of width $W=6420$, restricting each piece's
rotation angle to within $4W/H$ of $0$ (\emph{upright class})
or $\pi$ (\emph{half-turned class}). Because the half-turn
$(x,y)\mapsto(-x,H-y)$ maps the core $[-3000,3000]\times[2000,H-2000]$ onto
itself, any placement in either class can be written on core coordinates as
$(x',y')\mapsto(X,Y)+e^{\ii\theta}(x',y')$ with $|\theta|\le4W/H$,
where $(x',y')=(x,y)$ in the upright class and $(x',y')=(-x,H-y)$ in the
half-turned class. By Lemma~\ref{lem:pieces}, each piece contains points at
local heights $0$ and $H$ with abscissae in $[-3000,3000]$, so the lower
core-normalized point lies above the chamber floor $-21$ and gives $Y>-22$.
Every core corner then has height above
$-22+2000\cos(4W/H)-3000\sin(4W/H)>1900$, placing the
entire core strictly above the slit and inside $V$.

\emph{Step 2: Exclude spine contacts, then match tags.}
The exposed spine sides lie strictly inside the convex hull of the two
collar sections $[-3001.96,3001.96]\times\{4900,H-4900\}$ in local
coordinates (\eqref{eq:collars} and Lemma~\ref{lem:collars}). In either orientation class both
sections are above the slit and the root: their global height is at least
$-22+4900\cos(4W/H)-3002\sin(4W/H)>4800$. By confinement they lie in the
closed chamber rectangle. Its convexity puts the exposed sides strictly
inside that rectangle and above the root, excluding all frame contacts there.

If two exposed spine sides meet along a segment, take a horizontal line
through its relative interior. Across either spine the local height changes
by at most $6002\tan(4W/H)<1$. The contact is more than $567$ from either
end of each spine, so the line crosses its full width and cuts an open
interval of length at least $6002$ inside each piece. Both intervals lie
in the chamber strip at that height. Disjoint interiors would require
width at least $12004>W$.

Consider line directions modulo $\pi$. By Lemmas~\ref{lem:pieces}
and~\ref{lem:enclosure}, all other non-frame nonport edges have directions in
$\gamma_k+\calD$, all frame nonport edges that a non-frame piece can meet
have directions in $\calD$ (tag $0$), and designated port facets have directions
$\lambda_\ell+\varphi\pm\pi/4$ with $|\varphi|\le4\varepsilon^4$. Because
each piece is rotated by at most $4W/H$ modulo $\pi$, relative
piece tilt and port tuning perturb any pair of edge directions by at most
$8W/H+8\varepsilon^4$. By \eqref{eq:tag-gaps}, all $2P+1$ tag
angles $\{0\}\cup\{\lambda_\ell\}\cup\{\gamma_k\}$ lie in $[0,10^{-6})$ with
pairwise separation exceeding $\varepsilon>100(8W/H+8\varepsilon^4)$,
while distinct directions in $\calD$ differ by more than $0.32$. In particular, a spine side (vertical with tag zero) cannot be parallel to
any tagged edge of another non-frame piece. Parallel
contacting edges between distinct polygons must therefore be designated
facets of the same port label $\ell$ and the same side (upper or lower, $\pm\pi/4$), ruling
out all nonport segment contacts (including probe-to-wall segment contacts; input--input and output--output contacts of label $\ell$ are ruled out in Step~4 once Step~3 fixes orientations).

\emph{Step 3: Horizontal port bands eliminate the half-turned class.}
For the core-normalized parameters $(X,Y,\theta)$, containment of the core
in $[-3210,3210]$ gives
\[
 6000\cos\theta+(H-4000)|\sin\theta|\le6420,\qquad |\theta|<422/H.
\]
For every $h\in[2000,H-2000]$, the core corners at heights $2000$ and $H-2000$
imply $-3210+3000\cos\theta\le X-h\sin\theta\le3210-3000\cos\theta$. Extending
to $-\varepsilon\le h\le H+\varepsilon$ changes $h$ by at most $2000+\varepsilon$, so $|X-h\sin\theta|<212$ throughout this range. It covers every apex height in either core normalization. In the unrotated piece each apex abscissa lies in $\{1800,2000,2200\}$, since the stride correction is vertical. With facet radius $41$, upright-class port facets lie
horizontally in $[1540,2460]\subset(0,\infty)$, whereas under $x'=-x$
half-turned-class port facets lie in $[-2460,-1540]\subset(-\infty,0)$. These
bands lie on opposite sides of $x=0$, and only $[1540,2460]$ meets the
frame root near $x_0=2000$. Connectedness of the segment-contact graph
therefore forces every non-frame piece into the upright class. In particular,
every non-frame piece avoids $S_{\mathrm{slit}}\setminus V$ (hence lies
entirely in $V$): its input ports and input stems lie horizontally in $[1540,2460]$
(strictly left of $x_R=3210$), while all other components have local
height at least $68$ and thus global height above $-22+68\cos(422/H)-3212\sin(422/H)>45>-20$.

\emph{Step 4: Core width excludes branching and forces one chain.}
On upright pieces, input designated outward normals have positive
horizontal component and output designated outward normals have negative
horizontal component, so opposing outward normals at any shared segment
join an output port (parent) to an input port (child). Since each cap lies
within $41$ of its apex, two touching caps have apex heights differing by at most $82$. The error in their base-height difference relative to $H$ is thus bounded by
$82+\varepsilon+4400(422/H)+H(422/H)^2/2<83$:
the displaced output moves by at most $|s_{i,a}|<\varepsilon$, and each nominal apex has $|x|\le2200$. Hence $|Y_{\mathrm{child}}-Y_{\mathrm{parent}}-H|<83$. If two distinct children
attached to one parent (even at different output ports), their reference
heights would differ by less than $166$, giving both cores a full-width
horizontal cross-section at $h=(Y_1+Y_2)/2+H/2$: for every local
$x\in[-3000,3000]$, the local ordinate $(h-Y_k-x\sin\theta_k)/\cos\theta_k$
lies within $85$ of $H/2$, hence strictly in $(2000,H-2000)$, producing a
horizontal slice of width $6000/\cos\theta_k\ge6000$. Two disjoint open
intervals of length $6000$ cannot fit in $[x_L,x_R]$ of width $6420$. The
symmetric argument excludes two parents at one child, and the root apex at
height $0$ likewise gives $|Y_k|<83$ and excludes two children at the frame root. Thus every vertex has
indegree and outdegree at most $1$, and strictly increasing height along
directed edges excludes cycles. Because the graph is connected, the frame
root has indegree $0$, and the terminal has outdegree $0$, the contact graph
is a single directed path from the root to the terminal containing all $P$
non-frame pieces.
\end{proof}

\begin{lemma}[Cut count and paired order; Lemma~\ref{lem:chain}(2)]\label{detail:lem:cut}
For any instance of Restricted Turning Walk (Definition~\ref{set:paired-data}), the directed chain
of Lemma~\ref{detail:lem:chain} traverses one piece from each pair $\{P_{i,0},P_{i,1}\}$ ($i=1,\ldots,n$) in
forward mode ($A_{i-1}\to A_i$), then the middle piece $T$, then the remaining piece
from each pair ($i=n,\ldots,1$) in return mode ($B_i\to B_{i-1}$), and finally
the terminal $Z$.
\end{lemma}
\begin{proof}
Assign both port labels $A_i,B_i$ the level $i\in\{0,\ldots,n\}$, and view
each piece traversal in the directed chain as a step from its input-label
level to its output-label level (tracking label indices, not chamber
heights; each directed edge carries a unique matching port label because each ordered pair
of parent and child has at most one matching output--input label). By Lemma~\ref{detail:lem:chain}, the chain starts at the frame root
(output $A_0$, level $0$), ends at $Z$ (input $B_0$, level $0$), and
contains the middle piece $T$ (input $A_n$, output $B_n$, level $n$), so the joint
levels walk from $0$ to $n$ before $T$ and from $n$ back to $0$ after $T$.

For each $1\le i\le n$, this walk crosses the cut between
$\{0,\ldots,i-1\}$ and $\{i,\ldots,n\}$ at least once upward ($i-1\to i$)
before $T$ and at least once downward ($i\to i-1$) after $T$. Only the two
pieces $P_{i,0},P_{i,1}$ have ports on both sides of this cut: a pure forward
traversal ($A_{i-1}\to A_i$) steps $i-1\to i$, a pure return traversal
($B_i\to B_{i-1}$) steps $i\to i-1$, whereas a mixed-mode traversal
($A_{i-1}\to B_{i-1}$ or $B_i\to A_i$) stays on one side of the cut. Because
there are only two pieces $P_{i,0},P_{i,1}$ in total, one must cross upward ($A_{i-1}\to
A_i$) before $T$ and the other must cross downward ($B_i\to B_{i-1}$) after
$T$, excluding mixed-mode traversals. Hence the chain visits
$A_0,A_1,\ldots,A_n$ up to $T$ and $B_n,B_{n-1},\ldots,B_0$ from $T$ to $Z$.
\end{proof}

\begin{lemma}[Upright terminal; Lemma~\ref{lem:chain}(3)]\label{detail:lem:terminal}
For any instance of Restricted Turning Walk (Definition~\ref{set:paired-data}), in every feasible
assembly of Constructions~\ref{con:new-pieces} and~\ref{con:frame} (with
the frame fixed in chamber coordinates), the terminal $Z$ has orientation
$1$ and horizontal translation $-1$.
\end{lemma}
\begin{proof}
By Lemma~\ref{detail:lem:chain}, $Z$ belongs to the upright class
with angle $|\theta|<422/H$ and $Y>-22$, so its four probe tips
\eqref{eq:four-tips} have height above $-22+3000\cos\theta-3211|\sin\theta|
>2900$ (strictly above the slit) and lie horizontally inside $[-3210,3210]$.
Their horizontal span is $6420\cos\theta+1000|\sin\theta|$, which exceeds
$W=6420$ for every $0<|\theta|<422/H$ because
$\tan(|\theta|/2)<212/H<1000/6420$. Hence $\theta=0$, and containment of
$X-3209$ and $X+3211$ in $[-3210,3210]$ forces $X=-1$.
\end{proof}

\begin{lemma}[Realizing Restricted Turning Walk; Lemma~\ref{lem:paired-realization}]\label{detail:lem:paired-realization}
From any instance of Restricted Turning Walk (Definition~\ref{set:paired-data}), one can construct
in deterministic polynomial time an instance of $\CONN$ that is accepted
if and only if the walk instance has an accepting choice. All output
polygons have rational vertices, positive area, and simple boundaries. Each of
the $P$ non-frame polygons has at most $560$ vertices; the frame has $O(P^2)$.
\end{lemma}
\begin{proof}
Given an instance of Restricted Turning Walk (Definition~\ref{set:paired-data}), form the $P$ non-frame
polygons of Construction~\ref{con:new-pieces} and the frame of
Construction~\ref{con:frame}.

\emph{Step 1: Soundness.}
Fix the frame in chamber coordinates in any feasible assembly.
Lemmas~\ref{detail:lem:chain} and~\ref{detail:lem:cut} yield a choice $b\in\{0,1\}^n$
whose motion sequence \eqref{eq:paired-word} matches the active sequence
of forward, middle, and return traversals. At every active contact, aligned designated facets (together with uprightness
and opposing outward normals, which rule out a $\pi$ turn) fix the relative
rotation exactly, and the fixed frame gives reference orientation $1$ at the root port $(x_0,0)$, so every piece
has its exact word orientation.
Lemma~\ref{detail:lem:terminal} forces the terminal orientation to equal $1$, and
Condition~3 of Definition~\ref{set:paired-data} then gives $b_i=0$ for every
$i\in M_{\mathrm{mark}}$ and makes every marked piece upright.

Index the $P$ chain pieces ($1\le j\le P$) and their ideal positions $z_j$ and active local input apices $a_j$ as in Lemma~\ref{lem:clearance}, write $R_j$ for the placed body orientation of piece $j$, and write $(v_j,s_j)$ ($1\le j<P$) for the $j$-th step of \eqref{eq:paired-word} in adjustment form (so $s_j=s_{j,b_j}$ for $1\le j\le n$ and $s_j=0$ for $n+1\le j<P$). At step $j<P$ the input port is tuned by $\overline v_j\,u_\ell$; matching it to the preceding output (tagged by $u_\ell$) gives $R_j=R_{j-1}v_j/|v_j|$ with $R_0=1$ on the fixed frame, and matching $Z$'s unmodified $B_0$-port gives $R_P=R_{P-1}=r_{\mathrm{final}}(b)$. Let $q_j=t_j+R_j a_j-x_0$ ($1\le j\le P$) be the actual input apex measured from the root, and $e_\ell$ ($0\le\ell<P$) the input-minus-output apex shift at joint $\ell$ (with joint $0$ at the root). Each nonterminal body ($1\le j<P$) spans $\ii(H+s_j)R_j=z_{j+1}-z_j$ from active input to active output. Thus $q_1=e_0$ and $q_{j+1}-q_j=z_{j+1}-z_j+e_j$, giving $q_j=z_j+\sum_{\ell=0}^{j-1}e_\ell$ at every joint. By Lemma~\ref{lem:local-ports}(3), each $e_\ell$ lies in the cone $\delta_x\le-|\delta_y|$ rotated by a global angle $|\phi|<4P\varepsilon^4+10^{-6}<4\varepsilon^3+10^{-6}<1/16$, so its horizontal component is at most $(\cos\phi-|\sin\phi|)\delta_x\le0$.
The move at every mark is straight, so the upright incoming orientation gives $R_j=1$. Its input is $a_j=x_0$, hence $t_j=q_j$. Since $\Ima q_j=\Ima t_j>-22$ by Lemma~\ref{detail:lem:chain}, the probe tip $(-3210,3500)$ lies at global height $>3400$ (above the slit), so the wall enforces $\Ree q_j-3210\ge-3210$. Consequently
\[
  \Ree z_j\ge \Ree z_j+\sum_{\ell=0}^{j-1}\Ree e_\ell=\Ree q_j\ge0
\]
at each mark. Thus $b$ is accepted.

\emph{Step 2: Completeness.}
Conversely, let $b$ be an accepting choice. Place the frame in chamber
coordinates and place every non-frame piece at its no-slide
position $t_j=x_0+z_j-R_ja_j$ (which equals $z_j$ whenever $R_j=1$ and
$a_j=x_0$), except at the final joint before $Z$. By Lemma~\ref{lem:drift},
the ideal terminal state is $(z_*,1)$ with $x_*=\Ree z_*$ satisfying
$|x_*|<5\varepsilon<10^{-6}$. Translate $Z$ alone by
\begin{equation}\label{eq:last-slide}
 e=u_{B_0}(-t+\ii t),\qquad
 t=\frac{1+x_*}{\cos\lambda_{B_0}+\sin\lambda_{B_0}},
\end{equation}
so $e_x=-1-x_*$, $0<t<1.01$, and $0<e_y<1.1$. Lemma~\ref{lem:clearance}
guarantees pairwise disjoint interiors and positive-length designated
contacts at all $P$ joints (including the root joint and the shifted final
joint), so the union interior is connected by Lemma~\ref{detail:lem:graph}. Every
forward and return body stays horizontally within $10^{-3}$ of
$[-3202,3202]\subset[-3210,3210]$; the first input stem stays above $-20.001>-21$; and since $Z$'s top plate lies below local height $H+18$, the terminal top stays below
$PH+19.11<PH+21$. By Condition~3 of Definition~\ref{set:paired-data}, every
$i\in M_{\mathrm{mark}}$ satisfies $b_i=0$ and every marked reference is
upright: at each marked forward piece $P_{i,0}$ ($i\in M_{\mathrm{mark}}$) and
at $T$, the piece is upright with $t_j=z_j$ and $\Ree z_j\ge0$, so its left
probe tip $\Ree z_j-3210\ge-3210$ fits, while its unused mate $P_{i,1}$ on the
return path carries no probe.
Finally, $Z$ is upright at $t_Z=z_*+e$ with $\Ree t_Z=-1$, so its four tips
\eqref{eq:four-tips} touch $x_L=-3210$ and $x_R=3210$ at single points
without interior overlap.

\emph{Step 3: Size and construction time.}
Lemmas~\ref{lem:pieces} and~\ref{lem:enclosure} establish simplicity,
positive area, rationality, and at most $560$ vertices per non-frame piece
plus $O(P^2)$ frame vertices, totaling $O(P^2)$ vertices. All coordinates
are rational combinations and line intersections of the explicit input tables
and rational tags \eqref{eq:tags}, computable in deterministic polynomial
time.
\end{proof}

\section{Consequences, variants, and restricted settings}\label{app:consequences}
The proofs below detail the counting-hierarchy upper bound, the reflection and
simple-polygon variants, and the translation-only and convex cases of
Section~\ref{sec:consequences}.
\begin{lemma}[Signed square-root comparison]\label{lem:signed-posslp}
Given positive binary integers $D_1,\ldots,D_n$ and signs
$\varepsilon_i\in\{-1,1\}$, deciding whether
$S=\sum_{i=1}^n\varepsilon_i\sqrt{D_i}\ge0$ reduces in deterministic
polynomial time to $\PosSLP$: deciding whether the integer computed
by a division-free arithmetic circuit over constants $0,1$ and gates
$+,-,\times$ is strictly positive.
\end{lemma}
\begin{proof}
For $n=0$, output the constant circuit $1>0$. Otherwise choose an integer
$b\ge1$ with $D_i\le2^b$ for every $i$, and put
\[
 K=b+\lceil\log_2(n+1)\rceil+2,\qquad p=K2^n.
\]
If $S\ne0$, then $S$ is a nonzero algebraic integer in
$\Q(\sqrt{D_1},\ldots,\sqrt{D_n})$ of degree $d\le2^n$ whose
conjugates all have magnitude at most $n2^{b/2}\le2^K$; because its field
norm is a nonzero integer (without requiring the $D_i$ to be squarefree or
independent),
\begin{equation}\label{eq:signed-radical-gap}
 |S|\ge2^{-K(d-1)}\ge2^{-p}.
\end{equation}

For each $1\le i\le n$, define the rational Newton iterates
$y_{i,0}=2^b$ and $y_{i,k+1}=(y_{i,k}+D_i/y_{i,k})/2\ge\sqrt{D_i}$.
Setting $e_{i,k}=y_{i,k}-\sqrt{D_i}$, the identity
$e_{i,k+1}=e_{i,k}^2/(2y_{i,k})$ gives both $e_{i,k+1}\le e_{i,k}/2$ and
$e_{i,k+1}\le e_{i,k}^2/2$, whence $e_{i,b}\le1$ and, for
$r=n+\lceil\log_2K\rceil+3$,
\[
 e_{i,b+r}\le2^{-(2^r-1)}.
\]
Since $2^r\ge8p$ and $n\le p$, the rational sum
$A=\sum_{i=1}^n\varepsilon_i y_{i,b+r}$ satisfies
$|A-S|\le n2^{1-2^r}\le2^{1-7p}<2^{-p-2}$. Combining this bound with
\eqref{eq:signed-radical-gap} (and with $|A|<2^{-p-2}$ when $S=0$) yields
\begin{equation}\label{eq:signed-radical-threshold}
 S\ge0\quad\Longleftrightarrow\quad A>-2^{-p-1}.
\end{equation}

Representing each positive iterate by an integer numerator--denominator pair
$(N,Q)$ with $Q>0$ updates $(N,Q)\mapsto(N^2+D_iQ^2,\,2NQ)$ in $n(b+r)$
steps and combines into $(N_A,Q_A)$ for $A$ with $Q_A>0$. Constructing
$R=2^p=(2^K)^{2^n}$ by binary exponentiation for $2^K$ followed by $n$
squarings uses $O(\log K+n)$ gates, rewriting
\eqref{eq:signed-radical-threshold} as the polynomial-size
$\PosSLP$ test $2RN_A+Q_A>0$.
\end{proof}

\begin{corollary}[Position between $\NP$ and $\exists\R$; Corollary~\ref{cor:ch}]\label{detail:cor:ch}
$\CONN$ is $\NP$-hard, belongs to $\exists\R$, and satisfies
$\CONN\in\NP^{\PosSLP}\subseteq\mathsf{CH}$.
In particular, $\CONN$ is not $\exists\R$-hard
under polynomial-time many-one reductions unless
$\exists\R\subseteq\NP^{\PosSLP}$.
\end{corollary}
\begin{proof}
Boolean satisfiability reduces to $\PLLETR$ with the single listed pair
$(1,0)$ (domain $\{-1,1\}$), giving $\NP$-hardness via Theorem~\ref{thm:main}.
Replacing each constraint $x_i\in\mathcal L$ in $\PLLETR$ by
$\bigvee_{e=1}^m(x_i^2=a_e^2+b_e^2)$ places $\PLLETR$ and hence $\CONN$ in
$\exists\R$.

Omitting $c_t=0$ terms in a $\PSqrtSum$ instance and rewriting each
remaining term as $\operatorname{sgn}(c_t)\sqrt{c_t^2(a_t^2+b_t^2)}$
reduces $\PSqrtSum$ to $\PosSLP$ by
Lemma~\ref{lem:signed-posslp}, so Corollary~\ref{cor:root-sign} gives
$\CONN\in\NP^{\PosSLP}$. Allender, B{\"u}rgisser, Kjeldgaard-Pedersen, and
Miltersen~\cite{allender}
prove $\PosSLP\in\mathsf{CH}$, placing $\PosSLP$ in some level
$\mathsf C_k\mathsf P$ of the counting hierarchy; since $\NP^A\subseteq\mathsf{PP}^A$,
this gives $\NP^{\PosSLP}\subseteq\mathsf C_{k+1}\mathsf P\subseteq\mathsf{CH}$. Since $\NP^{\PosSLP}$ is closed under polynomial-time many-one reductions,
$\exists\R$-hardness of $\CONN$ would imply
$\exists\R\subseteq\NP^{\PosSLP}\subseteq\mathsf{CH}$.
\end{proof}

\begin{corollary}[Few square classes]\label{cor:few-square-classes}
Fix a nonnegative integer $c$. The language of yes-instances of
$\CONN$ whose squared boundary-edge lengths generate a subgroup of
$\Q^\times/\Q^{\times2}$ of rank at most $c\log_2 N$
belongs to $\NP$, where $N$ is the binary input length.
In particular, $\CONN$ restricted to rational edge lengths belongs to
$\NP$.
\end{corollary}
\begin{proof}
Clear coordinate denominators and let $d_e$ be the resulting positive
integer squared edge lengths. Certify the rank bound by guessing
$r$ input values $d_{e_1},\ldots,d_{e_r}$, with $2^r\le N^c$, and a subset
$A_e\subseteq\{1,\ldots,r\}$ for every edge such that
$d_e\prod_{j\in A_e}d_{e_j}$ is a perfect square. Integer square root
verifies these claims without factorization; independence of the
guessed generators is unnecessary. A boundary edge of the normalized instance
is a union of collinear input edges of one direction, which are positive
rational multiples of each other, so its squared length lies in their
square class.

Guess a witness of the length-product row system for $\CONN$ built in the
proof of Theorem~\ref{thm:upper} from Theorem~\ref{thm:canonical} and
Lemma~\ref{lem:lengths}. Every remaining test compares with zero a sum
$S=\sum_i h_i\sqrt{D_i}$ with polynomial-bit integer coefficients
and radicands, each $D_i$ a product of polynomially many normalized
squared edge lengths.
Thus $S$ is an algebraic integer in a field of degree
$\delta\le2^r\le N^c$. Every conjugate has absolute value at most $2^B$
for a computable, polynomially bounded integer $B$.
If $S\ne0$, its nonzero integer norm gives
$|S|\ge2^{-B(\delta-1)}\ge2^{-BN^c}$.
Lemma~\ref{detail:lem:zero} handles equality, and rational square-root
approximation to polynomially many bits determines every remaining
sign. The coefficients, products, and approximations all have
polynomial bit length. These checks verify both the rank condition
and the guessed witness. Rational edge lengths give rank zero.
\end{proof}

\subsection{Translations only}\label{sec:translations}

When rotations are forbidden, edge directions are invariant under placement,
giving a direct proof of strong $\NP$-completeness without the one-chamber
machinery.

\begin{theorem}[Translations only; Theorem~\ref{cor:translations}]\label{detail:cor:translations}
The variant of $\CONN$ allowing only translations is strongly $\NP$-complete,
even when all input polygons have integer vertex coordinates bounded
polynomially in the number of pieces.
\end{theorem}
\begin{proof}
For membership in $\NP$, normalize the instance
(Definition~\ref{def:normalized}) and guess a spanning tree whose edges
carry antiparallel edge pairs, a choice of sides, and a set $I$ of rows.
The tree and the edge pairs form a contact tree, the Gaussian integers
$z_1=\cdots=z_n=1$ align it (Definition~\ref{def:contact-tree}),
$\boldsymbol\mu=(1,\ldots,1)$, and the
translation polytope has rational data of polynomial bit length. If a
translation-only connected assembly exists, Lemma~\ref{detail:lem:graph} gives a
spanning tree of positive-length contacts, and the placed edges of each
contact are antiparallel because the two pieces lie on opposite sides of
it. Lemma~\ref{detail:lem:polytope}(3),(4) then give a vertex with $\zeta>0$,
which has polynomial bit length, and conversely such a vertex gives a
connected assembly by Lemma~\ref{detail:lem:polytope}(2).

For strong $\NP$-hardness, reduce from \textsc{3-Partition}~\cite{gareyjohnson},
which remains $\NP$-hard when $B$ is bounded by a fixed polynomial in $k$.
Its instances then specify unary positive integers $a_1,\ldots,a_{3k},B$
($k\ge1$) satisfying this bound, $B/4<a_i<B/2$ (hence $B\ge3$), and
$\sum_{i=1}^{3k}a_i=kB$, asking whether $\{1,\ldots,3k\}$ partitions into
$k$ subsets of sum $B$
(map malformed inputs to two copies of $\operatorname{conv}\{(0,0),(1,0),(0,1)\}$,
whose outward normals $(0,-1),(-1,0),(1,1)$ contain no opposite pair). Set
$W=4B\ge12$, $H=4k\ge4$, $L=W+H+8$, and $C=[0,W]\times[0,H]$. Introduce
$3k$ rectangles $P_i=[0,4a_i]\times[0,4]$ ($1\le i\le3k$, width $4a_i\ge4$)
and one frame polygon $P_0=\cl\bigl(\Delta\setminus(C\cup S)\bigr)$, where
\[
 \Delta=\{(x,y)\in\R^2:|x|+|y|\le2L\},\qquad
 S=\{(x,y)\in\Delta:y\ge H,\ 2\le x-(y-H)\le4\}.
\]
Since $[-4,W+4]\times[-4,H+4]\subseteq\{|x|+|y|\le L\}\subset\inn(\Delta)$,
the $4$-neighborhood of $C$ lies inside $\inn(\Delta)$. The slit lines
$x-y=2-H$ and $x-y=4-H$ meet $C$ at $(2,H)$ and $(4,H)$ and meet the open
edge $\{x,y>0,\ x+y=2L\}$ of $\Delta$ at $(L+1-2k,L-1+2k)$ and
$(L+2-2k,L-2+2k)$. The counterclockwise vertex list $(0,-2L)$, $(2L,0)$,
$(L+2-2k,L-2+2k)$, $(4,H)$, $(W,H)$, $(W,0)$, $(0,0)$, $(0,H)$, $(2,H)$,
$(L+1-2k,L-1+2k)$, $(0,2L)$, $(-2L,0)$ defines a simple polygon $P_0$ with
integer coordinates of magnitude at most $2L=O(B+k)$, which is polynomial
in the number $3k+1$ of pieces, and the boundary edges of $P_0$ outside
$\partial C$ all have slope $\pm1$.

\emph{Completeness.}
If $\{1,\ldots,3k\}=T_0\sqcup\cdots\sqcup T_{k-1}$ with
$\sum_{i\in T_r}a_i=B$ for each $0\le r<k$, place $Q_0=P_0$ and tile each
strip $[0,4B]\times[4r,4r+4]$ left-to-right by translates $Q_i$
($i\in T_r$). Their interiors are pairwise disjoint and disjoint from
$\inn(P_0)$, and $\bigcup_{i=1}^{3k}Q_i=C$, so
$Q_0\cup\bigcup_{i=1}^{3k}Q_i=\cl(\Delta\setminus S)$, whose interior is
$\inn(\Delta)\setminus S$. In coordinates $(u,v)=(x-y,x+y)$, the identity
$|x|+|y|=\max(|u|,|v|)$ maps $\inn(\Delta)\setminus S$ onto
$(-2L,2L)^2\setminus\{(u,v):2-H\le u\le4-H,\ u+2H\le v<2L\}$; because
$u+2H\ge H+2>0$ on $[2-H,4-H]$, every point $(u,v)$ in this set connects
along a vertical segment to $(u,0)\in(-2L,2L)\times\{0\}$, so
$\inn(\bigcup_{j=0}^{3k}Q_j)$ is connected.

\emph{Soundness.}
Conversely, let translates $Q_j=t_j+P_j$ ($0\le j\le3k$) form a feasible
assembly, translated so that $Q_0=P_0$. Consider first any
$Q_i=[x_i,x_i+4a_i]\times[y_i,y_i+4]$ ($1\le i\le3k$) with
$Q_i\cap C\ne\emptyset$; since $\inn(Q_i)\cap\inn(P_0)=\emptyset$ and
$\inn(P_0)$ is open, $Q_i\cap\inn(P_0)=\emptyset$. Both
$[x_i,x_i+4a_i]\cap[0,W]$ and $[y_i,y_i+4]\cap[0,H]$ are nonempty. If
$y_i<0$, picking $x^*\in[x_i,x_i+4a_i]\cap[0,W]$ and
$y^*=\max(y_i,-2)/2\in[-1,0)$ puts $(x^*,y^*)\in Q_i\cap\inn(P_0)$. If
$y_i+4>H$, set $y^*=H+\min(y_i+4-H,2)/2\in(H,H+1]$; since $[x_i,x_i+4a_i]$
has length $4a_i\ge4$ and meets $[0,W]$, it contains a length-$4$
subinterval $[x_0,x_0+4]\subseteq[-4,W+4]$, whereas
$[-4,W+4]\times\{y^*\}\subset\inn(\Delta)$ lies in $\inn(P_0)$ outside the
slit interval $[y^*-H+2,y^*-H+4]\times\{y^*\}$ of length $2$, again forcing
$Q_i\cap\inn(P_0)\ne\emptyset$. Hence $0\le y_i<y_i+4\le H$. At height
$y^*=y_i+2\in(0,H)$, $([-4,0)\cup(W,W+4])\times\{y^*\}\subseteq\inn(P_0)$,
so $x_i<0$ or $x_i+4a_i>W$ similarly meets $\inn(P_0)$. Thus $Q_i\subseteq C$.

Now set $I_{\mathrm{in}}=\{i\ge1:Q_i\cap C\ne\emptyset\}$ and
$I_{\mathrm{out}}=\{1,\ldots,3k\}\setminus I_{\mathrm{in}}$. Every
$j\in I_{\mathrm{in}}$ satisfies $Q_j\subseteq C$, so $Q_i\cap Q_j=\emptyset$
for all $i\in I_{\mathrm{out}}$ and $j\in I_{\mathrm{in}}$. For
$i\in I_{\mathrm{out}}$, $Q_i\cap P_0\subseteq P_0\setminus C$; every
boundary edge of $P_0$ outside $\partial C$ has slope $\pm1$, whereas every
edge of $Q_i$ is horizontal or vertical, so $Q_i$ and $P_0$ share no
positive-length boundary segment. By Lemma~\ref{detail:lem:graph}, connectedness
of the contact graph forces $I_{\mathrm{out}}=\emptyset$, so
$Q_i\subseteq C$ for all $1\le i\le3k$. Because
$\sum_{i=1}^{3k}\operatorname{area}(Q_i)=16kB=\operatorname{area}(C)$ with
pairwise disjoint interiors, $\bigcup_{i=1}^{3k}Q_i=C$. For any
$x^*\in(0,W)\setminus\{x_i,x_i+4a_i:1\le i\le3k\}$, the slice
$\{x^*\}\times[0,4k]$ is covered by pairwise interior-disjoint intervals
$[y_i,y_i+4]\subseteq[0,4k]$, which by total length and ordering must be
$[0,4],[4,8],\ldots,[4k-4,4k]$. Since every $(x_i,x_i+4a_i)$ contains such
an $x^*$, each $Q_i$ has $y_i=4r$ for some $0\le r<k$. The sets
$T_r=\{i:y_i=4r\}$ tile $[0,4B]\times[4r,4r+4]$, giving
$\sum_{i\in T_r}a_i=B$ for every $r$.
\end{proof}

\subsection{Convex pieces always connect}\label{sec:convex}

Convex pieces can always be assembled, even though their union need not
remain convex: we attach them in nonincreasing order of their smallest
interior angles.

\begin{theorem}[Convex pieces; Theorem~\ref{thm:convex}]\label{detail:thm:convex}
Every finite nonempty family of positive-area convex polygons in the plane
admits a placement by translations and proper rotations with pairwise
disjoint interiors whose union is a simple polygon. The pieces can be
added one at a time, with each new piece meeting the preceding union in
exactly one boundary segment of positive length.
\end{theorem}
\begin{proof}
Orient all polygon boundaries counterclockwise and discard redundant
collinear vertices. Let $\beta_i$ be the smallest interior angle of $P_i$,
and order the pieces so that $\beta_1\ge\cdots\ge\beta_n$. Induct on $k$
with the invariant that the union $U$ of the first $k$ placed pieces is a
simple polygon whose convex vertices all have interior angle at least
$\beta_k$ (clear for $k=1$).

\emph{Step 1: Exposed supporting vertex and opposite cone.}
For $k<n$, set $\beta=\beta_{k+1}$. Choose a direction giving distinct
projections to all vertices of $U$, let $v$ be the vertex minimizing that
projection, and let $\ell$ be the perpendicular line through $v$, which
supports $U$ solely at $v$. Its interior angle $\alpha$ in $U$ satisfies
$\beta\le\beta_k\le\alpha<\pi$. Let $u$ be the
unit vector along the outgoing edge of $U$ at $v$, and let $K$ be the
closed interior sector cone of angle $\alpha$ at $v$, which agrees with $U$
near $v$ and lies (except at $v$) strictly on $U$'s side of $\ell$. Place an angle-$\beta$
vertex of $P_{k+1}$ at $v$ and rotate about $v$ until its outgoing edge
points along $-u$, obtaining $P$. Because $\beta\le\alpha$
and $P$ is convex, $P$ lies inside the opposite cone $2v-K$, so
$U\cap P=\{v\}$ across $\ell$ (Figure~\ref{fig:convex}).

\emph{Step 2: Short edge slide preserves simplicity and convex angles.}
Choose an open disk $B$ around $v$ on which $U$ agrees with $K$. For small
$\varepsilon>0$, the translated piece $P_\varepsilon=P+\varepsilon u$
remains disjoint from the compact set $U\setminus B$, while inside $B$ the
sets $U$ and $P_\varepsilon$ lie on opposite sides of the line $v+\R u$.
Taking $\varepsilon$ smaller than both aligned edge lengths and the radius
of $B$ gives $U\cap P_\varepsilon=[v,v+\varepsilon u]$. Replacing this
shared segment by the complementary boundary arc of $P_\varepsilon$ yields
a simple polygon $U\cup P_\varepsilon$ whose two new angles at $v$ and
$v+\varepsilon u$ are $\pi+\alpha$ and $\pi+\beta$ (both reflex), while all
other convex angles are inherited from $U$ or $P$ and remain at least
$\beta$.
\end{proof}

Because $\CONN$ requires only positive-length segment contacts, $\CONN$
restricted to positive-area convex polygons has only yes-instances (and so
lies trivially in $\mathsf{P}$), even though aligning two edges whose
directions are not related by a rational unit rotation (an element of
$\Q[\ii]\cap S^1$) requires an irrational rotation.

\subsection{Reflections and simple-polygon unions}\label{sec:variants-app}

We now prove Theorem~\ref{thm:variants}. Write $\CONN_{\mathrm{ref}}$,
$\CONN_{\mathrm{sim}}$, and $\CONN_{\mathrm{sim,ref}}$ for the variants of
$\CONN$ obtained respectively by allowing general orthogonal transformations
$R_i\in\mathrm{O}(2)$ (reflections as well as rotations), by requiring the
union $\bigcup_{i=1}^n Q_i$ of the placed interior-disjoint polygons to be a
simple polygon, and by imposing both conditions simultaneously.

\begin{lemma}[Hole-free unions and elementary boundary segments]\label{lem:holefree-simple}
Let $Q_1,\ldots,Q_n\subset\R^2$ ($n\ge1$) be pairwise interior-disjoint,
positive-area simple polygons with union $U=\bigcup_{i=1}^n Q_i$, and let
$V'=\bigcup_{i=1}^n\mathrm{Vert}(Q_i)$ be the finite set of all placed
vertices. Subdividing each boundary edge of each $Q_i$ at all points of $V'$
lying on that edge produces a finite multiset of closed \emph{elementary
segments} between points of $V'$. Then:
\begin{enumerate}
\item Distinct elementary segments have disjoint relative interiors unless
they have the same two endpoints. Each unordered endpoint pair occurs in at
most two pieces: if it occurs in two pieces (\emph{cancelled}), its relative
interior lies in $\inn(U)$; if it occurs in one piece (\emph{exposed}), the
closed segment lies in $\partial U$. Moreover, $\partial U$ equals the union
of the closed exposed elementary segments.
\item $U$ is a simple polygon if and only if the exposed elementary segments
form a single simple cycle on their endpoints, and if and only if $\inn(U)$
and $\R^2\setminus U$ are both connected (that is, $Q_1,\ldots,Q_n$ form a
connected assembly whose union has no holes).
\end{enumerate}
\end{lemma}
\begin{proof}
(1)~At any point $x$ in the relative interior of a boundary edge of $Q_i$, a
small open disk $B(x,r)$ is partitioned by that edge's supporting line into
two open half-disks, one inside $\inn(Q_i)$ and one outside $Q_i$. If two
noncollinear boundary edges of $Q_i$ and $Q_j$ ($i\ne j$) met at a point
interior to both, their interior half-disks would intersect in a nonempty open
wedge, contradicting $\inn(Q_i)\cap\inn(Q_j)=\emptyset$; within one simple
polygon $Q_i$, distinct edges meet only at vertices. Because no point of $V'$
lies in the relative interior of an elementary segment, two elementary
segments whose relative interiors meet must be collinear and contain no
endpoint of each other in their relative interiors, forcing their endpoint
pairs to coincide. At a shared relative-interior point $x$ of such a pair on
$Q_i$ and $Q_j$ ($i\ne j$), disjointness of $\inn(Q_i)$ and $\inn(Q_j)$ puts
their interior half-disks on opposite sides of the common line, so at most two
pieces contain the pair and $B(x,r)\subseteq Q_i\cup Q_j\subseteq U$, placing
the relative interior in $\inn(U)$. If only $Q_i$ contains an elementary
segment $S$, its relative interior avoids the closed set
$\bigcup_{j\ne i}Q_j$, so one half-disk lies in $\inn(Q_i)\subseteq\inn(U)$
and the other in $\R^2\setminus U$; hence the relative interior of $S$---and,
by closedness of $\partial U$, all of $S$---lies in $\partial U$. Finally,
$\partial U\subseteq\bigcup_i\partial Q_i$ because $U$ is a finite union of
closed sets; if a vertex $v\in V'$ had all incident elementary segments
cancelled, then on a small punctured disk $B(v,\delta)\setminus\{v\}$ avoiding
all nonincident edges and pieces, every radial boundary ray would lie in
$\inn(U)$ and merge adjacent open sectors inside $U$, giving
$B(v,\delta)\subseteq U$ and $v\in\inn(U)$. Thus every point of $\partial U$
lies on an exposed elementary segment.

(2)~If the exposed elementary segments form one simple cycle, their union is a
simple closed curve $C=\partial U$, and merging consecutive collinear segments
expresses $C$ as a simple closed polygonal curve. By the Jordan curve theorem, $\R^2\setminus C$ has one bounded
component $\mathrm{inside}(C)$ and one unbounded component
$\mathrm{outside}(C)$, both open and connected. Because $U=\cl(\inn(U))$ is compact with $\inn(U)\ne\emptyset$ and
$\partial U=C$ misses both components, clopenness in $\R^2\setminus C$ gives
$U\cap\mathrm{outside}(C)=\emptyset$ and $\mathrm{inside}(C)=\inn(U)$, so $U=\cl(\mathrm{inside}(C))$ is a simple
polygon; in particular $\inn(U)=\mathrm{inside}(C)$ and
$\R^2\setminus U=\mathrm{outside}(C)$ are both connected. Conversely, if $U$
is a simple polygon bounded by $C$, every corner of $C$ belongs to $V'$ and
subdividing the edges of $C$ at $V'\cap C$ partitions $C=\partial U$ into a
single simple cycle of exposed elementary segments. It remains to check that if
$\inn(U)$ and $\R^2\setminus U$ are both connected, then the graph $G_\partial$
of exposed elementary segments is a single simple cycle. Choose $\delta>0$ so that $B(v,\delta)$ meets $\partial U$ only along radial
segments from $v$; around any vertex $v$ of $G_\partial$, cancelled rays lie in
$\inn(U)$ and the $2m=\deg_{G_\partial}(v)$ exposed rays partition
$B(v,\delta)\setminus\partial U$ into $m\ge1$ open sectors in $\inn(U)$
strictly alternating with $m$ open sectors in $\R^2\setminus U$. If $m\ge2$,
take a simple polygonal arc $\gamma$ in $\inn(U)$ from one $\inn(U)$-sector
$S_1$ on $\partial B(v,\delta/2)$ to another; stopping at the first hit $q\in\partial B(v,\delta/2)\setminus S_1$ and
restarting at the last preceding point $p\in\partial B(v,\delta/2)\cap S_1$
gives a subarc outside $\cl(B(v,\delta/2))$ (since $S_1$ is disconnected from
the other $\inn(U)$-sectors inside $B(v,\delta)$) that closes via
$[v,p]\cup[v,q]$ to a simple closed
polygonal curve $J\subseteq U$ whose two wedges in $B(v,\delta/2)\setminus J$
both contain $(\R^2\setminus U)$-sectors, contradicting connectedness of
$\R^2\setminus U$. Hence every vertex of $G_\partial$ has degree~$2$ ($m=1$),
decomposing $\partial U$ into disjoint simple closed curves $C_1,\ldots,C_r$
($r\ge1$). For each $C_a$, connectedness of $\R^2\setminus U$
(which meets the unbounded set $\mathrm{outside}(C_a)$) forces
$\mathrm{inside}(C_a)\subseteq U$ and hence
$\mathrm{inside}(C_a)\subseteq\inn(U)$. If $r\ge2$, then
$C_2\subseteq\partial U$ misses $\mathrm{inside}(C_1)\cup C_1$ and so lies in
$\mathrm{outside}(C_1)$, making $\inn(U)$ meet both $\mathrm{inside}(C_1)$ and
$\mathrm{outside}(C_1)$ while missing $C_1$, contradicting connectedness of
$\inn(U)$. Thus $r=1$.
\end{proof}

\begin{lemma}[Upper bounds for the variants]\label{lem:variants-upper}
Under deterministic polynomial-time many-one reductions, $\CONN_{\mathrm{ref}}$,
$\CONN_{\mathrm{sim}}$, and $\CONN_{\mathrm{sim,ref}}$ all reduce to $\PLLETR$.
\end{lemma}
\begin{proof}
Normalize the input polygons as in Definition~\ref{def:normalized} and list
their boundary edge vectors $u_1,\ldots,u_m\in\Z[\ii]\setminus\{0\}$. For each
piece $P_i$, its horizontal-axis reflection $\overline{P_i}$ (with vertex and
triangle orientations reversed to remain counterclockwise) is also a
normalized integer polygon whose boundary edge vectors $-\overline\psi$ have
the exact same Euclidean lengths $|\psi|\in\{|u_1|,\ldots,|u_m|\}$. When
reflections are permitted, include reflection bits
$\tau=(\tau_1,\ldots,\tau_n)\in\{0,1\}^n$ in the circuit witness $w$ (fixing
$\tau_i=0$ when reflections are forbidden) and select $P_i^{(\tau_i)}=P_i$ for
$\tau_i=0$ and $\overline{P_i}$ for $\tau_i=1$; any assembly with
$R_i\in\mathrm{O}(2)$ then becomes a proper-rotation assembly of
$P_1^{(\tau_1)},\ldots,P_n^{(\tau_n)}$. This already yields $\CONN_{\mathrm{ref}}\preceq_m\PLLETR$: over the same
Gaussian integers $u_1,\ldots,u_m$ (hence listed pairs $(1,0)$ and
$u_1,\ldots,u_m$), the length-product row system in the proof of
Theorem~\ref{thm:upper} uses each bit $\tau_i$ to select the vertex and
triangle data of $P_i$ or $\overline{P_i}$.

Now suppose in addition that the union is required to be a simple polygon
($\CONN_{\mathrm{sim}}$ or $\CONN_{\mathrm{sim,ref}}$). If a valid placement
exists, $\inn(\bigcup_i Q_i)$ is connected; applying one global proper rigid
motion fixes $R_1=1$ and $t_1=0$ while preserving simplicity of the union, and
Lemma~\ref{detail:lem:rotations} yields a contact tree $T$ on
$P_1^{(\tau_1)},\ldots,P_n^{(\tau_n)}$ whose standard alignment gives the
exact rotations $R_i=\omega_i=z_i/|z_i|$ of that placement without moving any
piece. Let $V_{\mathrm{in}}$ and $E_{\mathrm{in}}$ be the lists of all input
vertices $\alpha=(i,v)$ and counterclockwise boundary edges $\beta=(j,[a,b])$
of $P_1^{(\tau_1)},\ldots,P_n^{(\tau_n)}$. At translation vector
$t=(0,t_2,\ldots,t_n)$, write $p_\alpha(t)=t_i+\omega_i v$, outward normal
$g_\beta=-\ii z_j(b-a)\in\Z[\ii]\setminus\{0\}$, and tangent
$h_\beta=z_j(b-a)\in\Z[\ii]\setminus\{0\}$. Record in the witness $w$ a sign table $\Sigma$ giving the signs in
$\{-1,0,+1\}$ of:
(i)~$s_x(\alpha,\alpha')=\operatorname{sgn}(1\cdot(p_\alpha(t)-p_{\alpha'}(t)))$
and $s_y(\alpha,\alpha')=\operatorname{sgn}(\ii\cdot(p_\alpha(t)-p_{\alpha'}(t)))$
for all $\alpha,\alpha'\in V_{\mathrm{in}}$ (comparing $x$- and $y$-coordinates),
and
(ii)~$s_{\mathrm{perp}}(\alpha,\beta)=\operatorname{sgn}(g_\beta\cdot(p_\alpha(t)-p_{(j,a)}(t)))$,
$s_{\mathrm{par},a}(\alpha,\beta)=\operatorname{sgn}(h_\beta\cdot(p_\alpha(t)-p_{(j,a)}(t)))$,
and
$s_{\mathrm{par},b}(\alpha,\beta)=\operatorname{sgn}(h_\beta\cdot(p_\alpha(t)-p_{(j,b)}(t)))$
for all $\alpha\in V_{\mathrm{in}}$ and $\beta=(j,[a,b])\in E_{\mathrm{in}}$.

Form the refined polytope $Q_{\mathrm{cell}}\subseteq Q\subseteq\R^{2n-1}$ in
$x=(t_2,\ldots,t_n,\zeta)$ by adjoining to Definition~\ref{detail:def:polytope}
the constraints of $\Sigma$: for each affine form $L(t)$ in~(i)--(ii), a zero
sign imposes $L(t)\ge0$ and $-L(t)\ge0$, $+1$ imposes $L(t)-\zeta\ge0$, and
$-1$ imposes $-L(t)-\zeta\ge0$.
Because $g\in\Z[\ii]$ in every form $L(t)$, all new rows again take the form
$A'x\ge B'\boldsymbol\mu$ with $A'$ integral and $B'$ rational of polynomial
bit length, and $Q_{\mathrm{cell}}\subseteq Q$ remains bounded. By Lemma~\ref{detail:lem:polytope}(3), for some choice of sides $Q$ contains
$(t^*,\zeta^*)$ with $\zeta^*>0$ at the true placement $t^*$; choosing
$\zeta\in(0,\zeta^*]$ below the finitely many positive values $|L(t^*)|$ of the
adjoined forms puts $(t^*,\zeta)\in Q_{\mathrm{cell}}$, so as in
Lemma~\ref{detail:lem:polytope}(4) some $(2n-1)$-row subset $I$ with $A'_I$
nonsingular gives a vertex $x^I=(A'_I)^{-1}B'_I\boldsymbol\mu\in Q_{\mathrm{cell}}$
with $x^I_\zeta>0$. Every point $(t,\zeta)\in Q_{\mathrm{cell}}$ with $\zeta>0$
yields interior-disjoint placed polygons realizing the exact sign table
$\Sigma$: vertex coincidence is $s_x=s_y=0$, incidence of $\alpha$ on edge
$\beta=(j,[a,b])$ is $s_{\mathrm{perp}}(\alpha,\beta)=0$ with
$s_{\mathrm{par},a}(\alpha,\beta)\ge0$ and
$s_{\mathrm{par},b}(\alpha,\beta)\le0$, and order along $\beta$ is determined
by comparing $s_x(\alpha,\alpha')$ with $s_x((j,b),(j,a))$ (or $s_y$ when
$s_x((j,b),(j,a))=0$). Thus any combinatorially consistent $\Sigma$ alone determines the multiset of
elementary segments and which of them are exposed; a polynomial-size circuit
$C(w)$ checks that $\Sigma$ defines an equivalence relation on $V_{\mathrm{in}}$
(via $s_x=s_y=0$) respecting the incidence signs and ordering the incident
classes on each edge $\beta=(j,[a,b])$ strictly from $[(j,a)]$ to $[(j,b)]$
with $[(j,a)]\ne[(j,b)]$, subdivides each edge accordingly and marks unordered
endpoint-class pairs occurring exactly once across all pieces as exposed
(setting $g_{\mathrm{acc}}(w)=0$ on any inconsistency or pair multiplicity
$>2$, which eliminates non-geometric tables while holding automatically
whenever $Q_{\mathrm{cell}}$ has a point with $\zeta>0$), checks that the
exposed elementary segments form one simple cycle (by
Lemma~\ref{lem:holefree-simple}(2), equivalent to simplicity of the union), and
emits the scaled Cramer rows for $(A',B')$ exactly as in
Theorem~\ref{thm:upper}.
\end{proof}

\begin{lemma}[Reflection soundness of the one-chamber construction]\label{lem:refl-lower}
Let $W_{\mathrm{walk}}$ be any instance of Restricted Turning Walk
(Definition~\ref{set:paired-data}), and form the frame of
Construction~\ref{con:frame} and the $P$ non-frame polygons of
Construction~\ref{con:new-pieces}, allowing the terminal tips~\eqref{eq:four-tips}
to be replaced by $(3211-\eta,h)$ and $(-3209+\eta,h)$ ($h\in\{3000,4000\}$)
for any rational $0\le\eta\le1/200$. In every feasible $\CONN_{\mathrm{ref}}$
assembly $Q_k=t_k+M_k P_k$ ($0\le k\le P$, $M_k\in\mathrm{O}(2)$), applying
the inverse of the frame's isometry to all pieces yields a proper-rotation
assembly $Q'_k=t'_k+M'_k P_k$ in which $Q'_0=P_0$ is fixed in chamber
coordinates and every $M'_k=M_0^{-1}M_k$ lies in $\mathrm{SO}(2)$.
\end{lemma}
\begin{proof}
Applying the global isometry $(t_0+M_0(\cdot))^{-1}$ replaces each $Q_k$ by
$Q'_k=t'_k+M'_k P_k$ with $M'_k=M_0^{-1}M_k\in\mathrm{O}(2)$, fixing $Q'_0=P_0$
in chamber coordinates while preserving pairwise disjoint interiors and
connectedness of $\inn(\bigcup_{k=0}^P Q'_k)$. For $0\le\eta\le1/200$, the
modified terminal bridges still overlap the lower collar by $6.92$ and their
probe heads by $>10.9$, so Lemma~\ref{lem:pieces} holds verbatim for all $P$
non-frame polygons; since the inward-disk property~\eqref{eq:inward-disk} and
diameter bounds are isometry-invariant, Lemma~\ref{lem:enclosure} confines
every $Q'_k$ ($1\le k\le P$) to $V\cup S_{\mathrm{slit}}$.

Because the closed core $[-3000,3000]\times[2000,H-2000]$ and the collar
sections $[-3001.96,3001.96]\times\{4900,H-4900\}$ are invariant under
horizontal reflection $(x,y)\mapsto(-x,y)$, Step~1, the spine-exclusion part
of Step~2, and the core-width bound of Step~3 of Lemma~\ref{detail:lem:chain}
apply unchanged whether $\sigma_k=\det M'_k\in\{+1,-1\}$ equals $+1$ or $-1$:
writing $M'_k(x,y)=e^{\ii(\theta_k+c_k\pi)}(\sigma_k x,y)$ on local coordinates
$(x,y)$ with $c_k\in\{0,1\}$ (so core-normalized coordinates
$(x',y')=(\sigma_k x,y)$ for $c_k=0$ and $(-\sigma_k x,H-y)$ for $c_k=1$ are
placed by $(x',y')\mapsto(X_k,Y_k)+e^{\ii\theta_k}(x',y')$), containment of the
core in $[-3210,3210]$ gives $|\theta_k|<422/H$ and $Y_k>-22$, and no exposed
spine side can share a segment with the frame or with another exposed spine
side (width $12004>6420$).

Now compare line directions modulo $\pi$ between any unreflected piece $Q'_j$
(either the frame $j=0$, or $1\le j\le P$ with $\sigma_j=+1$) and any reflected
piece $Q'_k$ ($1\le k\le P$ with $\sigma_k=-1$). Reflecting across the vertical
axis maps direction $\psi\pmod\pi$ to $-\psi\pmod\pi$, and
$\calD=-\calD\pmod\pi$ has minimum separation $>0.32$. Every non-spine edge of
$Q'_k$ ($\sigma_k=-1$) has placed direction $(-\beta+\delta_k)+d\pmod\pi$ for
some $d\in\calD$, some tag
$\beta\in\{\lambda_0,\ldots,\lambda_{P-1},\gamma_1,\ldots,\gamma_P\}$ with
$\beta\ge\lambda_0>1.9\varepsilon$ by~\eqref{eq:tag-gaps}, and perturbation
$|\delta_k|\le|\theta_k|+4\varepsilon^4<422/H+4\varepsilon^4$, while its
exposed spine sides have direction $\theta_k+\pi/2\pmod\pi$. On $Q'_j$ ($j=0$ or $1\le j\le P$ with $\sigma_j=+1$), every non-spine edge of
$Q'_j$ that a non-frame piece can meet has direction $d'\in\calD$ (a frame
nonport edge, $j=0$) or $(+\alpha+\delta_j)+d'\pmod\pi$ with
$\alpha\ge\lambda_0>1.9\varepsilon$ and $|\delta_j|<422/H+4\varepsilon^4$
(including the root designated port facets on $j=0$, where $\alpha=\lambda_0$
and $\delta_0=0$), while for $1\le j\le P$ its exposed spine sides have
direction $\theta_j+\pi/2\pmod\pi$ (and $j=0$ has no exposed spine sides).
Since spine--frame and spine--spine segment contacts are already excluded,
matching the $\calD$-component in any remaining pair forces $d'=d$, after which
the remaining angular difference is at least $\beta-|\delta_k|>1.89\varepsilon>0$
against a frame nonport edge, at least
$\lambda_0-(422/H)-(422/H+4\varepsilon^4)>1.89\varepsilon>0$ between an exposed
spine side of either piece and a tagged edge of the other, and at least
$\alpha+\beta-|\delta_j|-|\delta_k|>3.79\varepsilon>0$ between two tagged
edges. Hence no positive-length segment contact can join $\sigma_k=-1$
to $\sigma_j=+1$ or to the frame. Since the segment-contact graph is connected
(Lemma~\ref{detail:lem:graph} holds for any interior-disjoint simple polygons)
and $\sigma_0=+1$, every $1\le k\le P$ satisfies $\sigma_k=+1$.
\end{proof}

\begin{proof}[Proof of Theorem~\ref{thm:variants}]
Lemma~\ref{lem:holefree-simple}(2) establishes the equivalence between
simple-polygon unions and hole-free connected assemblies, and
Lemma~\ref{lem:variants-upper} gives the upper bounds
$\CONN_{\mathrm{ref}},\CONN_{\mathrm{sim}},\CONN_{\mathrm{sim,ref}}\preceq_m\PLLETR$.
Since every simple-polygon proper-rotation assembly is a valid assembly for
$\CONN$, $\CONN_{\mathrm{sim}}$, and $\CONN_{\mathrm{sim,ref}}$, and all three
are special cases of $\CONN_{\mathrm{ref}}$, it suffices to construct a
deterministic polynomial-time mapping $f$ from $\PLLETR$ to instances of
$\CONN$ (satisfying the piece and vertex bounds of Theorem~\ref{thm:main})
such that every yes-instance of $\PLLETR$ maps to a disk-gluing yes-instance of
$\CONN_{\mathrm{sim}}$, while every $\CONN_{\mathrm{ref}}$-accepted output is
a yes-instance of $\PLLETR$.

\emph{Step 1: Strict mark clearances.}
In Step~2 of Theorem~\ref{detail:lem:normalforms}, for each order atom
$E_r\ge0$ ($1\le r\le k$) with proposed truth bit $t_{E_r}\in\{0,1\}$ and
exact-zero flag $Z_{E_r}(w)\in\{0,1\}$, append one empty-product term
($\alpha_e=0$ for all $e$) with coefficient $Z_{E_r}(w)$ to form the modified
weak row
\[
 G_r(w)=(2t_{E_r}-1)E_r(w)+Z_{E_r}(w).
\]
When $g_{\mathrm{acc}}(w)=1$, the case $t_{E_r}=0\wedge Z_{E_r}(w)=1$ is
already excluded: if $E_r(w)=0$, then $t_{E_r}=1$ and $G_r(w)=1>0$; if
$E_r(w)\ne0$, then $Z_{E_r}(w)=0$ and $G_r(w)=(2t_{E_r}-1)E_r(w)\ne0$ has the
sign of $(2t_{E_r}-1)E_r(w)$. In the degenerate cases of Step~1 or when $\Phi$ has no order atoms (Step~3),
replace the single zero row $F_1=0$ by $G_1(w)=1$ ($k=1$). Compiling $G_1,\ldots,G_k$ via Lemma~\ref{detail:lem:compiler} yields an
equivalent Restricted Turning Walk instance $W_{\mathrm{walk}}$ of $n\ge1$
levels in which $1\notin M_{\mathrm{mark}}$ (every mark follows at least one
nonempty row) and every accepting choice $b\in\{0,1\}^n$ reaches
$\Ree z=(Q/T_{\mathrm{off}})G_r(w)>0$ strictly at the $r$-th marked reference
($1\le r\le k$, namely the $k-1$ levels in $M_{\mathrm{mark}}$ and the state
immediately before $T$).

\emph{Step 2: Inset terminal tips and soundness under $\CONN_{\mathrm{ref}}$.}
For each nonzero Gaussian rational $q=(p_1/d_1)+\ii(p_2/d_2)\in\Q[\ii]\setminus\{0\}$
($p_1,p_2\in\Z$, $d_1,d_2\in\Z_{>0}$), set
$\tilde q=(p_1 d_2)+\ii(p_2 d_1)\in\Z[\ii]\setminus\{0\}$ and write
$\|z\|_1=|\Ree z|+|\Ima z|$, so $\tilde q/|\tilde q|=q/|q|$ and
$|\tilde q|\le\|\tilde q\|_1$. Since $T=(1,0)$ has unit direction $1$, define
the polynomial-bit positive integer
\[
 U=\prod_{i=1}^n\Bigl(\max_{a\in\{0,1\}}\|\tilde v_{i,a}\|_1
   \cdot\max_{a\in\{0,1\}}\|\tilde w_{i,a}\|_1\Bigr)\ge1,\qquad
 \eta=\frac{1}{10^7 U}\in(0,10^{-7}].
\]
Construct $f(\Phi)$ from $W_{\mathrm{walk}}$ via Constructions~\ref{con:new-pieces}
and~\ref{con:frame}, replacing the four terminal tips~\eqref{eq:four-tips} on
$Z$ by
\[
 (3211-\eta,3000),\quad (-3209+\eta,3000),\quad
 (3211-\eta,4000),\quad (-3209+\eta,4000).
\]
Suppose $f(\Phi)$ is accepted by $\CONN_{\mathrm{ref}}$. Since
$0<\eta<1/200$, Lemma~\ref{lem:refl-lower} yields a proper-rotation assembly
with the frame fixed in chamber coordinates; Lemmas~\ref{detail:lem:chain}
and~\ref{detail:lem:cut} together with the facet-alignment recurrence of Step~1
of Lemma~\ref{detail:lem:paired-realization} then yield $b\in\{0,1\}^n$ and
terminal orientation $R_P=r_{\mathrm{final}}(b)=e^{\ii\theta}$ with
$|\theta|<422/H$. Suppose for
contradiction that $\theta\ne0$. Comparing the bottom-right and top-left tips
when $\theta>0$ (or top-right and bottom-left when $\theta<0$) inside
$[-3210,3210]$ gives $(W-2\eta)\cos\theta+1000|\sin\theta|\le W=6420$; since
$W(1-\cos\theta)=W\sin^2\theta/(1+\cos\theta)<W|\theta|\,|\sin\theta|<|\sin\theta|$,
this implies $999|\sin\theta|<2\eta=2/(10^7 U)$. On the other hand, clearing
denominators in $r_{\mathrm{final}}(b)$ writes
$r_{\mathrm{final}}(b)=G(b)/|G(b)|$ for
$G(b)=\prod_{i=1}^n\tilde v_{i,b_i}\tilde w_{i,b_i}\in\Z[\ii]\setminus\{0\}$
with $|G(b)|\le U$; since $0<|\theta|<\pi/2$, we have
$\Ima G(b)\in\Z\setminus\{0\}$ and hence
$|\sin\theta|=|\Ima G(b)|/|G(b)|\ge1/U$, a contradiction. Thus $\theta=0$, and
Step~1 of Lemma~\ref{detail:lem:paired-realization} (which uses $\theta=0$
without constraining $\Ree t_Z$) shows that $b$ is accepted by
$W_{\mathrm{walk}}$, so $\Phi\in\PLLETR$.

\emph{Step 3: Disk-gluing completeness.}
Conversely, let $\Phi\in\PLLETR$ and choose an accepting $b\in\{0,1\}^n$ of
$W_{\mathrm{walk}}$ with $\Ree z_j>0$ at every marked piece and immediately
before $T$. Start from the completeness placement $Q_0^{(0)},\ldots,Q_P^{(0)}$
of Step~2 of Lemma~\ref{detail:lem:paired-realization}, which uses zero slide
at joints $0,\ldots,P-2$ and slide $e=u_{B_0}(-t_{\mathrm{last}}+\ii t_{\mathrm{last}})$
($0<t_{\mathrm{last}}<1.01$) at joint $P-1$ so that $Z$ sits upright at
$\Ree t_Z=-1$. At this baseline placement: (a)~every marked probe tip lies at
$\Ree z_j-3210>-3210$ and $Z$'s four tips lie at $\pm(3210-\eta)$, so every
$Q_j^{(0)}$ ($2\le j\le P$) is a compact subset of $\inn(V)$ at positive
Euclidean distance from the frame $Q_0^{(0)}$, while $Q_1^{(0)}$ meets
$Q_0^{(0)}$ only at the root V-port caps; (b)~nonconsecutive pieces have
vertical gap $>H-50$; and (c)~at joint $P-1$, since $t_{\mathrm{last}}>0$, the
upper V-port caps already lie at positive distance while the lower caps
intersect in a single positive-length segment on their common designated line
(Lemma~\ref{lem:clearance}).

Now, for $\delta>0$, perturb each joint $\ell\in\{0,\ldots,P-2\}$ by the
lower-facet slide $e_\ell(\delta)=\delta\omega_\ell(-1+\ii)$, where
$\omega_\ell\in S^1$ is the unit frame of joint $\ell$; this translates each
piece $Q_j$ ($1\le j\le P$) by $\sum_{\ell=0}^{\min(j-1,P-2)}e_\ell(\delta)$
(of norm at most $\sqrt2 P\delta$, keeping the relative placement of $Q_{P-1}$
and $Q_P$ fixed) without changing any rotation. In the unit frame of each
joint $\ell\in\{0,\ldots,P-2\}$, shifting the input port by $\delta(-1,1)$
separates the upper output cap ($x-y\ge0$) and upper input cap ($x'-y'\le-2\delta$)
by at least $\sqrt2\delta>0$, while keeping both convex lower caps in opposite
closed halfplanes across $x+y=0$ so their intersection for $\delta\in(0,1/2)$
is a single closed segment on $x+y=0$ whose height interval contains
$[-7,-3]\cap[-8.5+\delta,-3.5+\delta]=[-7,-3.5+\delta]$ (of Euclidean length
$>4$ by Lemma~\ref{lem:local-ports}(2)). Decompose each $Q_\ell^{(0)}$ ($1\le\ell\le P$) into its convex components from
Construction~\ref{con:new-pieces}, and decompose the frame $Q_0^{(0)}$ into its
two root V-port caps, their attachment stem, and the closed set
$Q_0^{(0)}\setminus\inn(\mathcal R)$ outside the open chamber rectangle. Choosing $\delta\in(0,1/2)$ so that $2\sqrt2 P\delta$ is
smaller than the minimum Euclidean distance at $\delta=0$ between all
nonconsecutive piece pairs, between $Q_0^{(0)}$ and $Q_2^{(0)},\ldots,Q_P^{(0)}$,
and, at each joint $\ell\in\{0,\ldots,P-2\}$, between all pairs of these
decomposed parts of $Q_\ell^{(0)}$ and $Q_{\ell+1}^{(0)}$ other than the two
matched active V-port cap pairs (each positive by Lemma~\ref{lem:clearance},
including at $\ell=0$ where the root stem $[x_0+12,x_0+30]\times[-24,18]$ also
stays $>3$ right of $Q_1^{(0)}$'s input caps) ensures that for every
$1\le j\le P$, $Q_j(\delta)$ is interior-disjoint from
$U_{j-1}(\delta)=\bigcup_{r=0}^{j-1}Q_r(\delta)$ and satisfies
$U_{j-1}(\delta)\cap Q_j(\delta)=Q_{j-1}(\delta)\cap Q_j(\delta)=S_j$, a single
positive-length boundary segment. Inducting on $j=1,\ldots,P$ and replacing
each $S_j$ by the complementary boundary arc of $Q_j(\delta)$ (as in Step~2 of
Theorem~\ref{detail:thm:convex}) shows that every partial union
$U_j(\delta)$---and in particular $\bigcup_{r=0}^P Q_r(\delta)$---is a simple
polygon.
\end{proof}

\subsection{Remaining open questions}

The equivalence $\CONN\equiv_m\PLLETR$ leaves open whether $\CONN$ is
$\NP^{\PSqrtSum}$-hard: our queries use products of lengths from
one fixed input list, whereas an $\NP^{\PSqrtSum}$ machine may
compute query vectors dynamically from its nondeterministic guesses. It
also remains open whether general $\SqrtSum$ reduces to $\PSqrtSum$; a
single positive integer multiplier $m$ cannot even convert both $1$ and $3$ into
sums of two integer squares, since the $3$-adic valuations of $m$ and $3m$
have opposite parity.

With rotations allowed, our lower-bound polygons use binary rational
coordinates with exponential denominators, leaving open the complexity of
$\CONN$ when coordinates are integers bounded polynomially in the total
vertex count or encoded in unary (whereas Theorem~\ref{cor:translations}
settles strong $\NP$-completeness when rotations are forbidden; bounding
rational magnitudes alone is vacuous by common rescaling).

\end{document}